\documentclass[aps,prd,reprint,amsmath,amssymb,nofootinbib,superscriptaddress]{revtex4-2}

\usepackage{graphicx}
\usepackage{xcolor}
\usepackage{amsfonts}
\usepackage{bm}
\usepackage{mathrsfs}
\usepackage{soul}
\usepackage{makecell,multirow}
\usepackage{rotating}
\usepackage[utf8]{inputenc}
\usepackage{tensor}
\usepackage{bigints}
\usepackage{bbm}
\usepackage{tabularx}
\usepackage{hyperref}
\hypersetup{
    colorlinks=true,
    breaklinks=true,
    citecolor=blue,
    linkcolor=[rgb]{0,0.5,0.9},
    urlcolor=red,
    filecolor=green
}

\usepackage{tikz}

\newcommand{\ie}{\begin{equation}}
\newcommand{\fe}{\end{equation}}

\newcommand{\mincir}{\raise
-3.truept\hbox{\rlap{\hbox{$\sim$}}\raise4.truept\hbox{$<$}\ }}
\newcommand{\magcir}{\raise
-3.truept\hbox{\rlap{\hbox{$\sim$}}\raise4.truept\hbox{$>$}\ }}

\providecommand{\U}[1]{\protect\rule{.1in}{.1in}}

\definecolor{lime}{HTML}{A6CE39}
\DeclareRobustCommand{\orcidicon}{%
	\begin{tikzpicture}
	\draw[lime, fill=lime] (0,0) 
	circle [radius=0.16] 
	node[white] {{\fontfamily{qag}\selectfont \tiny ID}};
	\draw[white, fill=white] (-0.0625,0.095) 
	circle [radius=0.007];
	\end{tikzpicture}
	\hspace{-2mm}
}

\foreach \x in {A, ..., Z}{%
	\expandafter\xdef\csname orcid\x\endcsname{\noexpand\href{https://orcid.org/\csname orcidauthor\x\endcsname}{\noexpand\orcidicon}}
}

\begin{document}

\title{Optical Signatures of Black-Bounce Spacetimes in Modified Gravity}

\author{C. F. S. Pereira  }
	\email{carlosfisica32@gmail.com} 
	\affiliation{Departamento de F\'isica e Qu\'imica, Universidade Federal do Esp\'irito Santo, Av.Fernando Ferrari, 514, Goiabeiras, Vit\'oria, ES 29060-900, Brazil.}

    \author{Marcos V. de S. Silva}
	\email{marcos.sousa@uva.es}
\affiliation{Department of Theoretical Physics, Atomic and Optics, Campus Miguel Delibes, \\ University of Valladolid UVA, Paseo Bel\'en, 7,
47011 - Valladolid, Spain}


\author{A. A. Ara\'{u}jo Filho}
\email{dilto@fisica.ufc.br}
\affiliation{Departamento de Física, Universidade Federal da Paraíba, Caixa Postal 5008, 58051--970, João Pessoa, Paraíba,  Brazil.}
\affiliation{Departamento de Física, Universidade Federal de Campina Grande Caixa Postal 10071, 58429-900 Campina Grande, Paraíba, Brazil.}
\affiliation{Center for Theoretical Physics, Khazar University, 41 Mehseti Street, Baku, AZ-1096, Azerbaijan.}


	\author{A. R. Soares}
    \email{adriano.soares@ifma.edu.br}
	\affiliation{Grupo de Estudos e Pesquisas em Laborat\'orio de Educa\c{c}\~ao matem\'atica, Instituto Federal de Educa\c{c}\~ao Ci\^encia e Tecnologia do Maranh\~ao,  R. Dep. Gast\~ao Vieira, 1000, CEP 65393-000 Buriticupu, MA, Brazil.}

\author{R. L. L. Vit\'oria}
    \email{ricardovitoria@professor.uema.br/ricardo-luis91@hotmail.com}
	\affiliation{Programa de Pós-Gradua\c c\~ao em Engenharia Aeroespacial, Universidade Estadual do Maranh\~ao, Cidade Universit\'aria Paulo VI, São Lu\'is 65055-310, MA, Brazil}
    \affiliation{Faculdade de F\'isica, Universidade Federal do Par\'a, Av. Augusto Corr\^ea, Guam\'a, Bel\'em, PA 66075-110, Brazil}

\author{W. Spalenza} 
    \email{wspalenza@gmail.com}
    \affiliation{Instituto Federal do Esp\'irito Santo, IFES - Cariacica, ES, Brasil.}

\author{H. Belich} 
    \email{humberto.belich@ufes.br}
    \affiliation{Departamento de F\'isica e Qu\'imica, Universidade Federal do Esp\'irito Santo, Avenida Fernando Ferrari, 514, Goiabeiras, Vit\'oria, Espir\'ito Santo, 29060-900, Brazil.}


\begin{abstract}
The optical signatures of regular compact objects offer a promising avenue for investigating potential deviations from general relativity and exploring the causal nature of spacetime. In this work, we investigate the optical properties of a black-bounce geometry in the framework of modified gravity (MOG), which admits regular black hole and traversable wormhole configurations. We analyze the stability of circular photon orbits through the Gaussian curvature of the optical geometry and gravitational light deflection in the weak- and strong-field regimes using the Gauss--Bonnet and Bozza--Tsukamoto formalisms. We also investigate Einstein rings, observables associated with relativistic images, and the Shapiro time delay. For a fixed mass parameter, our results reveal that the modified gravity parameter enhances weak-field light deflection and the Shapiro time delay while modifying the characteristics of relativistic images. At fixed asymptotic mass $M(1+\alpha)$, instead, the leading-order weak-field observables become independent of $\alpha$, and the critical curve shrinks as $\alpha$ increases. Furthermore, we investigate the optical appearance of these geometries surrounded by geometrically and optically thin accretion disks. For the configurations considered, the modified gravity parameter determines the critical impact parameter, whereas the bounce parameter affects the widths of the lensing and photon rings and the inner region of the images. Both black holes and traversable wormholes can exhibit similar ring structures and central brightness depressions, with more pronounced differences emerging when the emission is concentrated near the event horizon or wormhole throat. Together, these results highlight the complementary role of gravitational lensing and optical appearance in probing the nature of regular compact objects and investigating potential deviations from general relativity.

\end{abstract}
\maketitle



\section{Introduction}\label{sec1}

Black hole (BH) solutions constitute some of the most remarkable predictions of general relativity (GR), providing a theoretical framework for describing compact objects that may arise from the gravitational collapse of sufficiently massive stars. The simplest example is the Schwarzschild solution, which describes a static, spherically symmetric, and asymptotically flat spacetime characterized by an event horizon and a central curvature singularity \cite{INTRO1,Penrose:1964wq,INTRO3,INTRO4}. A richer causal structure arises in the Reissner--Nordstr\"om solution, which incorporates the electric charge as an additional parameter and admits inner and outer horizons in the subextremal regime \cite{Reissner:1916cle,Nordstrom:1918}. The rotating counterparts of these geometries are described by the Kerr and Kerr--Newman solutions, which are stationary and axially symmetric \cite{Kerr:1963ud,Newman:1965my}. Despite their importance in describing astrophysical compact objects, these solutions exhibit curvature singularities, indicating limitations of their classical description in regions of sufficiently strong curvature.

The existence of singularities and the associated geodesic incompleteness constitute important motivations for investigating alternative gravitational theories and extensions of GR, as well as regular geometries within GR itself \cite{Penrose:1964wq,Hawking:1970zqf,Berti:2015itd,Clifton:2011jh,DeFelice:2010aj,Lobo:2008sg,BeltranJimenez:2017doy,Nojiri:2017ncd}. Within the framework of GR, the search for singularity-free geometries has led to the development of a class of solutions known as regular BHs. This line of research was pioneered by the solution proposed by James Bardeen in 1968 \cite{INTRO5}, laying the foundations for the development of several other regular configurations that, over the following decades, significantly expanded the range of solutions available in the literature \cite{Rodrigues:2018bdc,Rodrigues:2017yry,Ayon-Beato:1999kuh,Ayon-Beato:1998hmi,Bronnikov:2000yz,Ayon-Beato:2004ywd,Bronnikov:2000vy,Dymnikova:2004zc,Bronnikov:2017tnz,Culetu:2015cna,Hayward:2005gi,Balart:2014cga,Balart:2014jia,Uchikata:2012zs,PoncedeLeon:2017usu}.

An interesting class of regular spacetimes was introduced by Simpson and Visser \cite{Simpson:2018tsi}, whose geometry, known as a black bounce, allows for different causal structures depending on the value of the regularization parameter $a$. For $a>2M$, the solution corresponds to a wormhole (WH) traversable in both directions, while the limiting case $a=2M$ describes a WH traversable in only one direction, with the throat located at $r=0$. For $0<a<2M$, the geometry describes a regular BH in which the central singularity is replaced by a spacelike bounce located between two symmetrically distributed horizons. The possibility of describing regular BHs and traversable WHs within a single family of geometries has motivated numerous investigations of the gravitational and astrophysical properties of black bounces \cite{Rodrigues:2022rfj,Pereira:2025fvg,Canate:2022gpy,Huang:2019arj,Lobo:2020ffi,Bronnikov:2021uta,Bronnikov:2023aya,Lima:2023arg,Lima:2023jtl,Simpson:2019cer,Franzin:2021vnj,Rodrigues:2023vtm,Fabris:2023opv,Silva:2025fqj,Junior:2022zxo,Pereira:2023lck,Junior:2024vrv,Junior:2024cbb,Pereira:2024gsl,Alencar:2024yvh,Pereira:2024rtv,Pereira:2025xnw,Silva:2026mlo,deSousaSilva:2026kvp,Alencar:2024nxi}.

While the black-bounce construction provides a mechanism for regularizing spacetime, an interesting question arises when this construction is combined with modifications of the gravitational interaction. In particular, the scalar--tensor--vector theory of gravity, commonly referred to as modified gravity (MOG), introduces additional gravitational degrees of freedom and modifies the effective gravitational coupling \cite{Moffat:2005si}. A black-bounce extension of the MOG BH was considered in Ref.~\cite{Nishonov:2024uum}, where the dynamics and collisions of particles were investigated. In addition to the regularization parameter $a$, this geometry incorporates a dimensionless parameter $\alpha$ associated with MOG. The interplay between these parameters modifies the horizon structure, allowing the spacetime to describe regular BHs with different horizon configurations and traversable WHs. A particularly interesting aspect of this geometry is that changes in its causal structure do not necessarily imply changes in the characteristic optical scales associated with unstable circular photon orbits. The model therefore provides a suitable framework for investigating whether geometries with different horizon structures can exhibit similar optical signatures and whether additional information about light propagation can help distinguish them. In particular, the presence of two independent parameters allows us to examine how modifications of the gravitational interaction and spacetime regularization affect different optical observables.

Gravitational lensing constitutes an important tool for investigating the geometry surrounding compact objects through its effects on the trajectories of light rays \cite{Liebes:1964zz,Einstein:1936llh}. In the weak-field regime, light rays propagate at large distances from the gravitational source, whereas in the strong-field regime they can approach unstable circular photon orbits and undergo large deflections. For nondegenerate unstable photon orbits, the deflection angle exhibits a logarithmic divergence as the impact parameter approaches its critical value. Following the pioneering investigations of relativistic images and strong gravitational lensing \cite{darwin1959gravity,darwin1961gravity,1965AJ,Virbhadra:1999nm}, Bozza \cite{Bozza:2002zj} developed a systematic analytical formalism for describing light deflection in the strong-field regime. Subsequently, based on this formalism, Tsukamoto \cite{Tsukamoto:2016jzh} proposed improvements that extended its applicability to different geometries of spacetime. Since then, the phenomenology of gravitational lensing has been explored in various contexts, such as black holes \cite{Eiroa:2002mk,Eiroa:2003jf,Tsukamoto:2016oca,Virbhadra:2022iiy,Afrin:2022ztr,Vagnozzi:2022moj,Ovgun:2025ctx,Ovgun:2019wej,Li:2020wvn,Soares:2023uup,Soares:2024rhp,Pereira:2026lyt}, wormholes \cite{Nakajima:2012pu,Chetouani:1984qdm,Nandi:2006ds,Tsukamoto:2012xs,Nandi:2016ccg,Tsukamoto:2017edq,Tsukamoto:2016zdu,Abe:2010ap,Soares:2025hpy,Pereira:2026ffn}, topological defects \cite{Cheng:2010nd,Man:2012ivp,Soares:2023err}, modified gravity \cite{Sotani:2015ewa,Bhadra:2003zs,Eiroa:2005ag,Gyulchev:2006zg,Shaikh:2017zfl}, regular black holes and black-bounces \cite{He:2024ozb,Eiroa:2013nra,Tsukamoto:2022vkt,Tsukamoto:2021caq,Tsukamoto:2020bjm,Nascimento:2020ime}.

While gravitational lensing provides information about the trajectories of individual light rays, the optical appearance of a compact object also depends on the distribution and radiative properties of the surrounding matter. In particular, geometrically and optically thin accretion disks provide a useful framework for investigating the connection between the null geodesic structure of spacetime and the resulting images, allowing one to distinguish the contributions of the direct emission, lensing ring, and photon ring \cite{Gralla:2019xty}. The optical appearance of compact objects surrounded by thin accretion disks has been investigated in several geometries closely related to the model considered here, including the Simpson--Visser black bounce \cite{Guerrero:2021ues}, the Schwarzschild--MOG BH \cite{Hu:2022lek}, and the charged black bounce \cite{Guo:2021wid}. An important difficulty in the optical characterization of compact objects is that a single observable may not contain sufficient information to distinguish different spacetime geometries. While weak gravitational lensing primarily probes the asymptotic gravitational field, strong gravitational lensing is sensitive to the geometry near unstable circular photon orbits. The propagation time of light signals provides complementary temporal information, whereas the optical appearance of an emitting disk also depends on the gravitational redshift, the distribution of matter, and the mapping between emission points and the observer's screen. Combining these quantities therefore allows us to investigate different aspects of the same spacetime and assess the extent to which similar characteristic optical scales can conceal underlying geometrical differences.

In this work, we investigate how modifications of the gravitational interaction and spacetime regularization manifest themselves in different optical properties of a black-bounce geometry in MOG. Our analysis is guided by two complementary questions: how the parameters $\alpha$ and $a$ affect light propagation in the weak- and strong-field regimes, and to what extent the resulting optical observables can distinguish compact objects with different causal structures. To address these questions, we investigate the horizon structure and circular photon orbits, obtain the gravitational deflection angle using complementary analytical approaches, and determine the corresponding lensing observables and Shapiro time delay. We subsequently connect the strong-deflection analysis with the optical appearance of geometrically and optically thin accretion disks through ray tracing and transfer functions. Particular attention is devoted to configurations with identical or similar critical impact parameters, for which the widths of the lensing and photon rings and the observed intensity distributions provide additional information about the geometry.

The remainder of this paper is organized as follows. In Sec.~II, we introduce the general formalism governing null geodesics in static and spherically symmetric spacetimes. In Sec.~III, we present the black-bounce geometry in MOG and discuss its horizon structure and circular photon orbits. Section~IV is devoted to gravitational light deflection in the weak- and strong-field regimes, including the analysis based on the Gauss--Bonnet approach. In Sec.~V, we investigate gravitational lensing observables and the Shapiro time delay. In Sec.~VI, we analyze the optical appearance of the different geometries surrounded by a thin accretion disk. Finally, in Sec.~VII, we summarize our main results.


\section{General relations}\label{sec2}

We begin by establishing the general formalism governing light propagation in static and spherically symmetric spacetimes described by a line element of the form
\begin{equation}\label{1}
\mathrm{d}s^2= -f(r)\mathrm{d}t^2 + \frac{\mathrm{d}r^2}{f(r)} +\Sigma^2(r)\left(\mathrm{d}\theta^2+\sin^2\theta \,{\mathrm{d}\phi^2}\right),
\end{equation}
where $f(r)$ and $\Sigma(r)$ are functions of the radial coordinate $r$, with $\Sigma(r)$ representing the areal radius. The equations governing geodesic motion can be obtained from the stationary action
\begin{equation}\label{2}
S=\frac{1}{2}\int\mathcal{L}\,\mathrm{d}\lambda,
\end{equation}
where $\lambda$ is an affine parameter and the geodesic Lagrangian is given by
\begin{equation}\label{3}
\mathcal{L}=g_{\mu\nu}\frac{\mathrm{d}x^\mu}{\mathrm{d}\lambda}
\frac{\mathrm{d}x^\nu}{\mathrm{d}\lambda}.
\end{equation}

Owing to the spherical symmetry of the spacetime, we can restrict the motion to the equatorial plane, $\theta=\pi/2$, without loss of generality. The Lagrangian then takes the form
\begin{equation}\label{4}
\mathcal{L}= -f(r)\left(\frac{\mathrm{d}t}{\mathrm{d}\lambda}\right)^2 + \frac{1}{f(r)}\left(\frac{\mathrm{d}r}{\mathrm{d}\lambda}\right)^2 + \Sigma^2(r)\left(\frac{\mathrm{d}\phi}{\mathrm{d}\lambda}\right)^2.
\end{equation}

Since the Lagrangian is independent of the coordinates $t$ and $\phi$, the corresponding Euler--Lagrange equations yield two conserved quantities, namely the energy $E$ and the angular momentum $L$, given by
\begin{equation}\label{5}
L= \Sigma^2(r)\frac{\mathrm{d}\phi}{\mathrm{d}\lambda},  \qquad \qquad E = f(r)\frac{\mathrm{d}t}{\mathrm{d}\lambda}.
\end{equation}

Substituting the conserved quantities in Eq.~\eqref{5} into Eq.~\eqref{4} and imposing the condition for null geodesics, $\mathcal{L}=0$, we obtain the radial equation of motion
\begin{equation}\label{6}
\left(\frac{\mathrm{d}r}{\mathrm{d}\lambda}\right)^2=\left[E^2- \frac{L^2{f(r)}}{\Sigma^2(r)}\right].
\end{equation}

The radial motion can thus be described in terms of an effective energy $\mathcal{E}$ and an effective potential $V_{\text{eff}}$, defined as
\begin{equation}\label{6A}
\mathcal{E}=E^2,\qquad\text{and}\qquad V_{\text{eff}}=\frac{L^2f(r)}{\Sigma^2(r)}.
\end{equation}

The condition for radial motion is $\mathcal{E}\geq V_{\text{eff}}$. We first consider a photon originating in an asymptotically flat region and approaching the compact object until it reaches a radial turning point $r_0$, at which its radial velocity vanishes. For a scattered trajectory, the photon subsequently returns to the same asymptotic region. At the turning point, the condition $V_{\text{eff}}(r_0)=E^2$ yields
\begin{equation}\label{6B}
	\frac{1}{\beta^2}=\frac{f(r_0)}{\Sigma^2 (r_0)} \ ,
\end{equation}
where $\beta=L/E$ is the impact parameter of the light ray. Circular photon orbits in the static region correspond to extrema of the effective potential, satisfying $V_{\text{eff}}(r_m)=E^2$ and
\begin{equation}\label{6C}
	\frac{\mathrm{d}V_{\text{eff}}}{\mathrm{d}r}\Bigg|_{r={r_m}}=0 \ .
\end{equation}

The stability of a circular photon orbit is determined by the second derivative of the effective potential at $r_m$: a local maximum corresponds to an unstable orbit, whereas a local minimum corresponds to a stable one.

For the configurations investigated in this work, the critical impact parameter $\beta_c=\beta(r_m)$ is associated with the unstable circular photon orbit that determines the threshold between scattering and capture or transmission. Light rays arriving from infinity with $\beta>\beta_c$ are scattered back to the same asymptotic region, whereas those with $\beta<\beta_c$ cross the photon sphere and either reach the event horizon in the BH case or pass through the throat in the traversable WH case. In the critical case, $\beta=\beta_c$, the light rays asymptotically approach the unstable circular photon orbit. In the scattering regime, the deflection angle diverges as $r_0\to r_m$ for a nondegenerate unstable photon orbit. In the following sections, we employ this formalism to investigate light propagation in a black-bounce geometry within the framework of MOG.


\section{Black-bounce geometry in MOG}
\label{sec3}

The geometry considered in this work combines the modifications of the gravitational interaction introduced by the scalar--tensor--vector theory of gravity (MOG) \cite{Moffat:2005si} with the regularization of spacetime provided by the black-bounce construction \cite{Simpson:2018tsi}. A black-bounce extension of the MOG BH was considered in Ref.~\cite{Nishonov:2024uum}, where the dynamics and collisions of particles were investigated. Related MOG geometries have also been investigated in several astrophysical contexts, including rotating compact objects, BH shadows, thermodynamic properties, Hawking radiation, accretion disks, and naked singularities \cite{Ahmed:2025ywb,Moffat:2018jmi,Moffat:2015kva,Moffat:2014aja,Jumaniyozov:2026jce,Yasmin:2025drr}.

The geometry is described by the line element in Eq.~\eqref{1}, with the metric functions
\begin{equation}\label{7}
\begin{aligned}
\Sigma^2(r)&=r^2+a^2,\\
f(r)&=1-\frac{2M(1+\alpha)}{\Sigma(r)}+\frac{\alpha(1+\alpha)M^2}{\Sigma^2(r)},
\end{aligned}
\end{equation}
where $M$ denotes the mass parameter, $a$ is the regularization parameter determining the minimum value of the areal radius, $\Sigma(0)=a$, and $\alpha$ is a dimensionless parameter associated with MOG, which modifies the gravitational coupling according to $G=G_N(1+\alpha)$. The radial coordinate extends over $r\in(-\infty,\infty)$, while the angular coordinates are defined in the intervals $\theta\in[0,\pi]$ and $\phi\in(-\pi,\pi]$. For $a>0$, the areal radius never vanishes, and the surface $r=0$ may represent a bounce or a WH throat, depending on the causal structure of the spacetime. Throughout this work, we consider $M>0$ and $\alpha\geq0$, unless otherwise stated.

It is worth noting that the asymptotic behavior of the metric function is given by $f(r)=1-2M(1+\alpha)/r+\mathcal{O}(r^{-2})$ as $r\to+\infty$. Therefore, the mass associated with the asymptotic behavior of the geometry is $M(1+\alpha)$, a distinction that should be taken into account when interpreting the effects of $\alpha$ on the optical observables at fixed $M$.

Several well-known geometries can be recovered from Eq.~\eqref{7}. For $\alpha=0$, the original Simpson--Visser black bounce is recovered, whereas for $a=0$, the geometry reduces to the Schwarzschild--MOG BH. Taking both $\alpha=0$ and $a=0$ yields the Schwarzschild solution. Furthermore, in the limit $M\to0$ with $a\neq0$, the geometry reduces to the Ellis--Bronnikov WH, which is also formally recovered for $\alpha=-1$.

The metric functions in Eq.~\eqref{7} exhibit a formal correspondence with those of the electrically charged black bounce investigated by Franzin et al.~\cite{Franzin:2021vnj}, upon identifying the corresponding mass and squared charge parameters as $M(1+\alpha)$ and $\mathcal{Q}^2=\alpha(1+\alpha)M^2$, respectively. In the present geometry, however, the charge-like contribution originates from the modifications introduced by MOG rather than from an independent electric charge.

It should be emphasized that a derivation of Eq.~\eqref{7} from the STVG field equations, including the matter content required to regularize the geometry, is beyond the scope of the present work. As for other black bounces, since $\Sigma''=a^2/\Sigma^3>0$, the null energy condition is violated and the geometry requires exotic matter. Within GR, static and spherically symmetric metrics of the form of Eq.~\eqref{1} with $\Sigma''>0$ can be supported by a minimally coupled phantom scalar field with a self-interaction potential combined with a magnetically charged nonlinear electrodynamics \cite{Bronnikov:2021uta,Canate:2022gpy,Rodrigues:2023vtm,Alencar:2024yvh}, and this reconstruction procedure applies in particular to Eq.~\eqref{7}. This issue does not affect the analysis of light propagation carried out here: in STVG, the vector charge of a test particle is proportional to its mass, so that photons do not couple to the vector field and follow null geodesics of the metric in Eq.~\eqref{7}.    

An important geometrical feature of this construction is that, when expressed in terms of the areal radius $\Sigma$, the temporal metric function is independent of the regularization parameter $a$. Nevertheless, the radial component of the metric acquires an additional factor associated with the transformation between $r$ and $\Sigma$, and the accessible range of the areal radius is restricted by $\Sigma\geq a$. Consequently, spacetime regularization can modify the radial propagation of light and the global causal structure without necessarily changing the characteristic scales determined by the ratio $f/\Sigma^2$. This property makes the geometry particularly interesting for investigating optical degeneracies and understanding which aspects of light propagation are sensitive to spacetime regularization.

Since our analysis is based on light propagation along null geodesics of the spacetime metric, geometries with identical metric functions are optically degenerate under the same emission and observation prescriptions. Our purpose is therefore not to identify signatures that are exclusive to MOG, but to characterize the optical consequences of the geometry associated with this particular realization of spacetime regularization and modified gravity.

Depending on the values of $a$ and $\alpha$, the geometry may exhibit inner and outer horizons, whose locations on the $r>0$ side are denoted by $r_{h_-}$ and $r_{h_+}$, respectively. These locations are obtained from the condition $f(r)=0$, yielding $r_{h_{\pm}}=\Big[M^2(1+\alpha)(2+\alpha)-a^2\pm2\sqrt{M^4(1+\alpha)^3}\Big]^{1/2}$, whenever the corresponding roots exist. To distinguish the different causal structures admitted by the geometry, it is convenient to rewrite these expressions as $r^2_{h_\pm}=l^2_\pm-a^2$, where $l_\pm=M\Big[(1+\alpha)\pm\sqrt{1+\alpha}\Big]$. The existence of the horizons is thus determined by the relation between the regularization parameter $a$ and the quantities $l_\pm$, which depend on the MOG parameter $\alpha$.

\begin{figure}[t]
\centering
	{\includegraphics[width=\columnwidth]{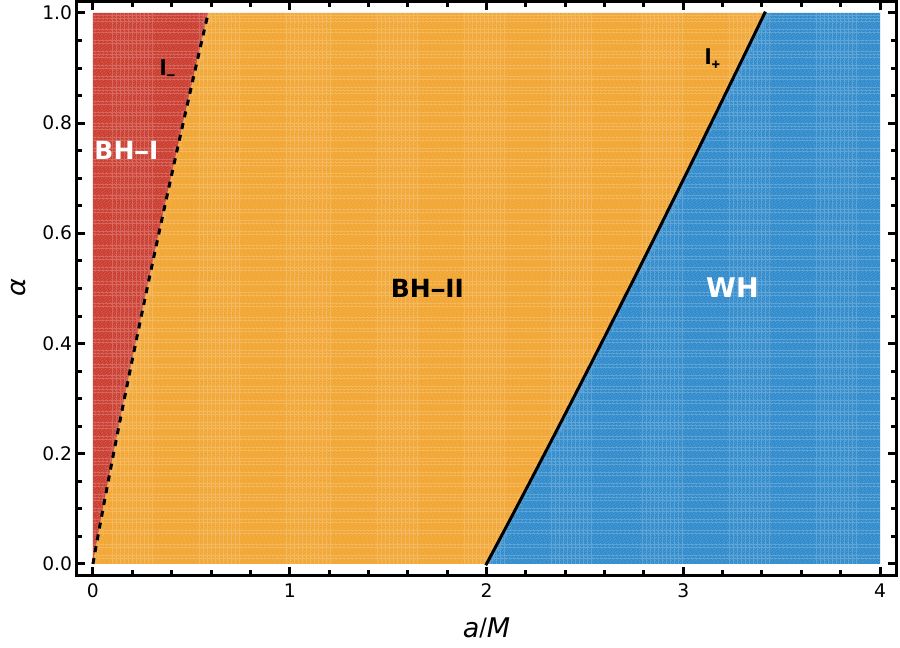}}
    \caption{Classification of the causal structures admitted by the black-bounce geometry in the $(a/M,\alpha)$ parameter space. The curves $a=l_-$ and $a=l_+$ separate the BH-I, BH-II, and WH configurations.}
\label{ESTRU}
\end{figure}

These regions are illustrated in Fig.~\ref{ESTRU} and can be classified according to Table~\ref{tab:spacetime_regions}. Depending on the ratio $a/M$ and the value of $\alpha$, the geometry may describe a traversable WH (blue region), a regular BH with only an outer horizon on each side of the bounce (BH-II, yellow region), or a regular BH with both inner and outer horizons on each side of the bounce (BH-I, red region). The boundaries separating these configurations are determined by $a=l_-$ and $a=l_+$ and therefore depend explicitly on the modified gravity parameter $\alpha$.

\begin{table}[t]
\centering
\caption{Classification of the spacetime structure.}
\label{tab:spacetime_regions}
\begin{tabular}{ccc}
\hline\hline
Range & Type & Structure \\
\hline
$0<a<l_-$ & BH-I &
\shortstack{Inner and outer\\ horizons}\\[1mm]

$l_-<a<l_+$ & BH-II &
Outer horizon only\\[1mm]

$a>l_+$ & WH &
Traversable wormhole\\
\hline\hline
\end{tabular}
\end{table}

In the limit $\alpha=0$, the position of the event horizon of the original Simpson--Visser black bounce is recovered, $r_{hBB}=\sqrt{4M^2-a^2}$, for $a<2M$. Owing to the reflection symmetry of the geometry under $r\to-r$, it is sufficient to consider the positive roots when describing the locations of the horizons and the circular photon orbits away from $r=0$.

Using the condition for circular photon orbits given in Eq.~\eqref{6C}, we find that, in addition to the stationary point of the effective potential at $r=0$ for $a>0$, the nonzero radial coordinates associated with its extrema are given by
\begin{equation}\label{8}
r^2_{m1,m2}=\frac{M^2(1+\alpha)}{2}\left[9+5\alpha\pm3\sqrt{(1+\alpha)(9+\alpha)}\right]-a^2,
\end{equation}
where the upper (lower) sign corresponds to $r_{m1}$ ($r_{m2}$).

These expressions provide possible locations of circular photon orbits, whose physical existence requires real radial coordinates and a positive effective potential. For $\alpha>0$, whenever the root $r_{m2}$ exists at a nonzero radial coordinate, it lies between the inner and outer horizon scales, where $f(r)<0$, and therefore does not correspond to a physical circular photon orbit. The outer photon sphere, located at $r_{m1}$ when this root exists outside the horizon or throat, plays a central role in the analysis of gravitational lensing and optical appearance developed in the following sections. In the WH regime, the throat at $r=0$ also admits a circular photon orbit, whose stability depends on the parameters of the geometry.

In the limits $\alpha=0$ and $\alpha=a=0$, the expression for the outer photon sphere reduces to those of the Simpson--Visser black bounce and the Schwarzschild BH, respectively: $r_{m1BB}=\sqrt{9M^2-a^2}$ and $r_{m1BH}=3M$, provided that the corresponding nonzero root exists.

\begin{figure*}[t]
    \centering
    \includegraphics[width=0.48\textwidth]{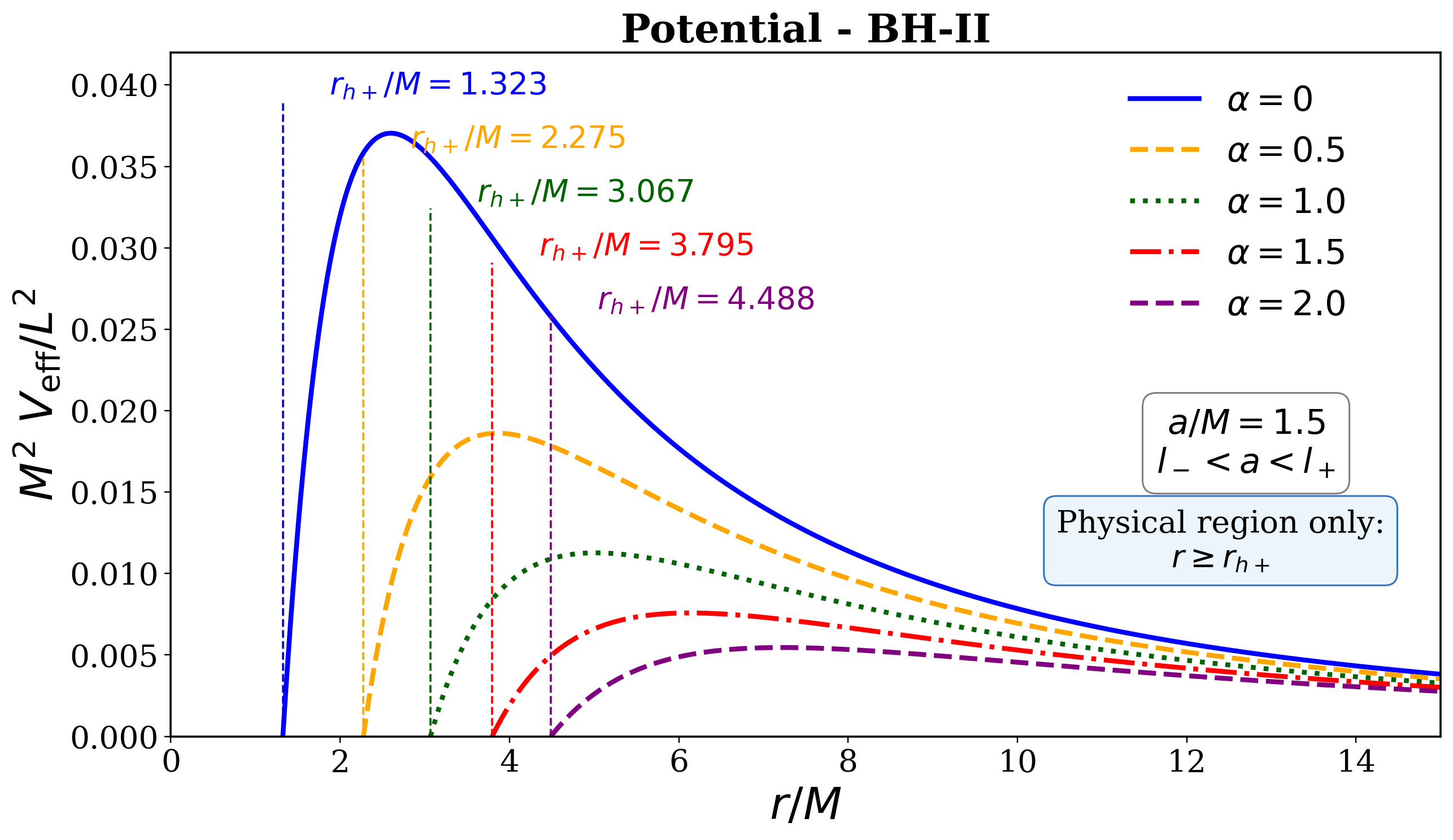}
     \includegraphics[width=0.48\textwidth]{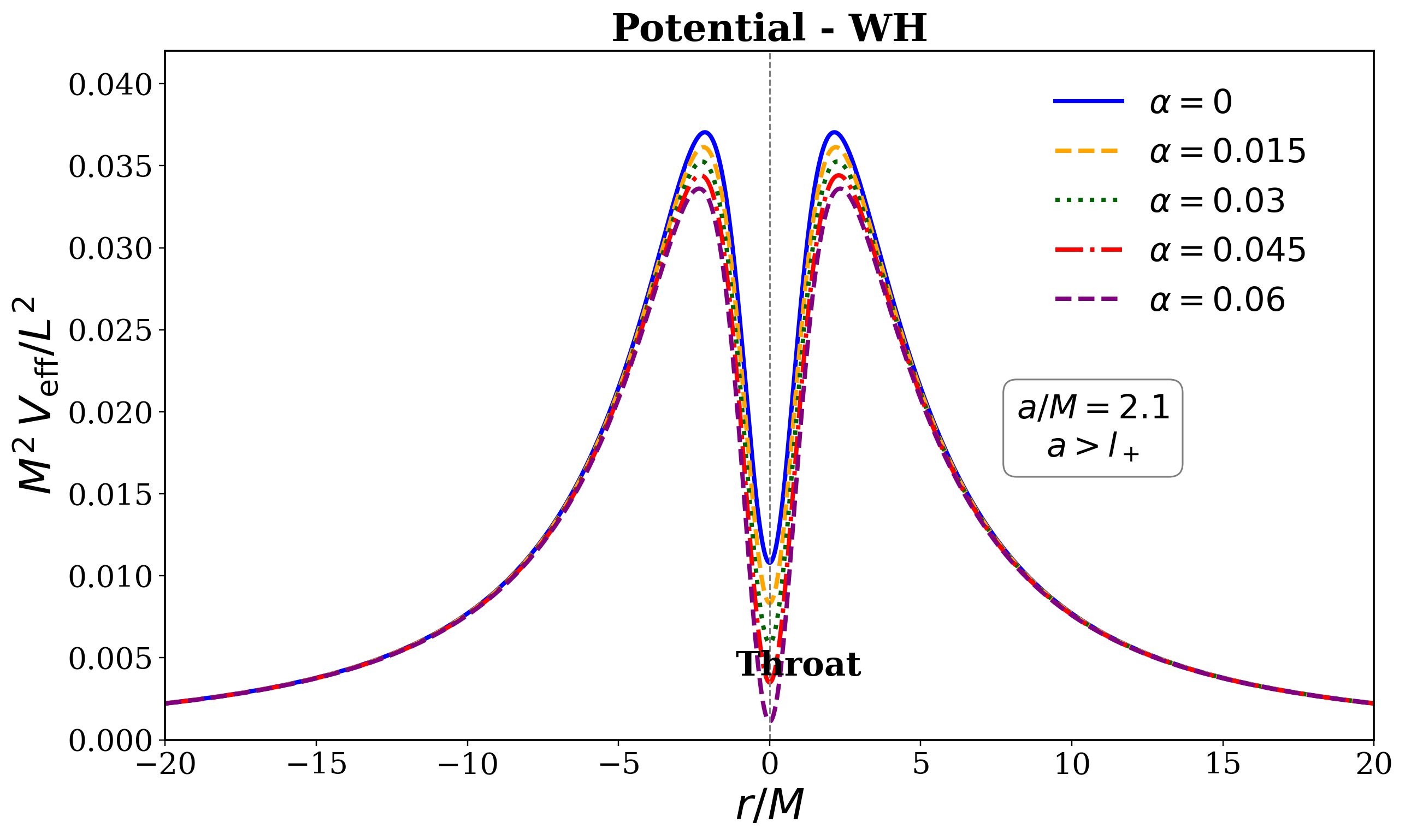}
    \caption{Effective potential \(M^{2}V_{\mathrm{eff}}/L^{2}\) as a function of the normalized radial coordinate \(r/M\) for different values of the modified gravity parameter \(\alpha\). Left panel: BH-II configuration with \(a/M=1.5\). Right panel: traversable wormhole configuration with \(a/M=2.1\), where \(r=0\) corresponds to the throat. The curves illustrate the influence of \(\alpha\) on the height and location of the extrema of the effective potential.}
    \label{POTENTIAL}
\end{figure*}

We now employ the effective potential defined in Eq.~\eqref{6A} to investigate the properties of null geodesics in the two regimes emphasized throughout this manuscript: the BH-II and traversable WH configurations. The corresponding effective potentials are shown in the left and right panels of Fig.~\ref{POTENTIAL}, respectively.

For the BH-II configuration, we adopt $a=1.5M$. Increasing $\alpha$ modifies both the position of the outer horizon $r_{h_+}$ and the location and height of the maximum of the effective potential. For this value of $a$, the geometry remains in the BH-II regime for $0\leq\alpha<\alpha_{\rm crit}$, where $\alpha_{\rm crit}\approx2.3229$ corresponds to the boundary between the BH-II and BH-I configurations.

For the WH configuration, shown in the right panel, we adopt $a=2.1M$, for which the traversable WH regime is restricted to $0\leq\alpha<\alpha_{\rm crit}$, with $\alpha_{\rm crit}\approx0.0670$ corresponding to the boundary between the WH and BH-II configurations. The effective potential exhibits two symmetric maxima associated with unstable circular photon orbits and a local minimum at the throat associated with a stable circular photon orbit. In this case, as the modified gravity parameter increases and approaches its critical value, the minimum of the potential is progressively shifted toward zero.

The properties of these extrema are particularly relevant for the investigation of light propagation, since they determine the critical behavior of null geodesics and consequently influence gravitational lensing and the formation of optical images.

\section{\label{sec5}Lensing phenomena}

To characterize light propagation over different gravitational regimes, we employ three complementary analytical approaches. In the weak-field regime, the direct integration of the null geodesic equations provides a perturbative description of the deflection angle, while the Gauss--Bonnet approach offers a geometrical interpretation in terms of the curvature of the optical manifold and provides a consistency check of the resulting expansion. The optical geometry also allows us to characterize the stability of circular photon orbits. In the strong-field regime, where the deflection angle becomes large and the weak-field expansion is no longer applicable, we employ the Bozza--Tsukamoto formalism to characterize the logarithmic behavior of the deflection angle near the critical impact parameter. The resulting coefficients will subsequently be used to investigate both relativistic lensing observables and the structure of optical images.

\subsection{Expansion for light deflection in the weak-field limit}\label{sec51}

We begin by investigating gravitational light deflection in the weak-field regime using the null geodesic equations. Substituting the metric functions given in Eq.~\eqref{7} into Eq.~\eqref{6B}, we obtain the impact parameter in terms of the radial turning point $r_0$,
\begin{equation}\label{10}
   \frac{1}{\beta^2(r_0)}= \frac{1}{r^2_0+a^2}\Bigg[1-\frac{2M\Big(1+\alpha\Big)}{\sqrt{r^2_0 +a^2}}+\frac{M^2\alpha\Big(1+\alpha\Big)}{r^2_0 +a^2}\Bigg].
\end{equation}

Combining the conserved angular momentum in Eq.~\eqref{5} with the radial equation of motion in Eq.~\eqref{6}, we obtain, for the outgoing branch of the photon trajectory,
\begin{equation}\label{12}
	\Bigg(\frac{\mathrm{d}r}{\mathrm{d}\phi}\Bigg)= \frac{\Sigma^2(r)}{L}\Bigg[E^2-\frac{L^2\,f(r)}{\Sigma^2(r)}\Bigg]^{1/2} .
\end{equation}

For a light ray that originates at infinity, reaches the turning point $r_0>0$, and subsequently returns to the same asymptotic region, the angular variations along the incoming and outgoing branches are identical. Therefore, the total change in the angular coordinate along the photon trajectory is given by
\begin{equation}\label{13}
    \Delta\phi= 2\,\int^{\infty}_{r_0}\,\frac{dr}{\Sigma^2}\Bigg[\frac{1}{\beta^2}-\frac{f(r)}{\Sigma^2}\Bigg]^{-1/2},
\end{equation}

To facilitate the analytical treatment of Eq.~\eqref{13}, we introduce the inverse areal radius $u=1/\sqrt{r^2+a^2}$. Under this transformation, the integration limits become $u=0$ at infinity and $u=u_0=1/\sqrt{r_0^2+a^2}$ at the turning point. Consequently, Eq.~\eqref{13} can be rewritten as
\begin{equation}\label{14}
\begin{aligned}
\Delta\phi={}&2\int_0^{u_0}
\frac{\mathrm{d}u}{\sqrt{1-a^2u^2}}\\
&\times\left[
\frac{1}{\beta^2(r_0)}-u^2
+\zeta_1u^3-\zeta_2u^4
\right]^{-1/2}.
\end{aligned}
\end{equation}
where $\zeta_1=2M(1+\alpha)$ and $\zeta_2=M^2\alpha(1+\alpha)$.

To obtain the deflection angle in the weak-field regime, we first express Eq.~\eqref{10} in terms of $u_0$, yielding $\beta^{-2}=u_0^2\big[1-\zeta_1u_0+\zeta_2u_0^2\big]$. In this regime, the impact parameter is much larger than the characteristic length scales of the geometry, such that $M(1+\alpha)/\beta\ll1$ and $a/\beta\ll1$. Expanding the integrand in Eq.~\eqref{14} and expressing the result in terms of the impact parameter, we retain contributions up to second order in $M$ and $a$, together with the leading mixed contribution proportional to $Ma^2$. The resulting deflection angle, defined as $\delta\phi=\Delta\phi-\pi$, is given by
\begin{equation}\label{15}
\begin{aligned}
\delta\phi={}&\frac{4M(1+\alpha)}{\beta}+\frac{a^2\pi}{4\beta^2}\\
&+\frac{3M^2\pi(1+\alpha)(5+4\alpha)}{4\beta^2}
+\frac{8Ma^2(1+\alpha)}{3\beta^3}.
\end{aligned}
\end{equation}

Equation~\eqref{15} explicitly exhibits the contributions associated with the modified gravity parameter $\alpha$ and the regularization parameter $a$. At fixed $M$, $a$, and $\beta$, increasing $\alpha$ enhances the mass-dependent contributions to the deflection angle. The term proportional to $a^2/\beta^2$, on the other hand, is independent of $\alpha$ and originates exclusively from the regularization of the geometry. The leading mixed contribution couples the effects of both parameters.

In the limit $\alpha=0$, we recover the deflection angle associated with the original Simpson--Visser black bounce, which can be written, within the approximation adopted here, as \cite{Nascimento:2020ime,Soares:2025hpy}
\begin{eqnarray}\label{16}
\delta\phi_{BB}= \frac{4M}{\beta} + \frac{15\pi{M^2}}{4\beta^2}+ \frac{\pi{a^2}}{4\beta^2}+\frac{8Ma^2}{3\beta^3}.
\end{eqnarray}

The first two terms in Eq.~\eqref{16} reproduce the Schwarzschild deflection angle up to second order in the mass, whereas the remaining terms arise from the regularization of the geometry. Since these contributions are positive, the angular deflection associated with the black-bounce geometry is expected to be greater than that obtained in Schwarzschild spacetime.


\subsection{The Gauss--Bonnet approach}\label{sec6}

In this subsection, we investigate gravitational light deflection in the weak-field regime using the Gauss--Bonnet method \cite{Gibbons:2008rj}, providing an independent geometrical approach to the results obtained in Sec.~\ref{sec51}. Briefly, the application of the Gauss--Bonnet method in the weak-field regime consists of relating the global properties of the optical geometry to the null trajectories of light.

Before calculating the deflection angle, we examine the stability of the circular photon orbits discussed in Sec.~\ref{sec3}. For this purpose, we consider the Gaussian curvature of the optical geometry associated with the spacetime under consideration. As discussed below, the sign of the Gaussian curvature evaluated at a circular photon orbit provides a criterion for determining its stability.

\subsubsection{Stability of the critical orbits}

The trajectories associated with critical photon orbits are directly related to the properties and geometric structure of the optical manifold of the spacetime. The stability of these orbits is determined by the response of nearby null geodesics to small radial perturbations. For unstable photon orbits, arbitrarily small perturbations may cause photons to depart from the circular trajectory and propagate toward other regions of spacetime.
In contrast, for stable photon orbits, small perturbations do not lead to an immediate departure from the vicinity of the critical radius, allowing the photon trajectories to remain confined around the corresponding circular orbit.

This behavior can be interpreted geometrically in terms of the Gaussian curvature $\mathcal{K}(r)$ associated with the optical geometry. In the static region of a spherically symmetric spacetime, the stability of circular photon orbits can be characterized by the Gaussian curvature evaluated at their respective radial coordinates \cite{Qiao:2024qsf,AraujoFilho:2024xhm}. By imposing the null condition $\mathrm{d}s^2=0$ on the line element in Eq.~\eqref{1}, we obtain the two-dimensional optical metric governing light propagation in the equatorial plane,
\begin{equation}\label{GB1}
d\sigma^2=\mathrm{d}t^2 = \tilde{\gamma}_{ij}\mathrm{d}x^i \mathrm{d}x^j = \frac{\mathrm{d}r^2}{f^2(r)}+\frac{\Sigma^2(r)\mathrm{d\phi^2}}{f(r)}.
\end{equation}

Here, the indices $i$ and $j$ denote exclusively the spatial directions, while $\tilde{\gamma}_{ij}$ represents the components of the induced metric in the optical geometry. The optical metric is defined in the static regions of spacetime, where $f(r)>0$. Its Gaussian curvature can be expressed in terms of the metric functions as follows \cite{Gibbons:2008rj,Jusufi:2017lsl,AraujoFilho:2025zaj}:
\begin{equation}\label{GB2}
\mathcal{K}(r) = \frac{R}{2} = - \frac{f^{3/2}(r)}{\Sigma(r)}\frac{\mathrm{d}}{\mathrm{d}{r}}\Bigg[f(r)\frac{\mathrm{d}}{\mathrm{d}r}\Bigg(\frac{\Sigma(r)}{\sqrt{f(r)}}\Bigg)\Bigg],
\end{equation}
where $R$ denotes the Ricci scalar associated with the two-dimensional optical metric.

Several previous studies have demonstrated that the behavior of circular photon trajectories under small perturbations can be characterized by the Gaussian curvature $\mathcal{K}(r)$ of the optical manifold. When evaluated at the position of a circular photon orbit, $\mathcal{K}(r_m)>0$ corresponds to a stable orbit, whereas $\mathcal{K}(r_m)<0$ corresponds to an unstable one \cite{Qiao:2022jlu,Heidari:2025iiv,Qiao:2022hfv,AraujoFilho:2024rcr}. This geometrical criterion is consistent with the stability conditions obtained from the extrema of the effective potential in Sec.~\ref{sec2}. The vanishing of the Gaussian curvature at a circular photon orbit requires a separate analysis, since its sign alone is insufficient to determine the stability of a degenerate orbit.

\begin{figure*}[t]
    \centering
    \includegraphics[width=0.96\textwidth]{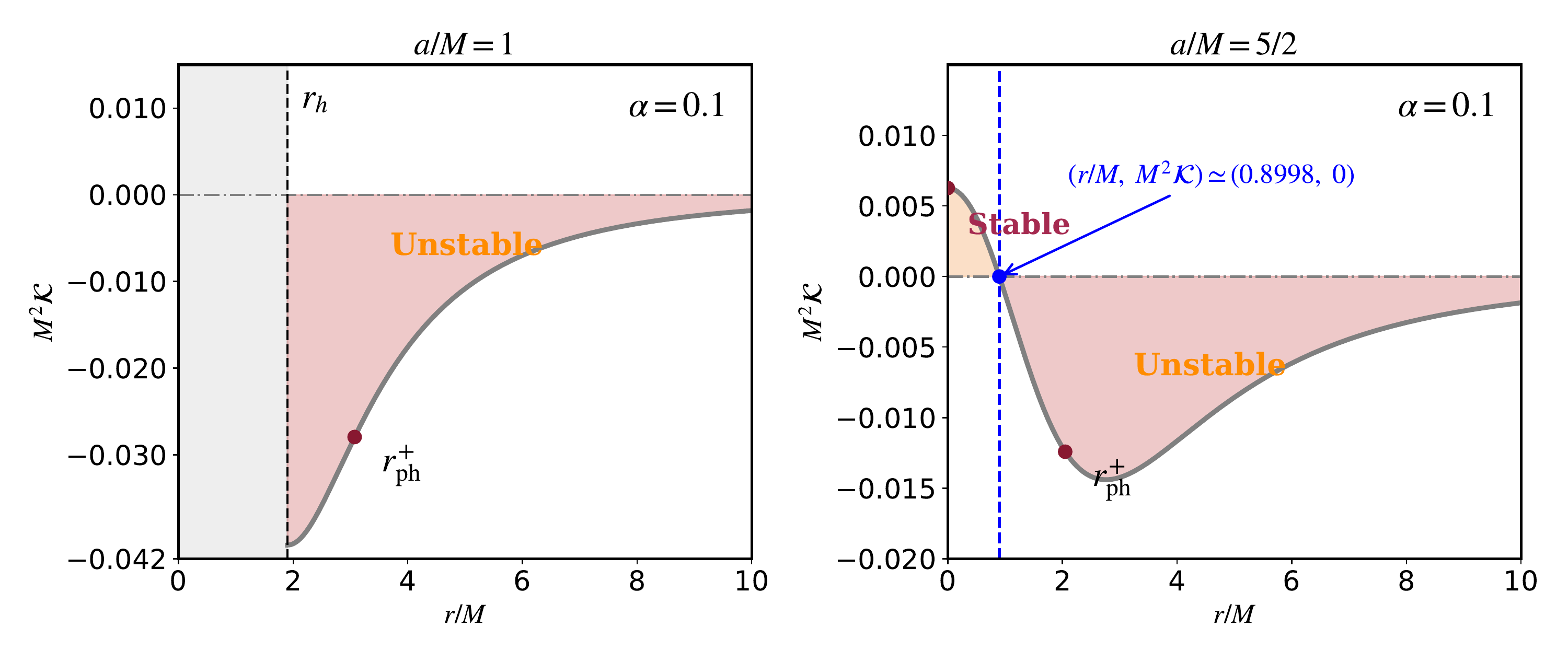}
    \caption{Gaussian curvature of the optical geometry as a function of $r/M$ for $\alpha=0.1$, considering $a/M=1$ (left panel) and $a/M=5/2$ (right panel). The positions of the circular photon orbits and the regions with positive and negative Gaussian curvature are indicated.}
    \label{ESTABILIDADE}
\end{figure*}

Figure~\ref{ESTABILIDADE} illustrates the behavior of the Gaussian curvature for the BH-II and WH configurations. The outer photon-sphere radius is denoted in this figure by $r_{\rm ph}^{+}$, which corresponds to $r_{m1}$ defined in Sec.~\ref{sec3}.
In both cases, we fix the modified gravity parameter at $\alpha=0.1$, adopting, respectively, $a=M$ for the BH-II regime and $a=2.5M$ for the WH regime.
The BH-II regime is illustrated in the left panel of Fig.~\ref{ESTABILIDADE}. For the chosen parameter values, the Gaussian curvature is negative throughout the exterior region, including the position of the outer photon sphere, thereby confirming the instability of the corresponding circular photon orbit.

The right panel shows the Gaussian curvature for the WH configuration. In contrast to the BH-II case, the Gaussian curvature is positive in the vicinity of the throat and changes sign at approximately $r/M\simeq0.8998$, as indicated by the blue vertical dashed line. In particular, the positive Gaussian curvature at the throat confirms the stability of the circular photon orbit located at $r=0$, whereas the negative Gaussian curvature at the outer photon sphere indicates its instability. Owing to the reflection symmetry of the geometry, the corresponding photon sphere on the opposite side of the throat is also unstable.

These results are consistent with the behavior of the effective potential discussed in Sec.~\ref{sec3}, where the WH configurations considered exhibit a local minimum at the throat and two symmetric maxima associated with unstable circular photon orbits.

\subsubsection{Weak deflection angle}

In the weak-field regime, light deflection can be determined through a geometric approach based on the Gauss--Bonnet theorem \cite{Gibbons:2008rj}. Within this formalism, the Gaussian curvature given in Eq.~(\ref{GB2}) is directly incorporated into the calculation of the deflection angle. For the two-dimensional optical metric given in Eq.~\eqref{GB1}, the corresponding surface element is
\begin{equation}\label{GB3}
\mathrm{d}S = \sqrt{\Tilde{\gamma}} \, \mathrm{d} r \mathrm{d}\phi = \frac{\Sigma(r)}{f^{3/2}(r)} \, \mathrm{d} r \mathrm{d}\phi.
\end{equation}

To evaluate the deflection angle, we adopt the same weak-field approximation employed in Sec.~\ref{sec51}, namely, $M(1+\alpha)/\beta\ll1$ and $a/\beta\ll1$, in accordance with previous applications of the Gauss--Bonnet theorem to gravitational lensing \cite{Pereira:2026lyt,Jusufi:2017lsl,Jusufi:2017hed,Ovgun:2018ran,Ono:2018jrv,Ovgun:2019wej}. We retain contributions up to second order in $M$ and $a$, together with the leading mixed contribution proportional to $Ma^2$. Such an approximation is commonly employed in studies of light deflection in the weak-field regime and has been extensively used in related investigations \cite{Filho:2024zxx,AraujoFilho:2025hnf,AraujoFilho:2024mvz,Filho:2024tgy,AraujoFilho:2026jbl}.

To obtain the deflection angle at the desired perturbative orders, corrections to the leading-order photon trajectory must be taken into account, following the approach discussed in Ref.~\cite{Jusufi:2017lsl}. Within the approximation adopted here, the deflection angle can be obtained by integrating the Gaussian curvature over the region exterior to the photon trajectory, yielding
\begin{equation}\label{GB4}
\begin{aligned}
\delta\phi&\simeq -\int_0^\pi\int_{r(\phi)}^\infty\mathcal K\,\mathrm dS
\simeq \frac{4M(1+\alpha)}{\beta}+\frac{a^2\pi}{4\beta^2}\\
&\quad+\frac{3M^2\pi(1+\alpha)(5+4\alpha)}{4\beta^2}
+\frac{8Ma^2(1+\alpha)}{3\beta^3},
\end{aligned}
\end{equation}
where the perturbative expression for the radial coordinate along the photon trajectory is given by
\begin{equation}\label{GB5M}
\begin{aligned}
\frac{1}{r(\phi)}={}&
\frac{\sin\phi}{\beta}
+\frac{M(1+\alpha)(1-\cos\phi)^2}{\beta^2}\\
&+\frac{\sin\phi}{16\beta^3}
\Big[7a^2+M^2(1+\alpha)(5-4\alpha)\Big]\\
&-\frac{\sin(3\phi)}{16\beta^3}
\Big[a^2+M^2(1+\alpha)(3+4\alpha)\Big]\\
&+\frac{2M^2(1+\alpha)^2\sin(2\phi)}{\beta^3}\\
&-\frac{\phi\cos\phi}{4\beta^3}
\Big[a^2+3M^2(1+\alpha)(5+4\alpha)\Big].
\end{aligned}
\end{equation}

\begin{figure*}[t]
    \centering
    \includegraphics[width=0.48\textwidth]{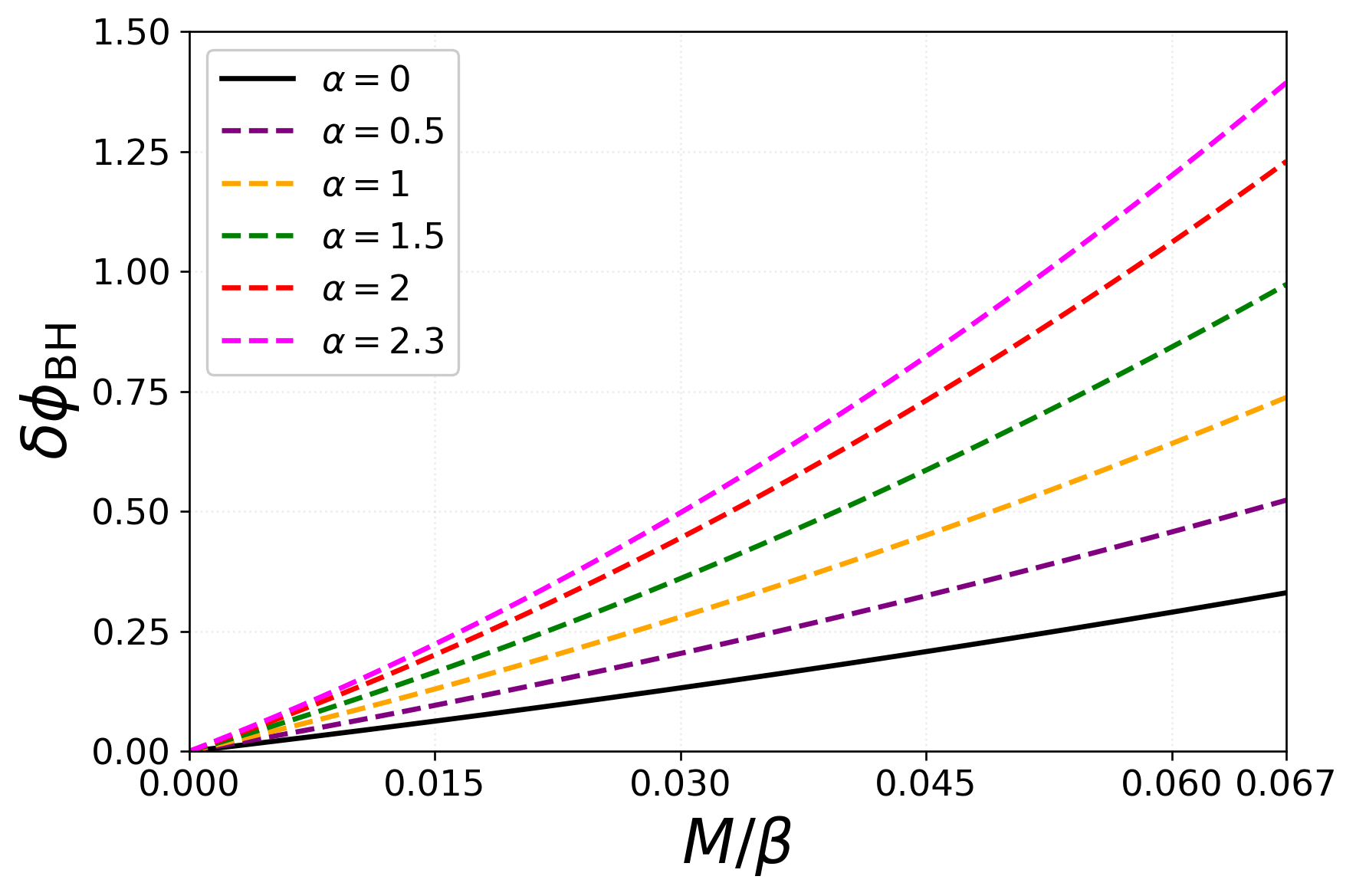}
    \includegraphics[width=0.48\textwidth]{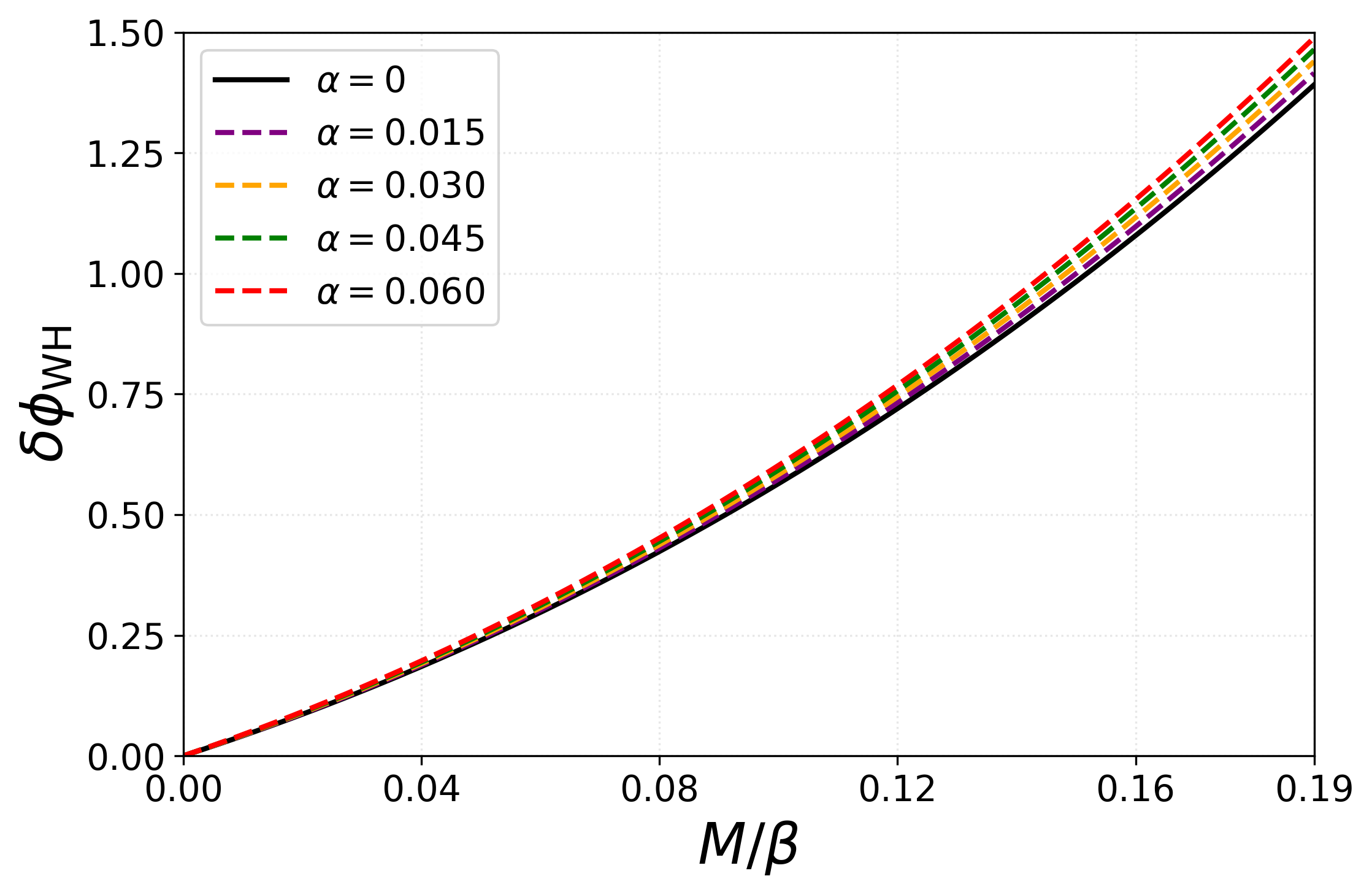}
    \caption{Weak-field deflection angle as a function of $M/\beta$ for different values of the modified gravity parameter $\alpha$, considering $a/M=1.5$ (left panel) and $a/M=2.1$ (right panel).}
    \label{DESVIOFRACO}
\end{figure*}

Comparing Eqs.~\eqref{15} and \eqref{GB4}, we find that the expressions obtained from the null geodesic equations and the Gauss--Bonnet approach coincide at the perturbative orders considered. This agreement provides a consistency check of the analytical results obtained through the two complementary approaches.

Figure~\ref{DESVIOFRACO} shows the weak-field deflection angle as a function of $M/\beta$ for different values of the modified gravity parameter $\alpha$. We adopt $a=1.5M$ in the left panel and $a=2.1M$ in the right panel, corresponding to the BH-II and WH configurations, respectively, within their allowed parameter ranges discussed in Sec.~\ref{sec3}. In both panels, the solid black curves correspond to the original Simpson--Visser geometry ($\alpha=0$), whereas the dashed curves illustrate the effects of positive values of $\alpha$.

For both configurations, the deflection angle increases with $\alpha$ at fixed $M$, $a$, and $\beta$, in agreement with the analytical expressions obtained above. The smaller variation observed in the WH case is consistent with the more restricted range of $\alpha$ required to preserve the traversable WH configuration. In both cases, the deflection angle approaches zero as $M/\beta\to0$, as expected from the asymptotic flatness of the geometry. The quantitative validity of these results is restricted to the weak-field domain in which the perturbative conditions adopted above are satisfied.


\subsection{Deflection of light in the strong-field limit}\label{sec32}

This subsection is devoted to the analysis of the gravitational deflection of light in the strong-field limit. To this end, we adopt the formalism originally developed by Bozza \cite{Bozza:2002zj} and subsequently improved by Tsukamoto \cite{Tsukamoto:2016jzh}. We consider scattered light rays approaching the outer unstable photon sphere from the asymptotic region, corresponding to the limit $\beta\to\beta_c^{+}$. Introducing the variable transformation $z=1-r_0/r$ into Eq.~\eqref{13}, we obtain
\begin{equation}\label{GB5}
\Delta\phi(r_0)=\int^1_0 \frac{2r_0{\mathrm{d}z}}{\sqrt{G(z,r_0)}},
\end{equation}
where
\begin{equation}\label{GB6}
G(z,r_0)=(1-z)^4
\left[
\frac{\Sigma^4}{\beta^2}
-\Sigma^2+\zeta_1\Sigma-\zeta_2
\right],
\end{equation}
where $\Sigma$ is evaluated at $r=r_0/(1-z)$.

The turning point $r=r_0$ corresponds to $z=0$, at which $G(0,r_0)=0$ by virtue of Eq.~\eqref{10}. Expanding $G(z,r_0)$ around $z=0$, we obtain
\begin{eqnarray}\label{GB7}
   G(z,r_0)=\Lambda_1(r_0)z+\Lambda_2(r_0)z^2+\mathcal{O}(z^3),
\end{eqnarray}
where the expansion coefficients $\Lambda_1$ and
$\Lambda_2$ are given by
\begin{equation}\label{GB8}
\Lambda_1(r_0)=\frac{2r_0^2}{\eta^2}
\left(\eta^2-\frac{3}{2}\zeta_1\eta
+2\zeta_2\right),
\end{equation}
and
\begin{equation}\label{GB9}
\begin{aligned}
\Lambda_2(r_0)=&-\frac{r_0^2}{\eta^4}
\Big[
\eta^2(r_0^2+5a^2)+2\zeta_2(3r_0^2+5a^2)\\
&-\frac{3\zeta_1\eta}{2}(2r_0^2+5a^2)
\Big],
\end{aligned}
\end{equation}
with $\eta=\Sigma(r_0)$.

By evaluating Eq.~\eqref{GB9} at the outer photon sphere and using the circularity condition in Eq.~\eqref{6C}, the coefficient $\Lambda_2(r_{m1})$ can be expressed in the compact form
\begin{equation}\label{GB10}
\Lambda_2(r_{m1})=
\frac{r_{m1}^{4}}{r_{m1}^{2}+a^{2}}
\left[
1-\frac{2M^{2}\alpha(1+\alpha)}{r_{m1}^{2}+a^{2}}
\right].
\end{equation}

As a consistency check, in the limit $\alpha\to0$, we recover the corresponding coefficients for the Simpson--Visser spacetime, namely, $\Lambda_{1SV}(r_{m1})=0$ and $\Lambda_{2SV}(r_{m1})=(9M^2-a^2)^2/(9M^2)$.

The strong-field regime is characterized by the limit $\beta\to\beta_c^{+}$, in which the turning point approaches the outer photon sphere, $r_0\to r_{m1}^{+}$. In this limit, $\Lambda_1(r_0)$ vanishes, whereas $\Lambda_2(r_{m1})$ remains positive for the nondegenerate unstable photon spheres considered here. Consequently, the integrand in Eq.~\eqref{GB5} behaves as $1/z$ near $z=0$, giving rise to a logarithmic divergence. Following the Bozza--Tsukamoto formalism, we decompose the total angular variation into a regular contribution, $\Delta\phi_R(r_0)$, and a divergent contribution, $\Delta\phi_D(r_0)$, as
\begin{eqnarray}\label{GB11}
\Delta\phi(r_0) = \Delta\phi_R(r_0) + \Delta\phi_D(r_0).
\end{eqnarray}

Thus, the divergent part is defined by
\begin{equation}\label{GB12}
\begin{aligned}
&\Delta\phi_D(r_0)=\int_0^1\frac{2r_0\,\mathrm dz}{\sqrt{\Lambda_1(r_0)z+\Lambda_2(r_0)z^2}}\\
&=\frac{4r_0}{\sqrt{\Lambda_2(r_0)}}\log\Bigg[
\frac{\sqrt{\Lambda_2(r_0)}+\sqrt{\Lambda_1(r_0)+\Lambda_2(r_0)}}{\sqrt{\Lambda_1(r_0)}}\Bigg].
\end{aligned}
\end{equation}

In the limit $r_0\to r_{m1}^{+}$, the divergent contribution therefore behaves as
\[
\Delta\phi_D(r_0)\simeq
-\frac{2r_{m1}}{\sqrt{\Lambda_2(r_{m1})}}
\log\left[
\frac{\Lambda_1(r_0)}{4\Lambda_2(r_{m1})}
\right].
\]

To express the divergent contribution in terms of the impact parameter, we expand $\Lambda_1(r_0)$ and $\beta(r_0)$ around the outer photon-sphere radius. For this purpose, Eq.~\eqref{GB8} can be conveniently rewritten in the factorized form
\begin{eqnarray}\label{GB13}
    \Lambda_1(r_0)= \frac{2r^2_0}{\eta^2}\Bigg[\Big(\eta-q_1\Big)\Big(\eta-q_2\Big)\Bigg],
\end{eqnarray}
where
\begin{equation}\label{GB14}
\begin{aligned}
q_1&=\frac{3M(1+\alpha)}{2}+\frac{\sqrt{M^2(1+\alpha)(9+\alpha)}}{2},\\
q_2&=q_1-\sqrt{M^2(1+\alpha)(9+\alpha)},\quad
\eta^2=r_0^2+a^2.
\end{aligned}
\end{equation}

Expanding the impact parameter given by Eq.~\eqref{10} around $r_0=r_{m1}$ and using the factorized expression in Eq.~\eqref{GB13}, we obtain the following approximation for $\Lambda_1(r_0)$ near the outer photon sphere:
\begin{equation}\label{GB15}
\begin{aligned}
\Lambda_1(r_0)&\simeq{}
\frac{4\Omega r_{m1}^2}{(1+\alpha)\Omega_1}
\left(\frac{\beta}{\beta_c}-1\right)^{1/2}\\
&\times\left[
\left(\frac{\beta}{\beta_c}-1\right)^{1/2}
+\left(
\frac{\Omega_1(1+\alpha)(9+\alpha)}
{\Omega(4\alpha+\Omega_1)}
\right)^{1/2}
\right].
\end{aligned}
\end{equation}
where the above coefficients are defined as $\Omega=(1+\alpha)\Big(3+\alpha+\sqrt{(1+\alpha)(9+\alpha)}\Big)$ and $\Omega_1=\Big(9+\alpha+3\sqrt{(1+\alpha)(9+\alpha)}\Big)$.

Substituting Eq.~\eqref{GB15} into the asymptotic expression for the divergent contribution, we obtain
\begin{equation}\label{GB16}
\begin{split}
\Delta\phi_D(r_0)\simeq{}&-\frac{r_{m1}}{\sqrt{\Lambda_2(r_{m1})}}\log\Big(\Pi_2\Big)\\
&+\frac{2r_{m1}}{\sqrt{\Lambda_2(r_{m1})}}\log\Bigg(\frac{4\Lambda_2(r_{m1})}{\Pi_1(\Pi_2^{1/2}+\Pi_3)}\Bigg),
\end{split}
\end{equation}
where the quantities $\Pi_1$, $\Pi_2$, and $\Pi_3$ are defined as
\begin{equation}\label{GB17}
\begin{split}
\Pi_1&=\Bigg[\frac{2\Omega\Big(-2a^2+M^2(1+\alpha)(4\alpha+\Omega_1)\Big)}{(1+\alpha)\Omega_1}\Bigg],\\
\Pi_2&=\Bigg(\frac{\sqrt{2\Omega}\beta}{M(1+\alpha)(4\alpha+\Omega_1)}-1\Bigg),\\
\Pi_3&=\Bigg(\frac{\Omega_1(1+\alpha)(9+\alpha)}{\Omega(4\alpha+\Omega_1)}\Bigg)^{1/2}.
\end{split}
\end{equation}

Notice that $\Pi_2=\beta/\beta_c-1$, which explicitly determines the logarithmic divergence of the deflection angle as $\beta\to\beta_c^{+}$. In this limit, the second logarithmic term in Eq.~\eqref{GB16} approaches a finite value obtained by setting $\Pi_2=0$.

The regular contribution is obtained by subtracting the divergent integrand from the original integrand in Eq.~\eqref{GB5}. In the limit $r_0\to r_{m1}$, it is given by the convergent integral
\begin{eqnarray}\label{GB18}
\Delta\phi_R(r_{m1})=
\int^1_0
\left[
\frac{2r_{m1}}{\sqrt{G(z,r_{m1})}}
-\frac{2r_{m1}}{z\sqrt{\Lambda_2(r_{m1})}}
\right]\mathrm{d}z.
\end{eqnarray}

Unlike the divergent contribution, the regular contribution remains finite at the photon sphere and is evaluated numerically. Combining both contributions, the deflection angle in the strong-field limit is obtained as $\delta\phi\simeq\Delta\phi_D(r_0)+\Delta\phi_R(r_{m1})-\pi$. These expressions will be employed in Sec.~\ref{sec7} to determine the observables associated with relativistic images.

\begin{figure*}[t]
    \centering
    \includegraphics[width=0.48\textwidth]{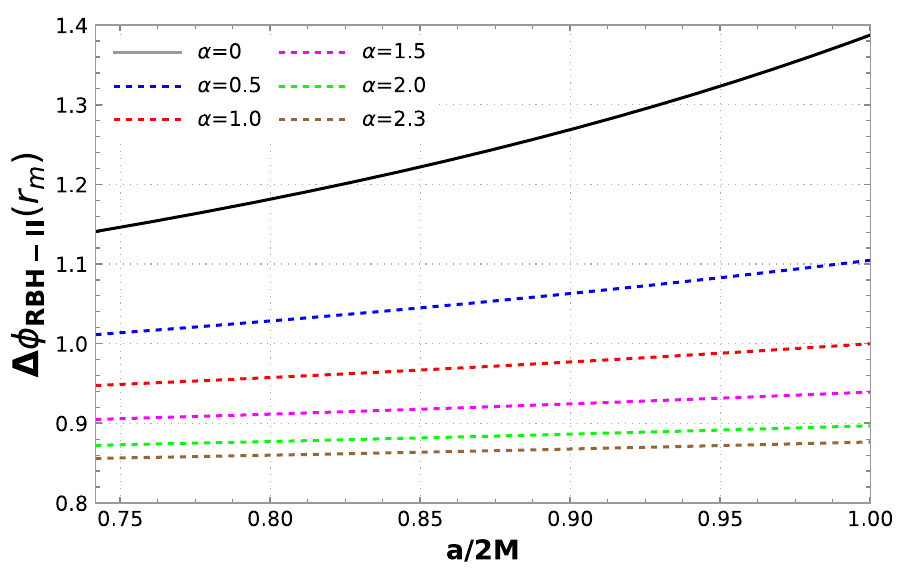}
    \includegraphics[width=0.48\textwidth]{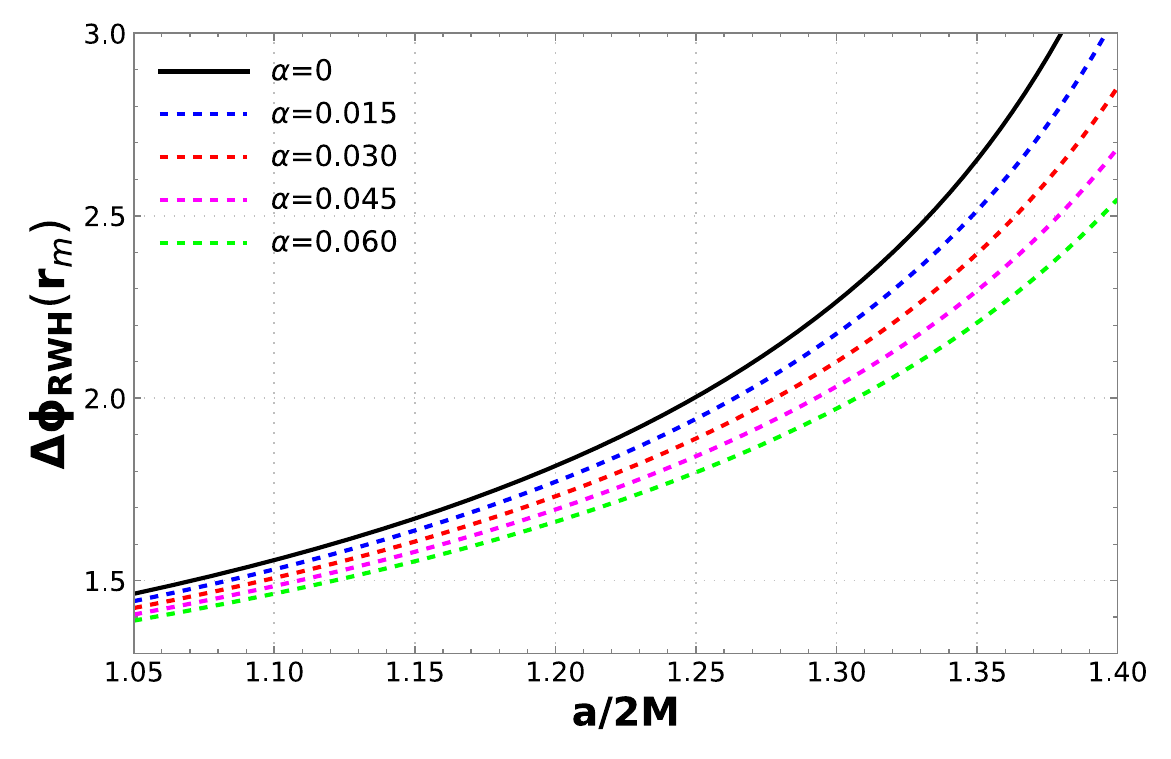}
    \caption{Behavior of the regular contribution to the light deflection angle in the strong-field regime, $\Delta\phi_R(r_{m1})$, as a function of $a/2M$ for different values of $\alpha$. The left and right panels show the parameter ranges associated with the black hole and wormhole configurations, respectively.}
    \label{REGULAR}
\end{figure*}

Figure~\ref{REGULAR} illustrates the behavior of the regular contribution to the strong-field deflection angle, given by Eq.~\eqref{GB18}, as a function of the regularization parameter $a$ for different values of $\alpha$. In both panels, the solid black curves correspond to the original Simpson--Visser geometry ($\alpha=0$), whereas the dotted curves illustrate the modifications introduced by MOG.

The regular contribution increases with the regularization parameter $a$ for the configurations displayed in both panels. Conversely, at fixed $a/M$, increasing the modified gravity parameter $\alpha$ reduces the regular contribution to the deflection angle. These results illustrate the distinct effects of the two parameters on the finite contribution to strong gravitational lensing.

\begin{figure*}[t]
    \centering
    \includegraphics[width=0.48\textwidth]{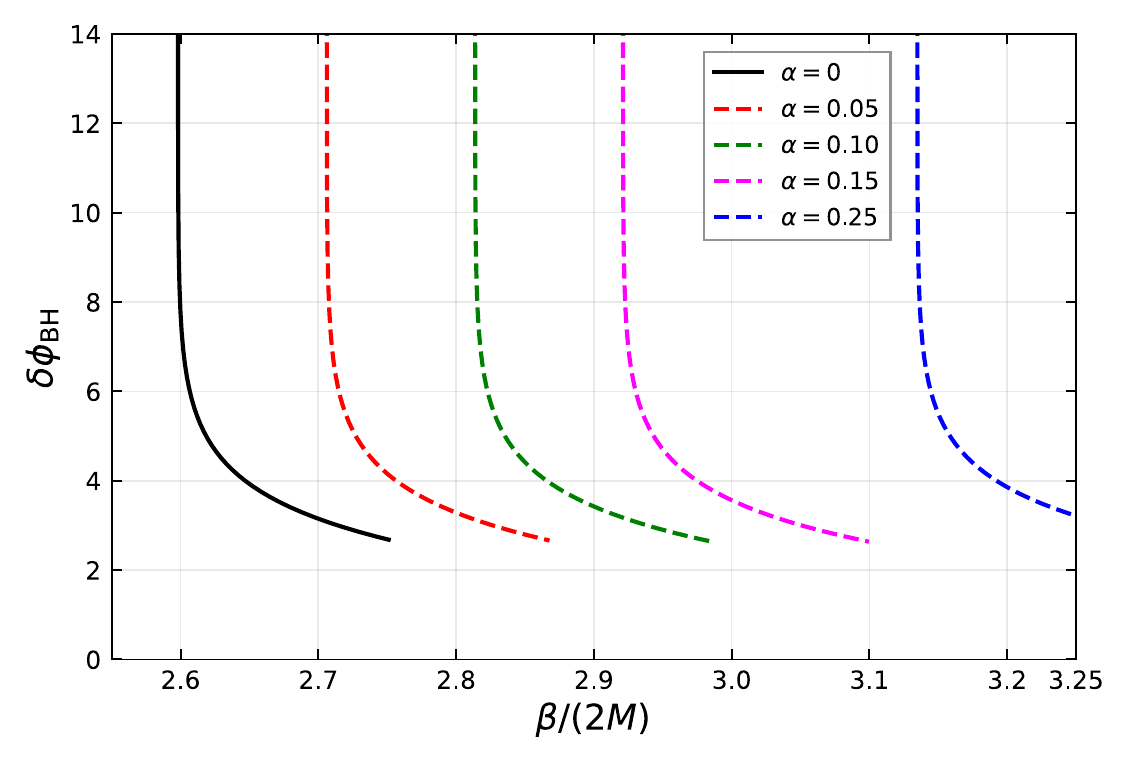}
    \includegraphics[width=0.48\textwidth]{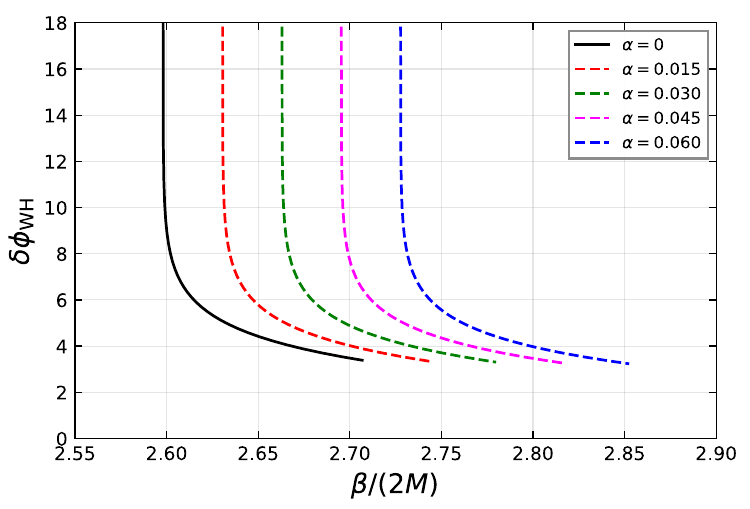}
    \caption{Strong-field deflection angle as a function of $\beta/2M$ for different values of $\alpha$, considering regular black hole geometries with $a=1.5M$ (BH-II, left panel) and traversable wormhole geometries with $a=2.1M$ (WH, right panel).}
    \label{DESVIOFORTE}
\end{figure*}

Figure~\ref{DESVIOFORTE} shows the total deflection angle in the strong-field regime for the BH-II and WH configurations, considering $a=1.5M$ and $a=2.1M$, respectively. As in the previous figure, the solid black curves correspond to the original Simpson--Visser geometry, whereas the dashed curves describe the effects of the modified gravity parameter $\alpha$.

In both configurations, increasing $\alpha$ at fixed $M$ shifts the critical impact parameter toward larger values, displacing the logarithmic divergence of the deflection angle. The sensitivity of the critical impact parameter to $\alpha$ explains the relatively small values of this parameter adopted in the left panel, allowing the corresponding curves to be represented within the same interval of $\beta/2M$.

Although the regular contribution decreases with increasing $\alpha$, as shown in Fig.~\ref{REGULAR}, the displacement of the critical impact parameter substantially modifies the behavior of the total deflection angle near the photon sphere. These results highlight the importance of both the divergent and regular contributions in characterizing strong gravitational lensing in the geometry under consideration.

\section{Lens equation and observables}\label{sec7}

Having obtained the deflection angle in the weak- and strong-field regimes in Sec.~\ref{sec5}, we now investigate how the geometrical properties of the spacetime manifest themselves in quantities that can, in principle, be inferred from observations. In particular, the angular positions and relative magnifications of gravitationally lensed images provide different information about the underlying geometry. While the Einstein ring in the weak-field regime primarily reflects the asymptotic gravitational field, the positions and magnifications of relativistic images depend on the properties of null geodesics near the photon sphere. In addition to these angular and photometric observables, we examine the Shapiro time delay, which characterizes the influence of the geometry on the propagation time of light signals. We first consider the strong-field regime, in which photons can perform multiple revolutions around the compact object before reaching the observer.

\begin{figure}[t]
\centering
	{\includegraphics[width=\columnwidth]{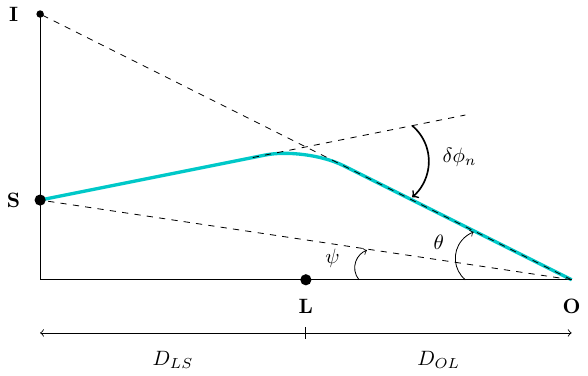}}
    \caption{Schematic representation of the gravitational lensing configuration, showing the source (S), the lens (L), the observer (O), the apparent image position (I), and the residual deflection angle $\delta\phi_n$.}
\label{LENS1}
\end{figure}

Figure~\ref{LENS1} illustrates the gravitational lensing configuration, in which light emitted by the source \textbf{S} is deflected by the compact object located at \textbf{L} before reaching the observer \textbf{O}. The angular positions of the source and the image with respect to the optical axis, $\overline{LO}$, are represented by $\psi$ and $\theta$, respectively. We denote by $D_{OL}$, $D_{LS}$, and $D_{OS}$ the observer--lens, lens--source, and observer--source distances, respectively. Assuming that the source, lens, and observer are nearly aligned, a configuration favorable to the formation of relativistic images \cite{Virbhadra:1999nm,Bozza:2001xd}, the lens equation can be written as
\begin{equation}\label{LT1}
\psi = \theta -\frac{D_{LS}}{D_{OS}}\delta\phi_n,
\end{equation}
where $\delta\phi_n=\delta\phi-2n\pi$ is the residual deflection angle after subtracting the contribution associated with the $n$ complete revolutions performed by the photon around the compact object. For an observer located far from the lens, the impact parameter can be approximated as $\beta\simeq\theta D_{OL}$. Thus, using the results obtained in Eqs.~\eqref{GB16}--\eqref{GB18}, the deflection angle in the strong-field limit takes the form
\begin{equation}\label{LT2}
\delta\phi(\theta)\simeq -\bar{a}\log\left(\frac{\theta D_{OL}}{\beta_c}-1\right) +\bar{b},
\end{equation}
where the critical impact parameter $\beta_c$ and the strong-deflection coefficients $\bar{a}$ and $\bar{b}$ are given by
\begin{equation}\label{LT3}
\beta_c=\frac{M(1+\alpha)(4\alpha+\Omega_1)}{\sqrt{2\Omega}},\qquad \bar{a}=\frac{r_{m1}}{\sqrt{\Lambda_2(r_{m1})}},
\end{equation}
\begin{equation}\label{LT4}
\bar{b}=\frac{2r_{m1}}{\sqrt{\Lambda_2(r_{m1})}}\log\left[\frac{4\Lambda_2(r_{m1})}{\Pi_1\Pi_3}\right]+\Delta\phi_R(r_{m1})-\pi.
\end{equation}

The quantities $\beta_c$, $\bar{a}$, and $\bar{b}$ depend exclusively on the spacetime geometry. While $\beta_c$ determines the limiting impact parameter at which the deflection angle diverges, $\bar{a}$ and $\bar{b}$ characterize the logarithmic divergence and the finite contribution to the deflection angle, respectively.

To determine the angular positions of the relativistic images, we expand the deflection angle around $\theta=\theta_n^0$, defined by the condition $\delta\phi(\theta_n^0)=2n\pi$. To first order in $\theta-\theta_n^0$, we obtain
\begin{equation}\label{LT5}
\delta\phi_n\simeq
\left.\frac{\partial\delta\phi}{\partial\theta}\right|_{\theta=\theta^{0}_n}
\left(\theta-\theta^{0}_n\right).
\end{equation}

Imposing the condition $\delta\phi(\theta_n^0)=2n\pi$ in Eq.~\eqref{LT2}, we find
\begin{equation}\label{LT6}
\theta^{0}_n= \frac{\beta_c}{D_{OL}}(1+e_n), \qquad \mbox{with} \quad e_n= e^{\frac{\bar{b}-2n\pi}{\bar{a}}}.
\end{equation}

Substituting Eqs.~\eqref{LT2} and \eqref{LT6} into Eq.~\eqref{LT5}, the residual deflection angle becomes
\begin{equation}\label{LT7}
\delta\phi_n\simeq - \frac{\bar{a}D_{OL}}{\beta_c e_n}
\left(\theta-\theta^{0}_n\right).
\end{equation}

Substituting Eq.~\eqref{LT7} into the lens equation, Eq.~\eqref{LT1}, and retaining the leading correction to $\theta_n^0$ in the small quantity $e_n\beta_c D_{OS}/(\bar{a}D_{OL}D_{LS})$, we obtain the angular position of the $n$-th relativistic image,
\begin{eqnarray}\label{LT8}
\theta_n \approx \theta^{0}_n + \left(\frac{{e_n}\beta_c}{\bar{a}}\right) \frac{D_{OS}(\psi-\theta^{0}_n)}{D_{OL}D_{LS}}.
\end{eqnarray}

Although light deflection preserves the surface brightness of the source, the gravitational lensing effect modifies the solid angle subtended by the observed image. Consequently, the observed flux of each relativistic image is related to the unlensed source flux through the corresponding magnification factor, which, within the small-angle approximation, is given by $\mu_n=\left|\frac{\psi}{\theta}\frac{\partial\psi}{\partial\theta}\big|_{\theta=\theta_n^0}\right|^{-1}$. Using Eqs.~\eqref{LT1} and \eqref{LT7}, we obtain, to leading order in the strong-deflection approximation,
\begin{equation}\label{LT9}
\mu_n\simeq \frac{e_n(1+e_n)}{|\psi|\bar{a}}
\left(\frac{\beta_c}{D_{OL}}\right)^2
\frac{D_{OS}}{D_{LS}}.
\end{equation}

The exponential dependence of $e_n$ on the winding number $n$ implies that the magnification decreases rapidly with increasing image order. Consequently, the first relativistic image provides the dominant contribution to the total flux of the relativistic images. Moreover, the presence of the factor $(\beta_c/D_{OL})^2$ generally leads to small magnifications for distant lenses.

In the limit $\psi\to0$, corresponding to perfect alignment between the source, lens, and observer, the magnification formally diverges within the point-source approximation. Since the critical impact parameter and the strong-deflection coefficients depend on the parameters of the geometry, the angular positions and magnifications of relativistic images are sensitive to both the modifications introduced by MOG and the regularization of spacetime. In the following subsection, we investigate the corresponding lensing observables.

\subsection{Observables in the strong-field limit}\label{sec41}

In the previous section, the angular positions and magnifications of the relativistic images were expressed in terms of the strong-deflection coefficients $\bar{a}$ and $\bar{b}$ and the critical impact parameter $\beta_c$. Following Ref.~\cite{Bozza:2002zj}, we now introduce the corresponding lensing observables, which can, in principle, be used to infer these quantities from astrophysical observations. In the limit $n\to\infty$, Eq.~\eqref{LT6} yields the limiting angular position $\theta_\infty$ of the relativistic images, which is related to the critical impact parameter through
\begin{equation}\label{LT10}
\beta_c= D_{OL}\theta_\infty.
\end{equation}

Following Bozza \cite{Bozza:2002zj}, we assume that only the outermost relativistic image, located at $\theta_1$, can be individually resolved, while the remaining images are clustered near $\theta_\infty$. Within the strong-deflection approximation, we define the following observables:
\begin{eqnarray}\label{LT11}
{s}&{=}&{\theta_1-\theta_\infty\simeq\theta_\infty e^{\frac{\bar{b}-2\pi}{\bar{a}}}}, \\\label{LT12}
{\tilde{r}}&{=}&{\frac{\mu_1}{\sum^\infty_{n=2}\mu_n}\simeq e^{\frac{2\pi}{\bar{a}}}},
\end{eqnarray}
where the coefficients $\bar{a}$ and $\bar{b}$ are given by Eqs.~\eqref{LT3} and \eqref{LT4}, respectively.

The observable $s$ represents the angular separation between the outermost relativistic image and the limiting angular position $\theta_\infty$, whereas $\tilde{r}$ measures the ratio between the flux of the first relativistic image and the combined flux of all subsequent relativistic images. While $\theta_\infty$ is determined exclusively by the critical impact parameter for a given observer--lens distance, $s$ and $\tilde{r}$ also depend on the strong-deflection coefficients. These expressions can be inverted to recover the expansion coefficients.

For the analysis of the observables, we assume that the object under consideration has an estimated mass of $4.4\times10^{6}M_{\odot}$ and is located at an approximate distance of $D_{OL}=8.5\,\mathrm{kpc}$, values comparable to those associated with the BH at the center of our galaxy \cite{Genzel:2010zy}. We keep the mass parameter $M$ fixed throughout this analysis, adopting the geometrized conversion $M\to MG_N/c^2$. As discussed in Sec.~\ref{sec3}, the mass associated with the asymptotic behavior of the metric is $M(1+\alpha)$, which should be taken into account when interpreting the dependence of the observables on $\alpha$.

For comparison, the Schwarzschild value of the limiting angular position is $\theta_\infty\simeq26.55\,\mu\mathrm{as}$ for the adopted mass and distance. This value is also recovered for the configurations considered here when $\alpha=0$, since the critical impact parameter is independent of the regularization parameter $a$ as long as the outer photon sphere exists away from the throat. Nevertheless, the observables $s$ and $\tilde{r}$ remain sensitive to $a$ through their dependence on the strong-deflection coefficients.

\begin{table}[t]
\centering
\caption{Strong-field lensing observables as functions of the modified gravity parameter $\alpha$ for the BH configurations with $a=1.5M$.}

\renewcommand{\arraystretch}{1}

\begin{tabular}{c|c|c|c}
\hline\hline
$\alpha$ 
& $\theta_{\infty}\;(\mu\mathrm{as})$ 
& $s\;(\mu\mathrm{as})$ 
& $r_{\rm mag}$ (mag)\\ 
\hline\hline
0.0 & 26.55 & 0.06897 & 5.9079 \\ \hline
0.5 & 37.45 & 0.09057 & 6.0728 \\ \hline
1.0 & 48.13 & 0.12337 & 6.0404 \\ \hline
1.5 & 58.70 & 0.16244 & 5.9702 \\ \hline
2.0 & 69.18 & 0.20604 & 5.8959 \\ \hline
2.3 & 75.44 & 0.23395 & 5.8533\\ \hline
\end{tabular} \label{TABFORTEBH}
\end{table}

\begin{table}[t]
\centering
\caption{Strong-field lensing observables as functions of the modified gravity parameter $\alpha$ for the WH configurations with $a=2.1M$.}

\renewcommand{\arraystretch}{1}

\begin{tabular}{c|c|c|c}
\hline\hline
$\alpha$ 
& $\theta_{\infty}\;(\mu\mathrm{as})$ 
& $s\;(\mu\mathrm{as})$ 
& $r_{\rm mag}$ (mag)\\ 
\hline\hline
0.0 & 26.55 & 0.14071 & 4.8718 \\ \hline
0.015 & 26.88 & 0.13890 & 4.9170 \\ \hline
0.030 & 27.21 & 0.13724 & 4.9597 \\ \hline
0.045 & 27.54 & 0.13574 & 5.0000 \\ \hline
0.060 & 27.88 & 0.13437 & 5.0382 \\ \hline
0.065 & 27.99 & 0.13395 & 5.0505\\ \hline
\end{tabular} \label{TABFORTEWH}
\end{table}

Tables~\ref{TABFORTEBH} and \ref{TABFORTEWH} present the strong-field lensing observables for the BH and WH configurations, respectively. For convenience, the relative flux $\tilde{r}$ is expressed in terms of the magnitude difference $r_{\rm mag}=2.5\log_{10}\tilde{r}$.

For the BH configurations, increasing $\alpha$ leads to an increase in both the limiting angular position $\theta_\infty$ and the angular separation $s$. The magnitude difference, on the other hand, exhibits a nonmonotonic behavior, initially increasing and subsequently decreasing as $\alpha$ becomes larger. This behavior reflects the dependence of the strong-deflection coefficient $\bar{a}$ on the parameters of the geometry.

For the WH configurations, both $\theta_\infty$ and $r_{\rm mag}$ increase with $\alpha$. In contrast to the BH configurations considered here, however, the angular separation $s$ decreases as $\alpha$ approaches its upper limit. The smaller variation of the limiting angular position in the WH case is consistent with the more restricted range of $\alpha$ required to preserve the traversable WH configuration for the adopted value of $a$.

It is also worth noting that, although the BH and WH configurations share the same limiting angular position when $\alpha=0$, their angular separations and magnitude differences are distinct. Therefore, the characteristic angular scale $\theta_\infty$ alone does not capture all the effects of spacetime regularization on strong gravitational lensing. The additional observables $s$ and $r_{\rm mag}$ provide complementary information through their dependence on the strong-deflection coefficients.

The increase of $\theta_\infty$ and $s$ with $\alpha$ in Tables~\ref{TABFORTEBH} and \ref{TABFORTEWH} is obtained at fixed $M$ and therefore partly reflects the increase of the asymptotic mass $M(1+\alpha)$. For a fixed distance, $\theta_\infty$ and $s$ scale linearly with the mass, whereas $r_{\rm mag}$ depends only on $\bar{a}$. The corresponding values at fixed asymptotic mass, $M(1+\alpha)=4.4\times10^{6}M_\odot$, are thus obtained by dividing $\theta_\infty$ and $s$ by $1+\alpha$. In this case, the limiting angular position decreases with $\alpha$: in the BH configurations it varies from $26.55\,\mu\mathrm{as}$ for $\alpha=0$ to $24.96\,\mu\mathrm{as}$ for $\alpha=0.5$ and $22.86\,\mu\mathrm{as}$ for $\alpha=2.3$, while in the WH configurations it reaches $26.28\,\mu\mathrm{as}$ for $\alpha=0.065$. The angular separation becomes nonmonotonic in the BH case, with the smallest value among those listed, $s\simeq0.060\,\mu\mathrm{as}$, at $\alpha=0.5$, and decreases monotonically in the WH case, from $0.141\,\mu\mathrm{as}$ to $0.126\,\mu\mathrm{as}$. Therefore, the qualitative dependence of the angular observables on $\alpha$ depends on which mass is held fixed, whereas $r_{\rm mag}$ is insensitive to this choice.


\subsection{Observables in the weak-field limit}\label{sec42}

We now investigate the gravitational lensing observables in the weak-field regime, in which the impact parameter is much larger than the characteristic length scales of the geometry, such that $M(1+\alpha)/\beta\ll1$ and $a/\beta\ll1$. In this regime, we consider light rays that do not perform complete revolutions around the lens, corresponding to $n=0$. Retaining only the leading-order contribution to the deflection angle in Eq.~\eqref{GB4}, we obtain
\begin{equation}\label{LTW1}
\delta\phi \approx  \frac{4M(1+\alpha)}{\beta}.
\end{equation}

Starting from the lens equation that relates the angular positions of the source and the image, Eq. (\ref{LT1}), we consider the configuration of exact alignment between the source, the compact object, and the observer, corresponding to the limit $\psi=0$. Under this condition, and taking $n=0$, the lens equation reduces to
\begin{equation}\label{LTW2}
\theta=\frac{D_{LS}}{D_{OS}}\delta\phi.
\end{equation}
Substituting Eq.~\eqref{LTW1} into Eq.~\eqref{LTW2} and using the approximation $\beta\simeq\theta D_{OL}$, we obtain a quadratic equation for $\theta$, whose positive solution determines the angular radius $\theta_E$ of the Einstein ring:
\begin{equation}\label{LTW3}
\theta=\theta_E= \sqrt{\frac{4M(1+\alpha)D_{LS}}{D_{OS}D_{OL}}}.
\end{equation}

Equation~\eqref{LTW3} shows that the angular radius of the Einstein ring is independent of the regularization parameter $a$ at the perturbative order considered here. This follows directly from the absence of $a$ in the leading-order deflection angle in Eq.~\eqref{LTW1}. For a given lensing configuration, $\theta_E$ depends exclusively on the combination $M(1+\alpha)$, which corresponds to the asymptotic mass of the geometry. In the limit $\alpha\to0$, we recover the corresponding expression for the Schwarzschild BH \cite{Soares:2023uup},
\begin{equation}\label{LTW31}
\theta=\theta_E= \sqrt{\frac{4MD_{LS}}{D_{OS}D_{OL}}}. 
\end{equation}

The corresponding physical radius of the Einstein ring in the lens plane can be obtained from Eq.~\eqref{LTW3} as \cite{Soares:2023uup,Soares:2024rhp}
\begin{equation}\label{LTW4}
R_E= D_{OL}\theta_E= \sqrt{\frac{4M(1+\alpha)D_{LS}\,D_{OL}}{D_{OS}}}. 
\end{equation} 

To illustrate the dependence of these observables on the modified gravity parameter, we consider gravitational lensing of a star located in the Galactic bulge \cite{Abe:2010ap}. We adopt the observer--lens and observer--source distances $D_{OL}=4\,\mathrm{kpc}$ and $D_{OS}=8\,\mathrm{kpc}$, respectively, so that $D_{LS}\simeq4\,\mathrm{kpc}$. As in the previous subsection, we fix the mass parameter at $M=4.4\times10^6M_\odot$, using the same geometrized mass convention.

Table~\ref{TAB2} presents the physical and angular radii of the Einstein ring for different values of the modified gravity parameter $\alpha$. Both observables increase with $\alpha$ at fixed $M$, following the dependence $R_E,\theta_E\propto\sqrt{1+\alpha}$. Since the regularization parameter does not enter the leading-order deflection angle, these results coincide with those of the Schwarzschild--MOG BH within the approximation adopted here.

\begin{table}[t]
\centering
\caption{Physical and angular radii of the Einstein ring as functions of the modified gravity parameter $\alpha$, considering $M=4.4\times10^6M_\odot$, $D_{OL}=4\,\mathrm{kpc}$, and $D_{OS}=8\,\mathrm{kpc}$.}
\label{Tab:obs2}

\renewcommand{\arraystretch}{1}

\begin{tabular}{c|c|c}
\hline\hline
$\alpha$ & $R_E\;(\mathrm{km})$ & $\theta_E\;(\mathrm{arcsec})$ \\
\hline\hline
0.00 & $1.27\times10^{12}$ & 2.117 \\ \hline
0.20 & $1.39\times10^{12}$ & 2.319 \\ \hline
0.40 & $1.50\times10^{12}$ & 2.504 \\ \hline
0.60 & $1.60\times10^{12}$ & 2.677 \\ \hline
0.80 & $1.70\times10^{12}$ & 2.840 \\ \hline
1.0 & $1.79\times10^{12}$ & 2.993 \\ \hline
1.20 & $1.88\times10^{12}$ & 3.139 \\ \hline
1.40 & $1.96\times10^{12}$ & 3.279 \\ \hline\hline
\end{tabular} \label{TAB2}
\end{table}

It is important to emphasize that the increase in the Einstein ring radius with $\alpha$ is obtained by keeping the mass parameter $M$ fixed. If the asymptotic mass $M(1+\alpha)$ is instead kept fixed, both observables become independent of $\alpha$ at this perturbative order. Therefore, unlike the strong-field observables investigated in the previous subsection, the leading-order Einstein ring radius does not allow the individual effects of the modified gravity and regularization parameters to be distinguished.

\subsection{Shapiro Time Delay}

In addition to modifying the spatial trajectories of light rays, the spacetime geometry also affects their propagation time. The Shapiro time delay therefore provides complementary information to the gravitational lensing observables investigated in the previous subsections. Its analysis is particularly interesting for the geometry considered here because, although the leading-order contributions to light deflection and time delay depend only on the asymptotic mass, higher-order corrections are sensitive to spacetime regularization. Here, we investigate how the modified gravity parameter $\alpha$ and the regularization parameter $a$ influence the propagation time of light signals.

Using the conserved quantities and the radial equation for null geodesics introduced in Sec.~\ref{sec2}, we obtain the coordinate propagation time between the radial turning point $r=d$ and an arbitrary radial position $r_i$ on the same side of the bounce:
\begin{equation}\label{SHAP1}
t(r_i,d)=\frac{1}{\beta}
\int_d^{r_i}\frac{\mathrm{d}r}{f(r)}
\left[\frac{1}{\beta^2}
-\frac{f(r)}{\Sigma^2(r)}\right]^{-1/2},
\end{equation}
where the impact parameter is given by $\beta=\Sigma(d)/\sqrt{f(d)}$, according to Eq.~\eqref{6B}. Here, $d$ denotes the radial coordinate of the point of closest approach, whose corresponding areal radius is $\Sigma(d)=\sqrt{d^2+a^2}$.

In the analysis of the Shapiro time delay, we consider a light signal propagating between two points located at radial coordinates $r_1$ and $r_2$. We assume a superior conjunction configuration, in which $r_1,r_2\gg d$, as considered in Refs.~\cite{Junior:2023nku,Silva:2026yao}.

For the metric functions given in Eq.~\eqref{7}, the integral in Eq.~\eqref{SHAP1} is not readily evaluated in closed analytical form. We therefore perform a perturbative expansion under the conditions $M(1+\alpha)/d\ll1$ and $a/d\ll1$, retaining contributions up to second order in $M$ and $a$ and neglecting higher-order terms. The resulting expression for the coordinate propagation time is
\begin{equation}\label{SHAP2}
\begin{aligned}
t(r,d)&\simeq{}\sqrt{r^2-d^2}+M(1+\alpha)\bigg[\frac{\sqrt{r^2-d^2}}{r+d}\\
&+2\ln\left(\frac{r+\sqrt{r^2-d^2}}{d}\right)\bigg]+\frac{a^2}{2d}\cos^{-1}\left(\frac{d}{r}\right)\\
&+\frac{3M^2(1+\alpha)(5+4\alpha)}{2d}\cos^{-1}\left(\frac{d}{r}\right)\\
&-\frac{M^2(1+\alpha)^2(5d+4r)\sqrt{r^2-d^2}}{2d(r+d)^2}.
\end{aligned}
\end{equation}

The first term in Eq.~\eqref{SHAP2} corresponds to the propagation time in flat spacetime, whereas the remaining terms describe the corrections associated with the mass, modified gravity, and spacetime regularization. In particular, the last term represents the leading contribution associated with the Ellis--Bronnikov WH, which is recovered in the limit $M\to0$.
The total time required for a light signal to travel from a point $r_1$ to another point $r_2$ and subsequently return to its starting point $r_1$ is given by $T=2\Big[t(r_1,d)+t(r_2,d)\Big]$.

The Shapiro time delay is defined as the difference between the round-trip propagation time in the spacetime under consideration and the corresponding reference time in flat spacetime, namely, $\Delta T=T-T_0$. Within the reference prescription adopted here, the flat-spacetime propagation time is $T_0=2\big[\sqrt{r_1^2-d^2}+\sqrt{r_2^2-d^2}\big]$, evaluated at the same values of $r_1$, $r_2$, and $d$. Under the additional approximation $r_1,r_2\gg d$, Eq.~\eqref{SHAP2} yields
\begin{equation}\label{SHAP3}
\begin{aligned}
\Delta T&\simeq{}4M(1+\alpha)\left[1+\ln\left(\frac{4r_1r_2}{d^2}\right)\right]\\
&+\frac{M^2(1+\alpha)}{d}\Big[3\pi(5+4\alpha)-8(1+\alpha)\Big]+\frac{\pi a^2}{d}.
\end{aligned}
\end{equation}

The first term in Eq.~\eqref{SHAP3} corresponds to the leading-order contribution to the Shapiro time delay and depends exclusively on the combination $M(1+\alpha)$, which determines the asymptotic mass of the geometry. Consequently, at fixed $M$, this contribution increases with the modified gravity parameter $\alpha$. The second term contains corrections quadratic in the mass and exhibits the characteristic contribution of a Reissner--Nordstr\"om-like geometry, upon identifying the effective squared charge as $\mathcal{Q}^2=M^2\alpha(1+\alpha)$ \cite{Okcu:2021oke,Sheikhahmadi:2023jpb}.

The last term in Eq.~\eqref{SHAP3} originates exclusively from the regularization of the geometry and is independent of the modified gravity parameter $\alpha$. This contribution increases with $a$ and remains nonzero in the massless limit, in which the Ellis--Bronnikov WH is recovered. The Shapiro time delay tends to zero in the limit in which both the mass and the bounce parameter vanish, $M\to0$ and $a\to0$, thus recovering the Minkowski spacetime geometry.

In Tables \ref{TABSHAPIROBH} and \ref{TABSHAPIROWH}, we present the Shapiro time delay values for the BH-II and WH geometries, respectively, considering $r_1=5000M$, $r_2=3000M$, and $d=50M$.
For the BH-II geometry, we adopt $a=1.5M$ and observe that the time delay increases as the modified gravity parameter $\alpha$ increases, ranging from $\Delta T/M=45.2671$ for $\alpha=0$ to $\Delta T/M=110.4389$ for $\alpha=1.4$.
Similarly, for the WH geometry, considering $a=2.1M$, we find that the time delay also increases with $\alpha$, ranging from $\Delta T/M=45.4028$ for $\alpha=0$ to $\Delta T/M=48.3771$ for $\alpha=0.065$.
In this case, the values of $\alpha$ were chosen to preserve the traversable WH configuration.

For both configurations, the results indicate that increasing $\alpha$ at fixed $M$ enhances the Shapiro time delay. The smaller variation observed in the WH configuration is consistent with the more restricted range of $\alpha$ required to preserve its traversable nature for the adopted value of $a$. Furthermore, although the leading-order contribution depends only on the asymptotic mass, the higher-order terms contain additional information about the modified gravity and regularization parameters.

If the asymptotic mass $M(1+\alpha)$ is held fixed instead, the leading term in Eq.~\eqref{SHAP3} becomes independent of $\alpha$, and the dependence of the time delay on the modified gravity parameter enters only through the second-order contribution.

\begin{table*}[t]
\centering

\begin{minipage}[t]{0.40\textwidth}
\centering
\caption{Shapiro time delay for the BH-II geometry,
considering $a=1.5M$, $d=50M$,
$r_1=5000M$, and $r_2=3000M$.}
\label{TABSHAPIROBH}
\vspace{0.2cm}

\begin{tabular}{c@{\hspace{0.8cm}}c}
\hline
$\alpha$ & $\Delta T/M$ \\
\hline
0.0 & 45.2671 \\
0.2 & 54.4348 \\
0.4 & 63.6500 \\
0.6 & 72.9127 \\
0.8 & 82.2230 \\
1.0 & 91.5808 \\
1.2 & 100.9861 \\
1.4 & 110.4389 \\
\hline
\end{tabular}
\end{minipage}%
\hspace{1.5cm}%
\begin{minipage}[t]{0.40\textwidth}
\centering
\caption{Shapiro time delay for the WH geometry,
considering $a=2.1M$, $d=50M$,
$r_1=5000M$, and $r_2=3000M$.}
\label{TABSHAPIROWH}
\vspace{0.2cm}

\begin{tabular}{c@{\hspace{0.8cm}}c}
\hline
$\alpha$ & $\Delta T/M$ \\
\hline
0.000 & 45.4028 \\
0.010 & 45.8601 \\
0.020 & 46.3174 \\
0.030 & 46.7749 \\
0.040 & 47.2325 \\
0.050 & 47.6903 \\
0.060 & 48.1481 \\
0.065 & 48.3771 \\
\hline
\end{tabular}
\end{minipage}

\end{table*}

\section{Optical appearance with a thin accretion disk}\label{sec:optical}

The critical impact parameter and the strong-deflection coefficients obtained in the previous sections are determined by the spacetime geometry. The image recorded by a distant observer depends, in addition, on where the radiating matter is located and on how it emits. A simple and widely used setting to expose this dependence is that of an optically and geometrically thin accretion disk, for which the image decomposes into a direct emission, a lensing ring and a photon ring \cite{Gralla:2019xty}. Thin-disk images have been investigated for several geometries closely related to the model considered here, including the Simpson--Visser geometry ($\alpha=0$) \cite{Guerrero:2021ues}, the Schwarzschild--MOG black hole ($a=0$) \cite{Hu:2022lek}, and the charged black bounce \cite{Guo:2021wid}. As discussed in Sec.~\ref{sec3}, the latter is formally related to the metric functions in Eq.~\eqref{7} through the identifications $m=M(1+\alpha)$ and $\mathcal{Q}^2=\alpha(1+\alpha)M^2$, with $\mathcal{Q}^2/m^2=\alpha/(1+\alpha)<1$ for every $\alpha>0$. In this section, we investigate the optical appearance of the BH-I, BH-II, and WH configurations classified in Table~\ref{tab:spacetime_regions}, using the Schwarzschild geometry as a reference. We also relate the structure of the resulting images to the strong-deflection coefficients $\bar{a}$ and $\bar{b}$ of Eqs.~\eqref{LT3} and \eqref{LT4}.

Rather than attempting to reproduce the detailed astrophysical environment of a particular compact object, our purpose is to identify how the underlying spacetime geometry affects the formation of optical images. A phenomenological thin-disk model provides a controlled framework in which the effects of photon trajectories and gravitational redshift can be examined without introducing additional uncertainties associated with the detailed dynamics of the accreting matter. This allows us to compare different spacetime configurations under the same emission prescription.

We adopt the following assumptions: (i) the disk is optically and geometrically thin and lies on the equatorial plane; (ii) the emitting matter is static, radiates isotropically in its rest frame, and absorption and scattering are neglected; this is a phenomenological description of the emission, in which the orbital motion of the accreting matter, and hence Doppler effects, are not taken into account, as in Ref.~\cite{Gralla:2019xty}; (iii) the observer is static, located at $r_O\to+\infty$ on the axis perpendicular to the disk (face-on view); (iv) in the WH regime the disk and the observer are in the region $r>0$, and there is no emitting matter on the other side of the throat. The procedure described below applies to any line element of the form of Eq.~(\ref{1}); all numerical results are obtained with the metric functions of Eq.~(\ref{7}). Throughout this section the parameter $M$ is kept fixed and all lengths are given in units of $M$. As discussed in Sec.~\ref{sec3}, increasing $\alpha$ at fixed $M$ also increases the asymptotic mass $M(1+\alpha)$. In units of $M(1+\alpha)$ the critical impact parameter decreases with $\alpha$; for instance, $\beta_c\simeq4.89M(1+\alpha)$ for $\alpha=0.5$, against $3\sqrt{3}\simeq5.20$ in the Schwarzschild case.

\subsection{Ray tracing and classification of the light rays}\label{sec:rays}

Because of the spherical symmetry, every null geodesic lies on a plane through the centre, and Eqs.~(\ref{5})--(\ref{6C}) and (\ref{12}) hold on that plane. For a ray that reaches the observer with impact parameter $\beta$, we denote by $\phi$ the angle on its orbital plane measured from the line of sight, with $\phi=0$ at the observer. Tracing the ray backwards from the observer, Eq.~(\ref{12}) gives the angle accumulated down to the radius $r$ on the incoming part,
\begin{equation}\label{OA1}
\Phi(r,\beta)=\int_{r}^{\infty}\frac{\mathrm{d}r'}{\Sigma^2(r')}\left[\frac{1}{\beta^2}-\frac{f(r')}{\Sigma^2(r')}\right]^{-1/2}.
\end{equation}
In terms of $u=1/\Sigma$, the orbital equation takes the form already used in Eq.~\eqref{14}, namely $\left(\mathrm{d}u/\mathrm{d}\phi\right)^2=\left(1-a^2u^2\right)\left(\beta^{-2}-u^2+\zeta_1u^3-\zeta_2u^4\right)$, which is convenient as long as the ray stays on one side of the throat. Since the transformation $u(r)$ is not one-to-one across $r=0$, rays that reach the throat are integrated directly in the coordinate $r$.

Three situations must be distinguished. For $\beta>\beta_c$ the ray has a turning point $r_0(\beta)>r_{m1}$, given by the largest root of Eq.~(\ref{6B}); the angle along the ray is $\Phi(r,\beta)$ before the turning point and $2\Phi(r_0,\beta)-\Phi(r,\beta)$ after it, and the ray returns to $r\to+\infty$. For $\beta<\beta_c$ in the BH regimes, the ray crosses the outer photon sphere and reaches the event horizon $r_{h_+}$.
 For $\beta<\beta_c$ in the WH regime the ray reaches the throat, $r=0$, and continues to the region $r<0$. In the last case the reflection symmetry $r\to-r$ of Eq.~(\ref{7}) implies that the effective potential in Eq.~(\ref{6A}) has two maxima of equal height at $r=\pm r_{m1}$, separated by a local minimum at the throat (see the right panel of Fig.~\ref{POTENTIAL} and the positive Gaussian curvature at the throat in Fig.~\ref{ESTABILIDADE}), so that a ray that crosses the photon sphere at $r_{m1}$ is not reflected back and escapes to $r\to-\infty$. This holds for $a<\Sigma(r_{m1})$, which is satisfied by all the WH configurations considered here; for larger $a$ the two photon spheres merge at the throat, which then becomes the only unstable photon orbit. The total angle swept by the ray on the side of the observer is therefore
\begin{equation}\label{OA3}
\phi_{\rm tot}(\beta)=\begin{cases}2\,\Phi(r_0,\beta), & \beta>\beta_c,\\ \Phi(r_{h_+},\beta), & \beta<\beta_c\ \ \text{(BH)},\\ \Phi(0,\beta), & \beta<\beta_c\ \ \text{(WH)},\end{cases}
\end{equation}
and for $\beta>\beta_c$ it coincides with $\Delta\phi$ of Eq.~(\ref{13}).

For a face-on observer the orbital plane of each ray intersects the disk along the directions $\phi=\pi/2$ and $\phi=3\pi/2$, so that the ray crosses the equatorial plane whenever
\begin{equation}\label{OA4}
\phi=\left(2k+1\right)\frac{\pi}{2},\qquad k=0,1,2,\dots
\end{equation}
The integer $k$ labels the successive intersections of the backward-traced ray with the disk, with $k=0$ corresponding to the first intersection, and defines the order of the image. Rays with $\phi_{\rm tot}<\pi/2$ do not intersect the disk at all; this happens only for small impact parameters, when the ray reaches the horizon or the throat before crossing the equatorial plane. Rays with $\pi/2<\phi_{\rm tot}<3\pi/2$ intersect the disk once, rays with $3\pi/2<\phi_{\rm tot}<5\pi/2$ intersect it twice, and rays with $\phi_{\rm tot}>5\pi/2$ intersect it at least three times. The contributions from the first, second, and subsequent intersections are identified as the direct emission ($k=0$), lensing ring ($k=1$), and photon ring ($k\geq2$), respectively. In terms of the number of orbits $\phi_{\rm tot}/2\pi$ these thresholds are the usual $3/4$ and $5/4$ of Ref.~\cite{Gralla:2019xty}.

The edges of the bands are obtained numerically from Eq.~(\ref{OA3}), but close to the critical curve they can be estimated analytically from the results of Sec.~\ref{sec32}. Since $\phi_{\rm tot}=\delta\phi+\pi$ for $\beta>\beta_c$, Eq.~(\ref{LT2}) with $\beta=\theta D_{OL}$ gives
\begin{equation}\label{OA6}
\phi_{\rm tot}(\beta)\simeq-\bar{a}\log\left(\frac{\beta}{\beta_c}-1\right)+\bar{b}+\pi,\qquad \beta\to\beta_c^{+},
\end{equation}
and therefore the outer edge of the band of order $k$ is located at
\begin{equation}\label{OA7}
\beta_k^{+}\simeq\beta_c\left[1+\exp\left(\frac{\bar{b}-(2k-1)\pi/2}{\bar{a}}\right)\right].
\end{equation}
This estimate is accurate for $k\geq2$ and provides a direct check of the ray tracing against the coefficients $\bar{a}$ and $\bar{b}$. The same logarithmic slope $\bar{a}$ governs the limit $\beta\to\beta_c^{-}$, with a different additive constant, so that on both sides of the critical curve the width of successive bands decreases by the factor $e^{-\pi/\bar{a}}$. As long as the outer photon sphere lies outside the throat, $a<\Sigma(r_{m1})$, which holds for all the configurations considered here, $\beta_c$ in Eq.~(\ref{LT3}) does not depend on $a$, and the bounce parameter does not change the position of the critical curve; for larger values of $a$ the critical orbit is located at the throat and $\beta_c$ becomes a function of $a$. Even when $\beta_c$ is fixed, $a$ still affects the image: in the strong deflection limit through $\bar{a}$ and $\bar{b}$, that is, through the width and the position of the lensing and photon rings, and, beyond that limit, through the transfer functions, the redshift at the emission points and the position of the horizon or of the throat, which bound the direct image from inside.

\subsection{Transfer functions}\label{sec:transfer}

The transfer functions provide a natural way of separating the geometrical properties of light propagation from the prescription adopted for the emitted intensity. For a given spacetime and observer configuration, they determine the correspondence between the impact parameter on the observer's screen and the radial positions at which the corresponding ray intersects the emitting disk. Once this mapping is established, different emission profiles can be investigated without modifying the underlying null geodesic structure.

The transfer function $r_{{\rm em},k}(\beta)$ is the radial coordinate at which the ray with impact parameter $\beta$ intersects the disk for the $(k+1)$-th time. Denoting by $r_{\rm min}$ the smallest radius reached on the incoming branch ($r_0$, $r_{h_+}$ or $0$ in the three cases of Eq.~(\ref{OA3})), it is defined implicitly by
\begin{equation}\label{OA5}
\begin{split}
&\Phi(r_{{\rm em},k},\beta)=(2k+1)\frac{\pi}{2}\quad\text{if }(2k+1)\frac{\pi}{2}\leq\Phi(r_{\rm min},\beta),\\
&2\Phi(r_0,\beta)-\Phi(r_{{\rm em},k},\beta)=(2k+1)\frac{\pi}{2}\quad\text{otherwise},
\end{split}
\end{equation}
where the second condition applies only to $\beta>\beta_c$ and requires $(2k+1)\pi/2<\phi_{\rm tot}(\beta)$. In the WH regime only the intersections with $r_{{\rm em},k}>0$ are kept, in accordance with assumption (iv).

\begin{figure*}[t]
\centering
\includegraphics[width=0.48\textwidth]{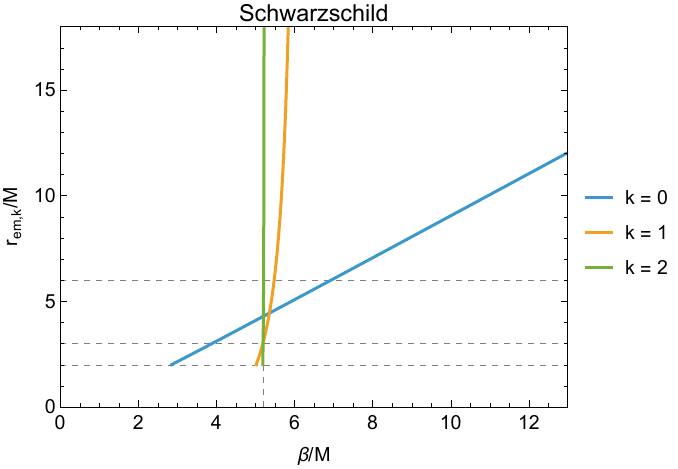}
\includegraphics[width=0.48\textwidth]{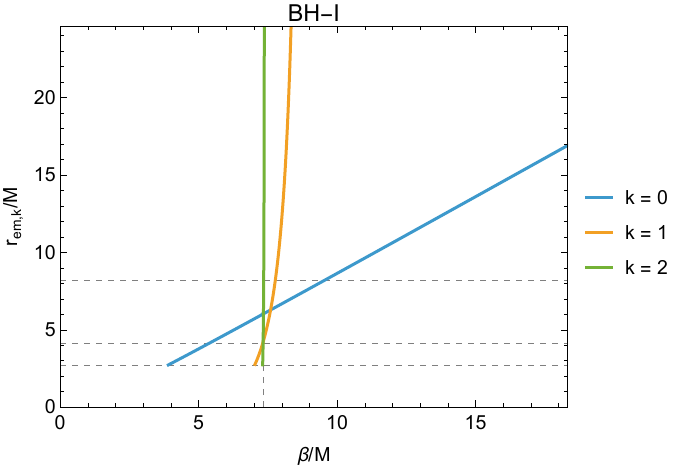}\par\smallskip
\includegraphics[width=0.48\textwidth]{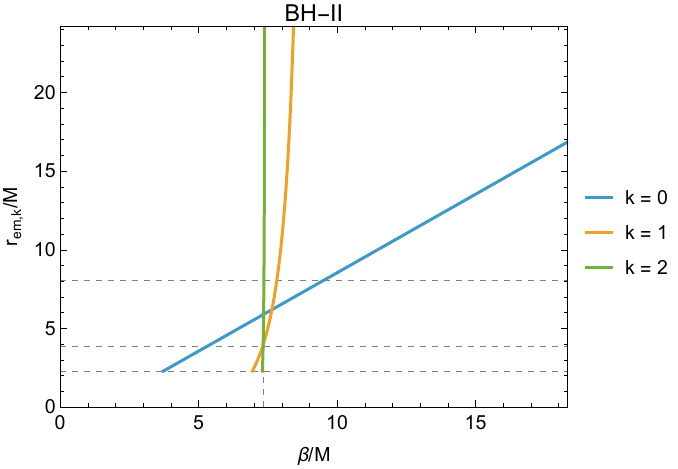}
\includegraphics[width=0.48\textwidth]{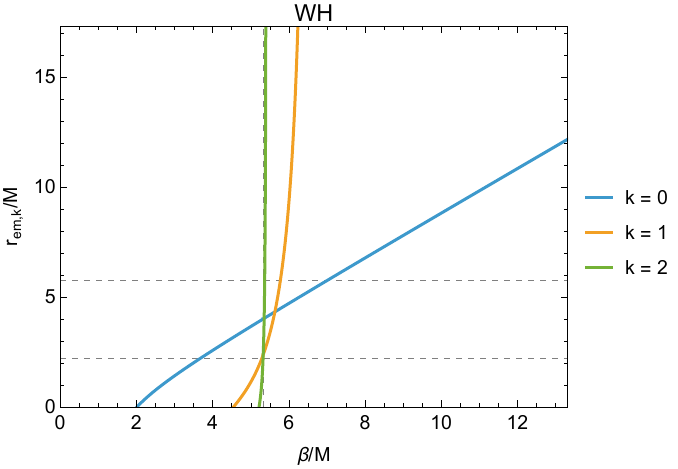}
\caption{Transfer functions $r_{{\rm em},k}(\beta)$ for $k=0$ (direct emission), $k=1$ (lensing ring) and $k=2$ (photon ring). Top: Schwarzschild ($\alpha=0$, $a=0$, left) and BH-I ($\alpha=0.5$, $a=0.2M$, right). Bottom: BH-II ($\alpha=0.5$, $a=1.5M$, left) and WH ($\alpha=0.03$, $a=2.1M$, right). The horizontal dashed lines mark, from top to bottom, $r_{\rm ISCO}$, $r_{m1}$ and the event horizon (absent in the WH case, where the curves end at the throat, $r=0$); the vertical dashed line marks $\beta_c$.}
\label{TRANSFER}
\end{figure*}

The transfer functions of the Schwarzschild, BH-I, BH-II and WH configurations of Table~\ref{tab:OA} are shown in Fig.~\ref{TRANSFER}. The magnitude of the slope $\left|\mathrm{d}r_{{\rm em},k}/\mathrm{d}\beta\right|$ characterizes the radial demagnification of the image of order $k$.
 For the direct image the slope is close to unity, so that the $k=0$ contribution is essentially the redshifted emission profile of the disk. For $k=1$ the transfer function is much steeper, and a wide region of the disk is compressed into a narrow band of impact parameters; for $k=2$ the slope is larger by a further factor of order $e^{\pi/\bar{a}}$, and the corresponding image is a thin line that practically coincides with the critical curve $\beta=\beta_c$. Images with $k\geq3$ are suppressed by additional powers of $e^{-\pi/\bar{a}}$ and are neglected.

In the black-hole configurations every transfer function starts at the event horizon. The direct image covers $\beta\gtrsim2.85M$ in the Schwarzschild case, $\beta\gtrsim3.90M$ for BH-I and $\beta\gtrsim3.72M$ for BH-II, while the images with $k=1$ and $k=2$ start at the lower edges of the bands listed in Table~\ref{tab:OA}. The BH-I and BH-II configurations share the same values of $M$ and $\alpha$ and, therefore, the same $\beta_c$. Nevertheless, their transfer functions differ due to the influence of the regularization parameter on the photon trajectories and the position of the event horizon, resulting in slightly wider bands for the configuration with larger $a$. In the WH regime the transfer functions start at the throat, $r_{{\rm em},k}=0$, and the direct image extends down to $\beta\simeq2.01M$. This inner edge corresponds to the limiting ray that reaches the equatorial plane precisely at the throat, whereas rays with smaller impact parameters cross the throat before intersecting the emitting region.

\subsection{Emission profiles}\label{sec:emission}

For the intensity emitted by the disk we use the radial profile based on Johnson's SU distribution \cite{Gralla:2020srx,daSilva:2023jxa},
\begin{equation}\label{OA8}
I_{\rm em}(r;r_\ast,\sigma,\gamma)=\mathcal{N}\,\frac{\exp\left\{-\frac{1}{2}\left[\gamma+\operatorname{arcsinh}\left(\frac{r-r_\ast}{\sigma}\right)\right]^2\right\}}{\sqrt{(r-r_\ast)^2+\sigma^2}},
\end{equation}
where $r_\ast$ sets the location of the profile, $\sigma$ its width, $\gamma$ its asymmetry, and the constant $\mathcal{N}$ is fixed by the normalization $\max I_{\rm em}=1$. Throughout this section we take $\gamma=-2$ and $\sigma=M/4$, for which the maximum of the emission is located at $r\simeq r_\ast+0.37M$ and the profile decays smoothly outwards. Below $r_\ast$ the profile decays rapidly, falling to $1\%$ of its maximum at $r\simeq r_\ast-0.36M$, but it does not vanish: $r_\ast$ sets the radius near which the emission is concentrated, not a sharp inner edge of the disk. Three choices of $r_\ast$ are considered, corresponding to disks whose emission is concentrated at progressively smaller radii:
\begin{itemize}
\item Model I: $r_\ast=r_{\rm ISCO}$, the innermost stable circular orbit of massive particles;
\item Model II: $r_\ast=r_{m1}$, the outer photon sphere of Eq.~(\ref{8});
\item Model III: $r_\ast=r_{h_+}$, the event horizon, in the BH regimes, and $r_\ast=0$, the throat, in the WH regime.
\end{itemize}
The profile in Eq.~\eqref{OA8} is a smooth function and is not truncated by hand. In the BH configurations, only the intersections outside the event horizon contribute to the observed intensity, whereas in the WH configurations only the intersections with $r>0$ are included, in accordance with assumption (iv).

The motivation for considering these three profiles is to investigate how the sensitivity of the optical appearance to spacetime regularization depends on the location of the emitting matter. Model I probes configurations in which the emission is concentrated at relatively large radii, whereas Model II emphasizes the region associated with unstable circular photon orbits and the formation of narrow optical features. Model III explores the innermost accessible region of the disk, where the differences between black hole and wormhole geometries and the effects of gravitational redshift can become particularly relevant. By adopting the same functional form of the emission profile in all three cases, we can investigate how shifting the characteristic emission radius affects the optical similarities and differences among the geometries considered.

The radius $r_{\rm ISCO}$ is obtained from the timelike geodesics of Eq.~(\ref{1}). Following the same steps that lead to Eq.~(\ref{6}), the radial motion of a massive particle with conserved energy $E$ and angular momentum $L$ per unit mass obeys $\left(\mathrm{d}r/\mathrm{d}\tau\right)^2=E^2-f(r)\left[1+L^2/\Sigma^2(r)\right]$. The potential on the right-hand side depends on $r$ only through $\Sigma$, and $\mathrm{d}\Sigma/\mathrm{d}r\neq0$ for $r\neq0$, so that the conditions for a marginally stable circular orbit away from the throat are the same as for a Reissner--Nordstr\"om-like geometry with areal radius $\Sigma$. They give $r_{\rm ISCO}=\sqrt{\Sigma_{\rm ISCO}^2-a^2}$, where $\Sigma_{\rm ISCO}$ is the largest real root of
\begin{equation}\label{OA9}
\Sigma^3-6M(1+\alpha)\Sigma^2+9\alpha(1+\alpha)M^2\Sigma-4\alpha^2(1+\alpha)M^3=0.
\end{equation}
For $\alpha=0$ this reduces to $r_{\rm ISCO}=\sqrt{36M^2-a^2}$, and for $\alpha=a=0$ to the Schwarzschild value $6M$.

Equation~\eqref{OA9} assumes that the emitting matter follows timelike geodesics of the metric. In STVG, massive test particles also couple to the vector field, with a charge proportional to their mass, which modifies their equations of motion and, consequently, the location of the marginally stable circular orbit \cite{Moffat:2005si,Moffat:2014aja}. Since the profile in Eq.~\eqref{OA8} is used here only to locate the emission region, $r_\ast=r_{\rm ISCO}$ should be regarded as a reference radius. A different prescription for the inner region of the disk would shift the features associated with Model I, but it would not affect the transfer functions, which depend only on null geodesics.

\subsection{Observed intensity and images}\label{sec:intensity}

A photon emitted with frequency $\nu_{\rm e}$ by a static source at radius $r$ is received by the static observer at infinity with frequency $\nu_{\rm o}=g\,\nu_{\rm e}$, where the redshift factor is
\begin{equation}\label{OA10}
g(r)=\sqrt{\frac{f(r)}{f(r_O)}}\;\to\;\sqrt{f(r)},
\end{equation}
since $f(r_O)\to1$ for the asymptotically flat geometry of Eq.~(\ref{7}). The quantity $I_\nu/\nu^3$ is conserved along each ray, so that the specific intensities are related by $I^{\rm obs}_{\nu_{\rm o}}=g^3I^{\rm em}_{\nu_{\rm e}}$, and the integration over frequencies introduces one additional power of $g$. Because the disk is optically thin, a ray collects the emission at every intersection with the emitting region of the equatorial plane. Summing the contributions from the first three intersections, the frequency-integrated intensity observed at impact parameter $\beta$ is given by
\begin{equation}\label{OA11}
I_{\rm obs}(\beta)=\sum_{k=0}^{2}f^2(r)\,I_{\rm em}(r)\Big|_{r=r_{{\rm em},k}(\beta)},
\end{equation}
where the sum runs over the orders $k$ for which the transfer function $r_{{\rm em},k}(\beta)$ exists. The factor $f^2$ is particularly important for Model III: in the BH regimes, $f\to0$ at the event horizon, and the emission from the innermost part of the disk is strongly suppressed. In contrast, the redshift factor remains nonzero at the WH throat, since $f(0)=1-2M(1+\alpha)/a+\alpha(1+\alpha)M^2/a^2>0$. The value of $f(0)$, however, depends on how far $a$ is from the threshold $l_+$ of Table~\ref{tab:spacetime_regions}: for the WH configuration with $\alpha=0.03$ and $a=2.1M$, just above $l_+\simeq2.045M$, one has $f^2(0)\simeq7\times10^{-4}$, so that the emission from the vicinity of the throat is almost as strongly suppressed as the emission near a horizon.

For the face-on observer the image is axially symmetric, and the impact parameter is the radial coordinate on the observer's screen. Introducing Cartesian screen coordinates $(X,Y)$, the two-dimensional image is
\begin{equation}\label{OA12}
I_{\rm image}(X,Y)=I_{\rm obs}\left(\sqrt{X^2+Y^2}\right).
\end{equation}
Using the relation $\beta\simeq\theta D_{OL}$ introduced in Sec.~\ref{sec7}, the angular radius of the critical curve coincides with the limiting angular position $\theta_\infty$ of the relativistic images defined in Eq.~\eqref{LT10}. This establishes a direct connection between the strong-field lensing observables presented in Tables~\ref{TABFORTEBH} and \ref{TABFORTEWH} and the characteristic angular scale of the optical images. In the WH regime the rays with $\beta<\beta_c$ that do not intersect the disk before reaching the throat carry no intensity, because the region $r<0$ is dark; the images therefore display a central brightness depression even in the absence of an event horizon.

\subsection{Results}\label{sec:OAresults}

The characteristic radii, the critical impact parameter and the ranges of impact parameter in which the lensing and photon rings exist are listed in Table~\ref{tab:OA} for all the configurations considered. The ray tracing reproduces the Schwarzschild values, and the BH-II and WH rows agree with an independent integration of Eqs.~(\ref{OA1}) and (\ref{OA3}).

\begin{table*}[t]
\centering
\caption{Characteristic radii, critical impact parameter and ranges of impact parameter (in units of $M$) in which the images of order $k=1$ and $k=2$ exist. The first two rows are the Schwarzschild reference and a BH-I configuration; the remaining rows show the BH-II ($a=1.5M$) and WH ($a=2.1M$) regimes for different values of $\alpha$.}
\label{tab:OA}
\renewcommand{\arraystretch}{1}
\begin{tabular}{c|c|c|c|c|c|c|c}
\hline\hline
$a/M$ & $\alpha$ & $r_{h_+}/M$ & $r_{m1}/M$ & $\beta_c/M$ & $r_{\rm ISCO}/M$ & $k=1$ & $k=2$ \\
\hline\hline
0 & 0 & 2.000 & 3.000 & 5.196 & 6.000 & $(5.015,\,6.168)$ & $(5.188,\,5.228)$ \\ \hline
0.2 & 0.5 & 2.717 & 4.133 & 7.329 & 8.197 & $(7.025,\,8.863)$ & $(7.312,\,7.386)$ \\ \hline\hline
1.5 & 0.0 & 1.323 & 2.598 & 5.196 & 5.809 & $(4.887,\,6.337)$ & $(5.174,\,5.250)$ \\ \hline
1.5 & 0.5 & 2.275 & 3.856 & 7.329 & 8.061 & $(6.940,\,8.984)$ & $(7.303,\,7.402)$ \\ \hline
1.5 & 1.0 & 3.067 & 5.017 & 9.419 & 10.223 & $(8.913,\,11.632)$ & $(9.385,\,9.519)$ \\ \hline
2.1 & 0.0 & -- & 2.142 & 5.196 & 5.620 & $(4.453,\,6.510)$ & $(5.091,\,5.286)$ \\ \hline
2.1 & 0.030 & -- & 2.239 & 5.326 & 5.764 & $(4.547,\,6.664)$ & $(5.220,\,5.415)$ \\ \hline
2.1 & 0.060 & -- & 2.334 & 5.455 & 5.907 & $(4.640,\,6.819)$ & $(5.347,\,5.544)$ \\ \hline\hline
\end{tabular}
\end{table*}

The configurations selected for the comparison of optical images allow us to examine two complementary situations. First, the BH-I and BH-II configurations with $\alpha=0.5$ share the same asymptotic mass and critical impact parameter, but differ in their regularization parameters and causal structures. Their comparison therefore allows us to investigate the effects of spacetime regularization beyond the characteristic scale of the critical curve. Second, the WH configuration with $\alpha=0.03$ has a critical impact parameter close to that of Schwarzschild, despite the absence of an event horizon. Comparing these configurations allows us to examine whether similar critical curves can be accompanied by different ring structures and intensity distributions.

\begin{figure*}[t]
\centering
\includegraphics[width=0.30\textwidth]{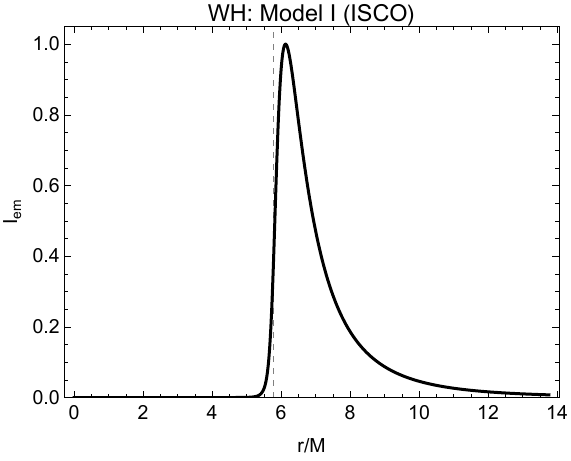}
\includegraphics[width=0.30\textwidth]{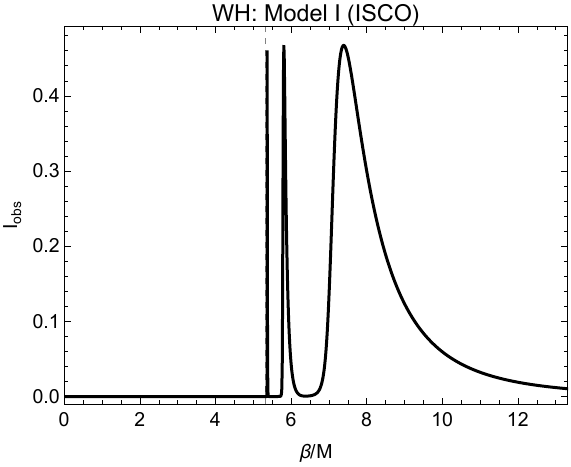}
\includegraphics[width=0.33\textwidth]{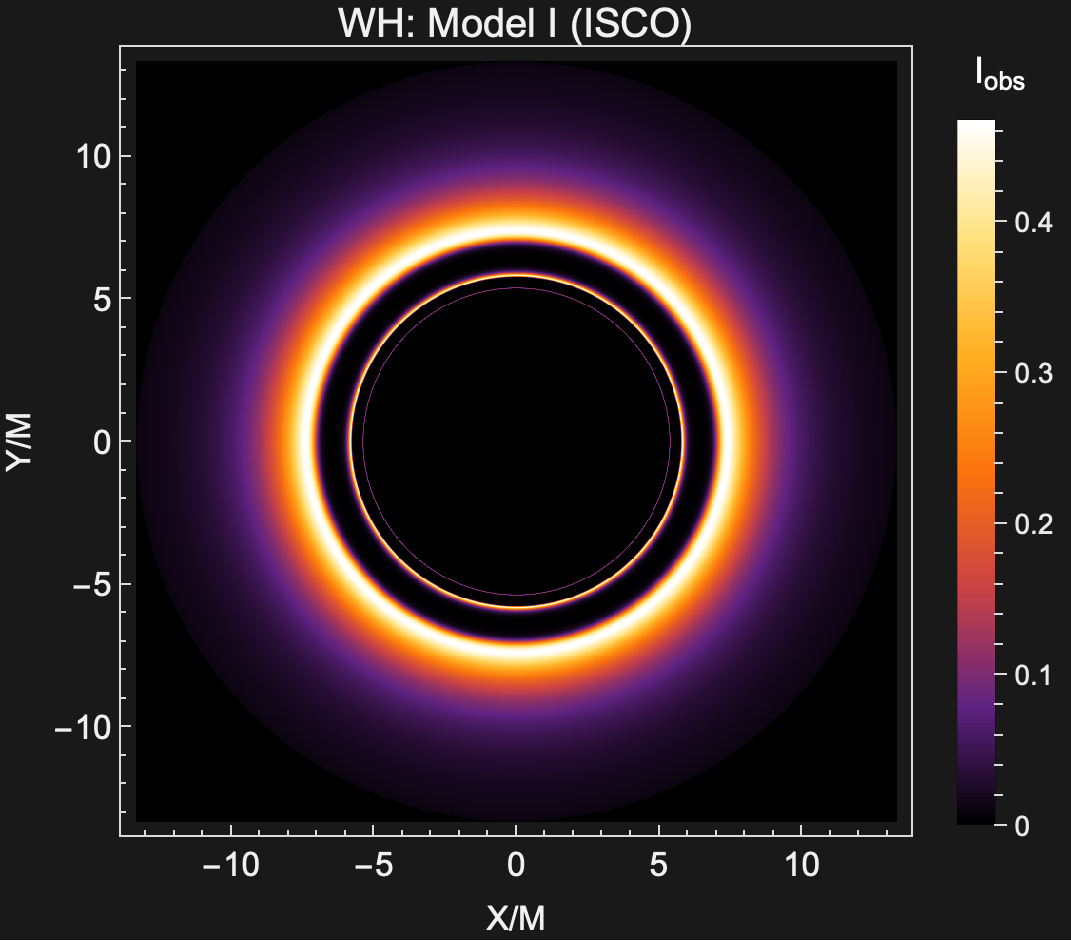}\par\smallskip
\includegraphics[width=0.30\textwidth]{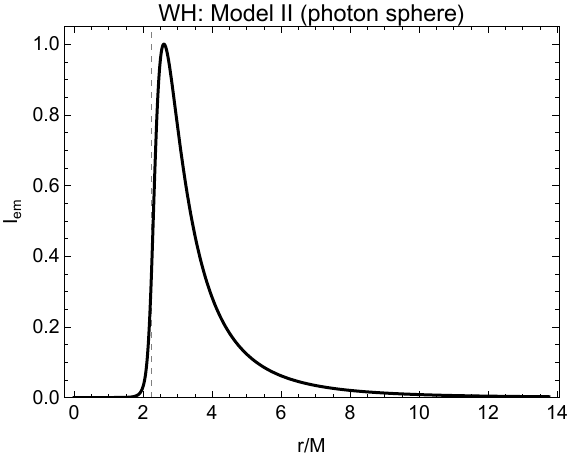}
\includegraphics[width=0.30\textwidth]{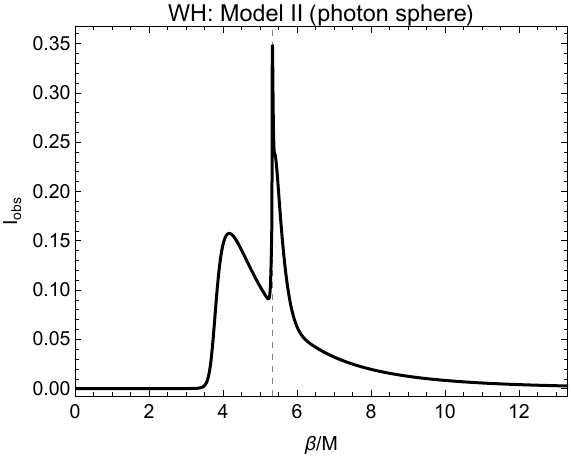}
\includegraphics[width=0.33\textwidth]{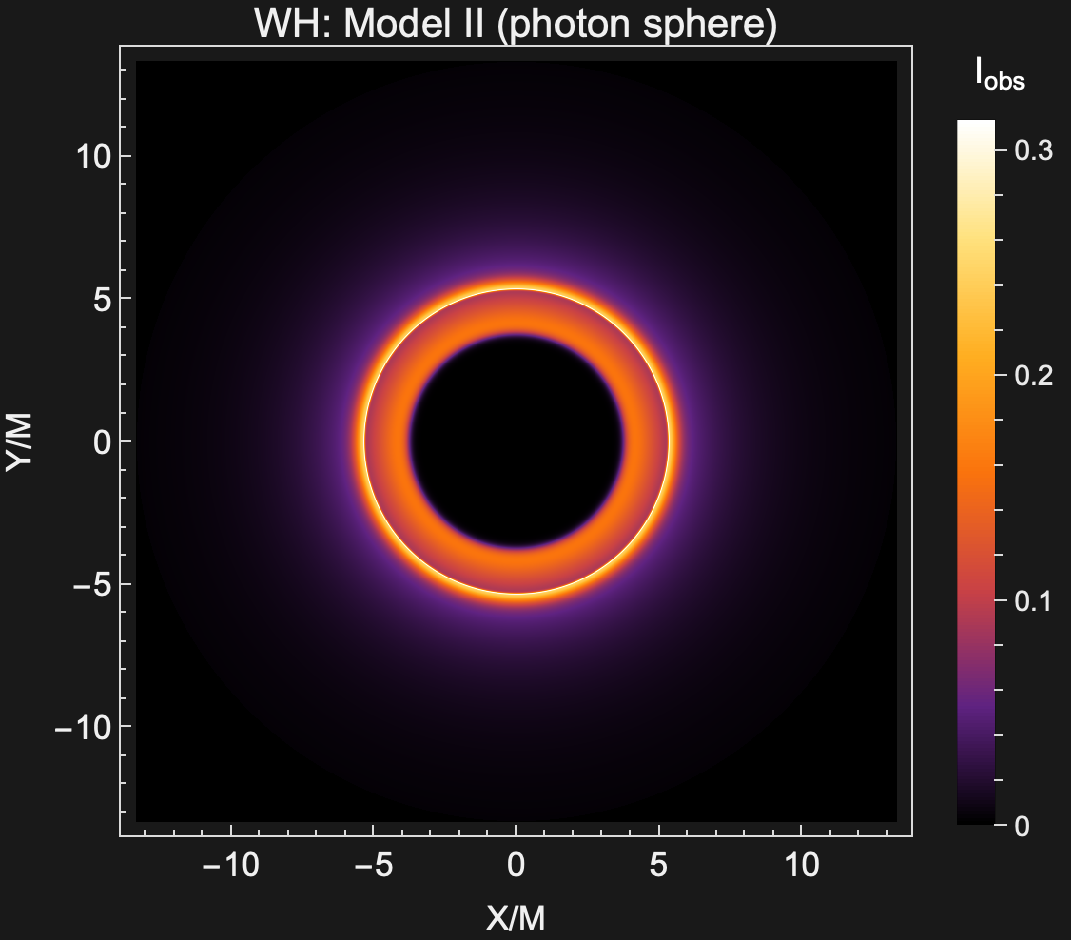}\par\smallskip
\includegraphics[width=0.30\textwidth]{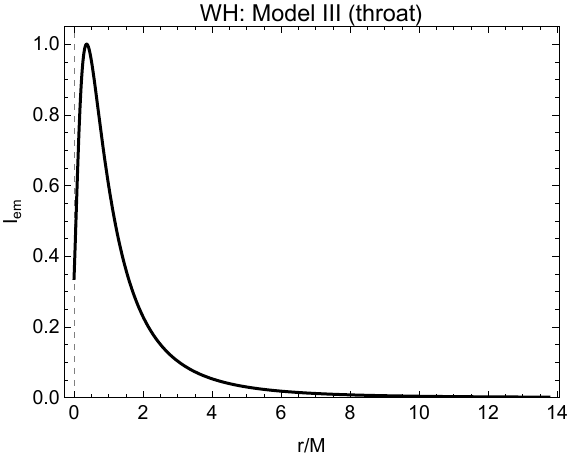}
\includegraphics[width=0.30\textwidth]{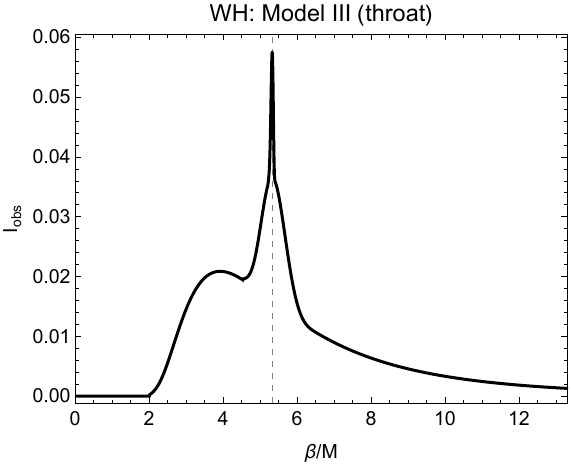}
\includegraphics[width=0.33\textwidth]{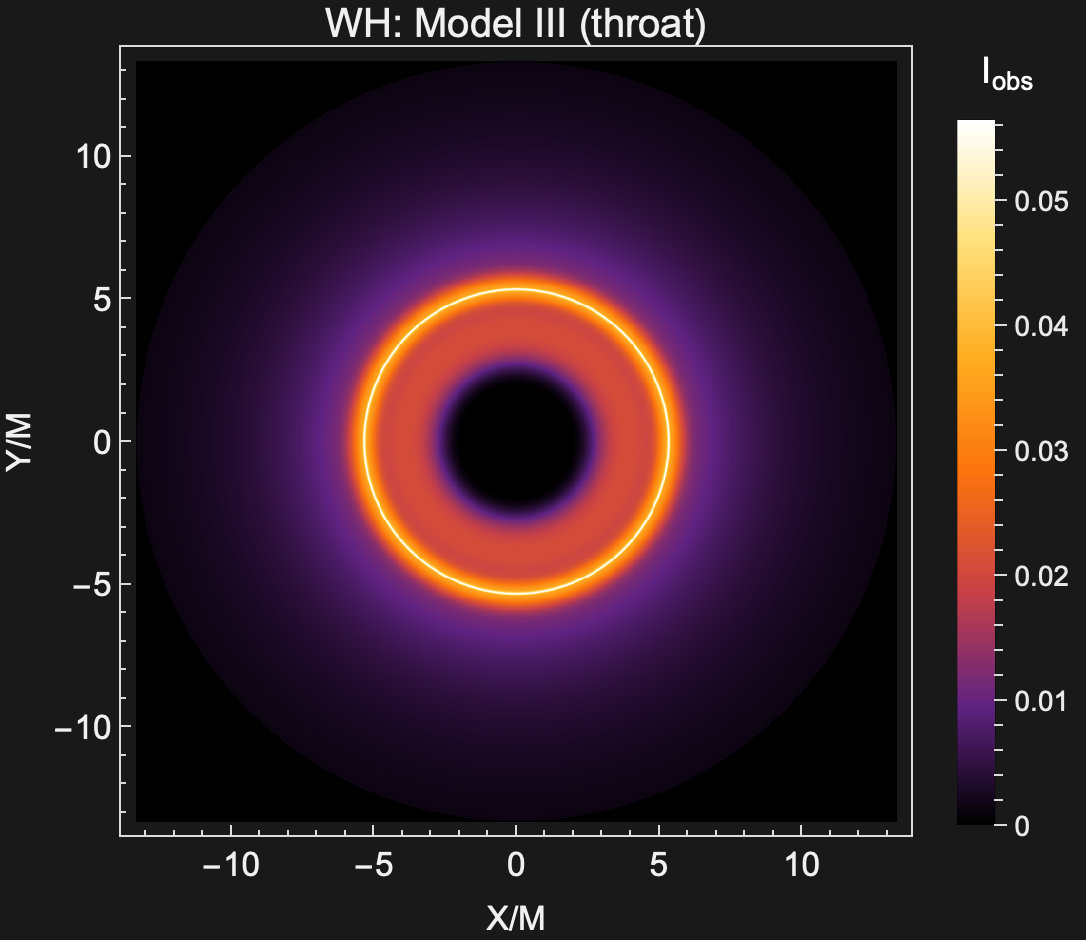}
\caption{Optical appearance of the WH configuration with $\alpha=0.03$ and $a=2.1M$. From top to bottom: Model I (emission concentrated near $r_{\rm ISCO}$), Model II (near $r_{m1}$) and Model III (near the throat, $r=0$). Left: emitted intensity $I_{\rm em}(r)$, with the vertical dashed line at the location parameter $r_\ast$. Middle: total observed intensity $I_{\rm obs}(\beta)$, summed over $k=0$, $1$, $2$, with the vertical dashed line at $\beta_c$. Right: two-dimensional image seen by a face-on observer. The color bar of each image extends to the maximum of $I_{\rm obs}$ for that model, so that different panels use different intensity scales.}
\label{OA_WH}
\end{figure*}

In Fig.~\ref{OA_WH} we show the emitted profiles, the observed intensities and the images of the WH configuration with $\alpha=0.03$ and $a=2.1M$. For Model I the emission is concentrated near $r_{\rm ISCO}\simeq5.76M$, and the observed intensity displays three separated features: the direct emission, with a maximum at $\beta\simeq7.4M$, the lensing ring at $\beta\simeq5.8M$ and the photon ring, which practically coincides with the critical curve, $\beta\simeq5.33M$. Since the intensity is conserved along each ray up to the factor $f^2$, the three features reach comparable maxima, but the lensing and photon rings are much narrower, so that their contribution to the total flux is small. The observed intensity is negligible for $\beta\lesssim5.3M$, since rays with smaller impact parameters cross the disk at radii where the emitted profile has already decayed; the central dark region is therefore determined by the emission profile rather than by the throat. For Model II the direct emission becomes appreciable at $\beta\simeq3.5M$ and peaks at $\beta\simeq4.2M$; the lensing and photon rings are superposed on it close to $\beta_c$, where they produce a narrow peak about twice as high as the maximum of the direct emission. For Model III the observed intensity is nonzero for $\beta>2.01M$, the inner edge of the direct image found in Sec.~\ref{sec:transfer}, and is about one order of magnitude smaller than in Models I and II. The maximum of the emitted profile, at $r\simeq0.37M$, is suppressed by $f^2\simeq1.7\times10^{-3}$, and the observed intensity is dominated by the tail of the profile at $r\gtrsim2M$, where $f^2$ grows to $0.09$ at $r=2M$ and $0.19$ at $r=3M$. The small kink at $\beta\simeq4.55M$ marks the onset of the lensing ring, at the lower edge of the $k=1$ band of Table~\ref{tab:OA}. The central dark disk of radius $\simeq2M$ is not the shadow of a horizon: the rays with $\beta<2.01M$ cross the throat before they reach the disk, and the region $r<0$ is dark.

\begin{figure*}[t]
\centering
\includegraphics[width=0.30\textwidth]{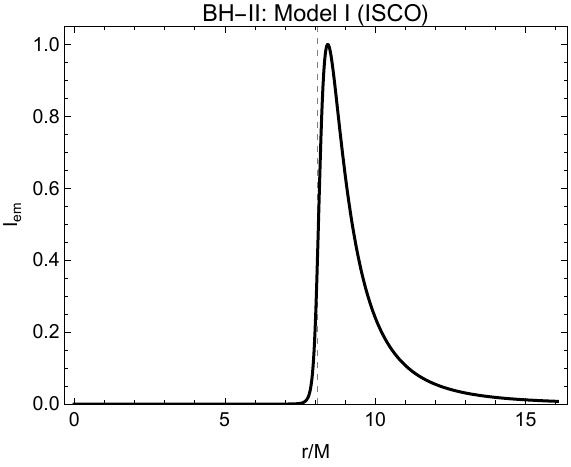}
\includegraphics[width=0.30\textwidth]{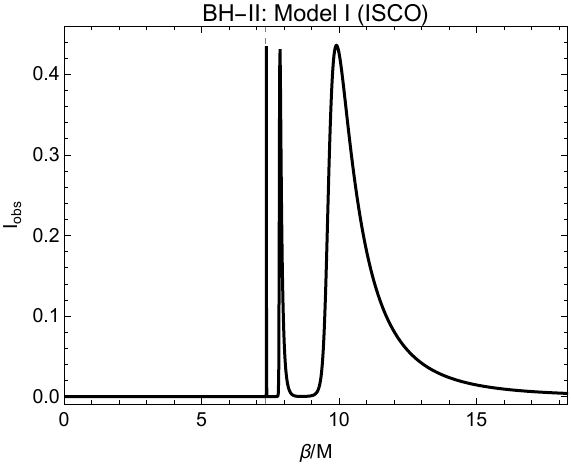}
\includegraphics[width=0.33\textwidth]{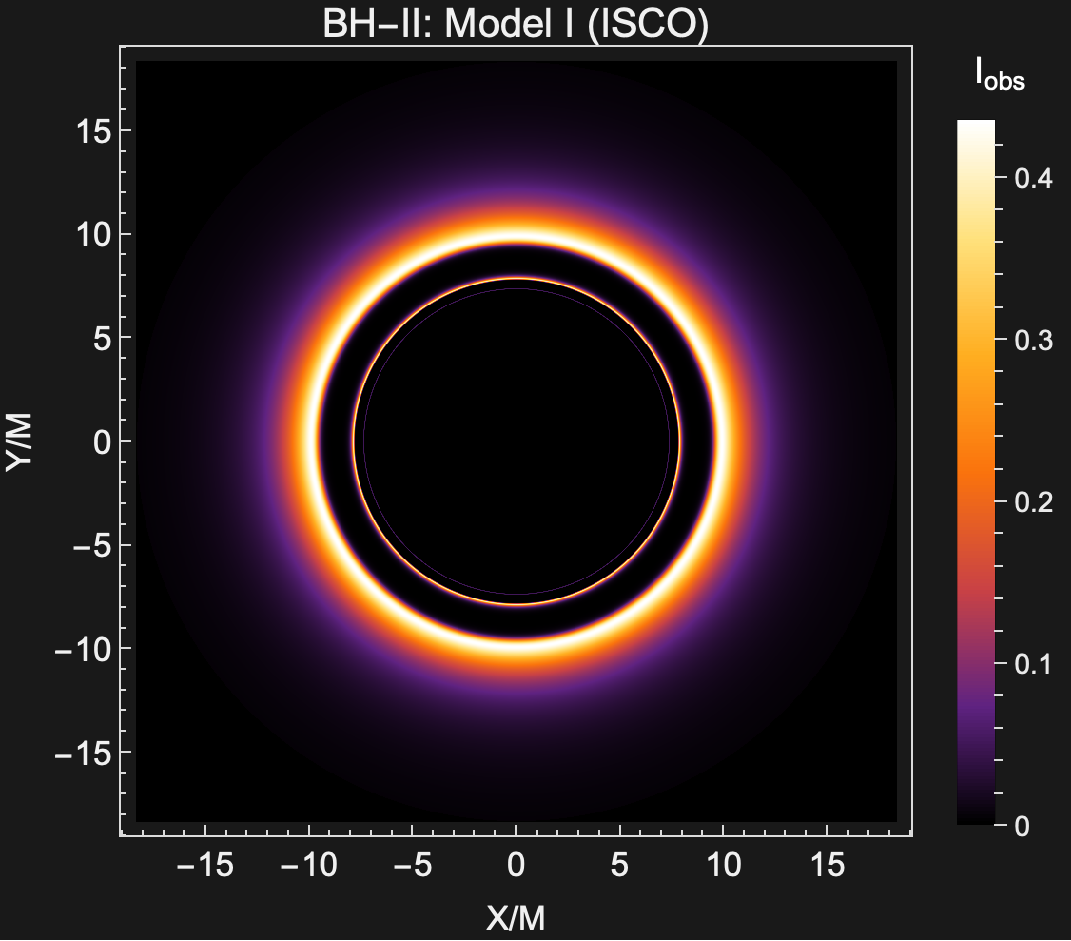}\par\smallskip
\includegraphics[width=0.30\textwidth]{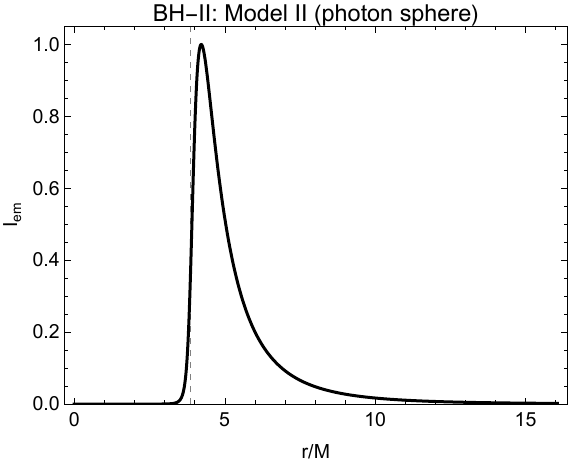}
\includegraphics[width=0.30\textwidth]{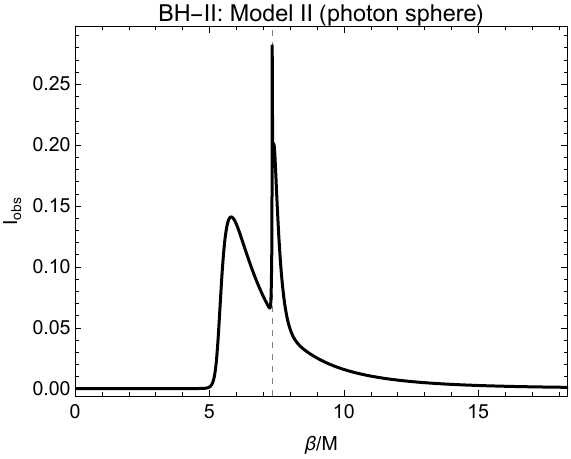}
\includegraphics[width=0.33\textwidth]{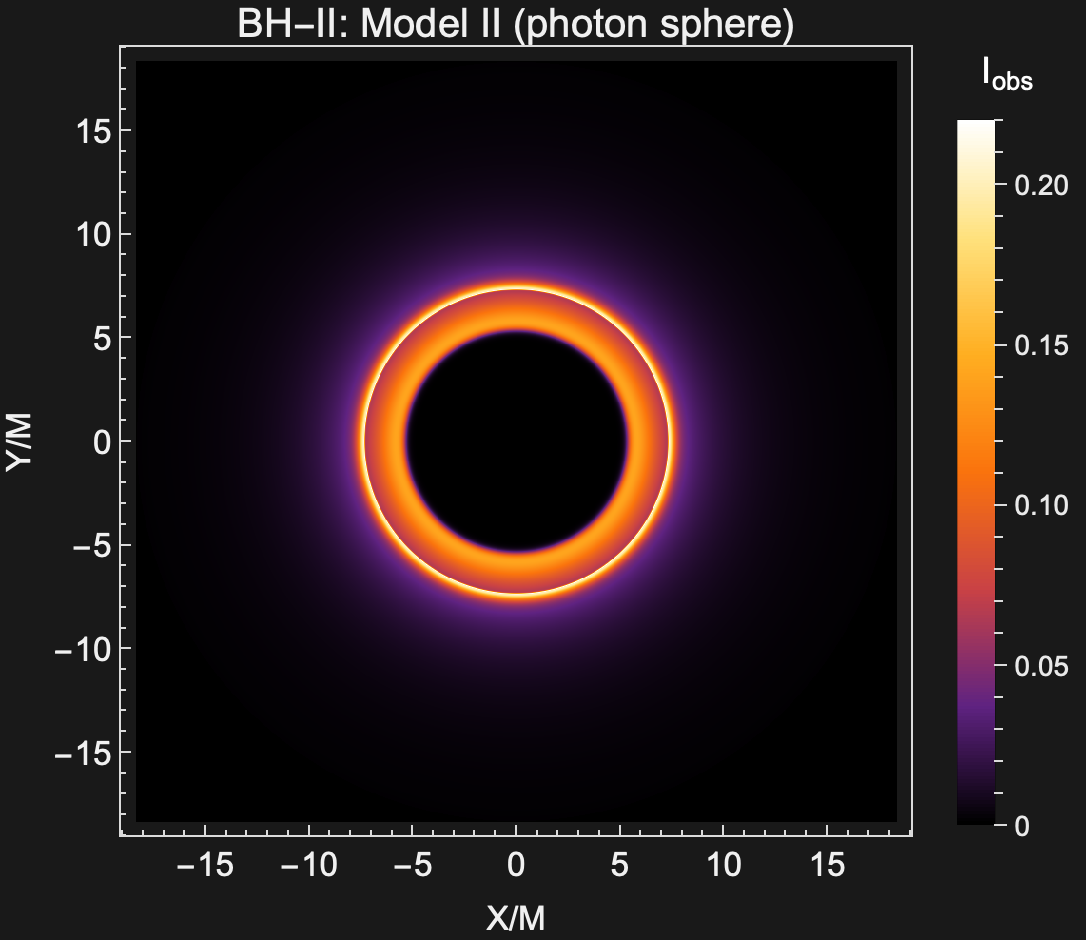}\par\smallskip
\includegraphics[width=0.30\textwidth]{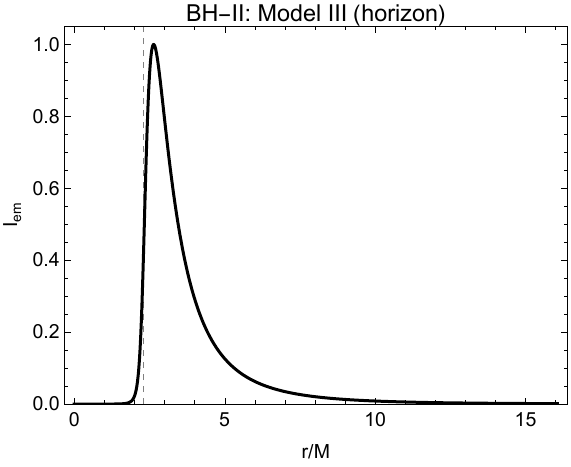}
\includegraphics[width=0.30\textwidth]{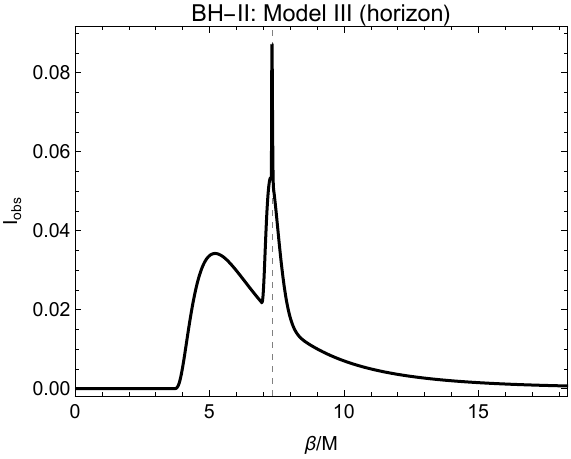}
\includegraphics[width=0.33\textwidth]{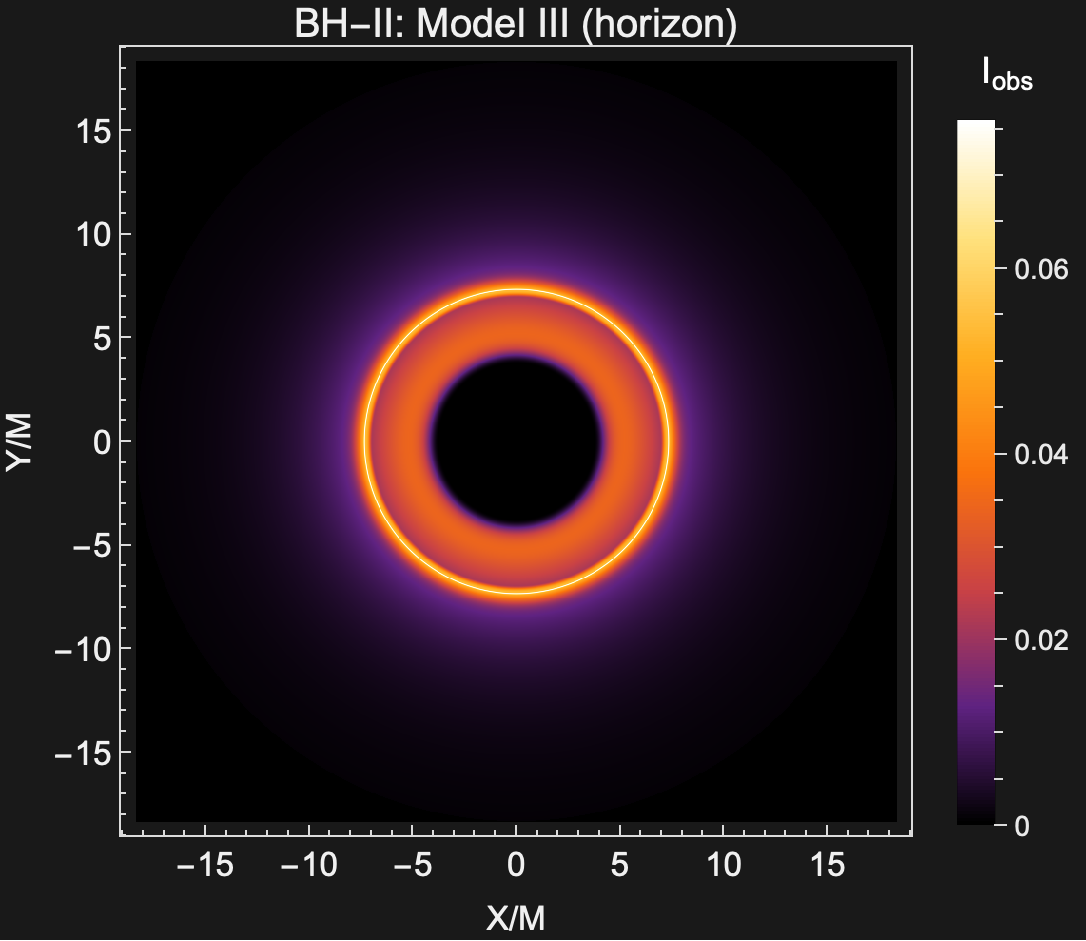}
\caption{Optical appearance of the BH-II configuration with $\alpha=0.5$ and $a=1.5M$. From top to bottom: Model I (emission concentrated near $r_{\rm ISCO}$), Model II (near $r_{m1}$) and Model III (near the event horizon $r_{h_+}$). The panels are organized as in Fig.~\ref{OA_WH}.}
\label{OA_BHII}
\end{figure*}

The BH-II configuration with $\alpha=0.5$ and $a=1.5M$ is shown in Fig.~\ref{OA_BHII}. Since $\beta_c=7.33M$, against $5.33M$ for the WH configuration, the critical curve and the rings close to it move outwards by about $38\%$, following the growth of $\beta_c$ with $\alpha$ at fixed $M$; the inner edge of the direct image, which is set by the horizon or by the throat, does not follow the same proportion. For Model I the photon ring, the lensing ring and the direct emission appear at $\beta\simeq7.33M$, $7.8M$ and $9.9M$, respectively, and the three features reach the same maximum, $f^2I_{\rm em}\simeq0.43$, which is approximately the maximum of the redshifted emission profile. For Model II the direct emission becomes appreciable at $\beta\simeq5M$ and peaks at $\beta\simeq5.8M$, and the superposition of the lensing and photon rings again produces a narrow peak at $\beta_c$. For Model III the observed intensity vanishes at the inner edge of the direct image, $\beta\simeq3.72M$, because $f\to0$ at the horizon. In the WH configuration, the intensity approaches a finite but small value, of order $10^{-4}$, at the corresponding inner edge, $\beta\simeq2.01M$. Both configurations therefore exhibit a central dark region in Model III, but the inner boundary of the direct image is determined by different geometrical structures: the event horizon in the BH-II case and the throat in the WH case.

\begin{figure*}[t]
\centering
\includegraphics[width=0.30\textwidth]{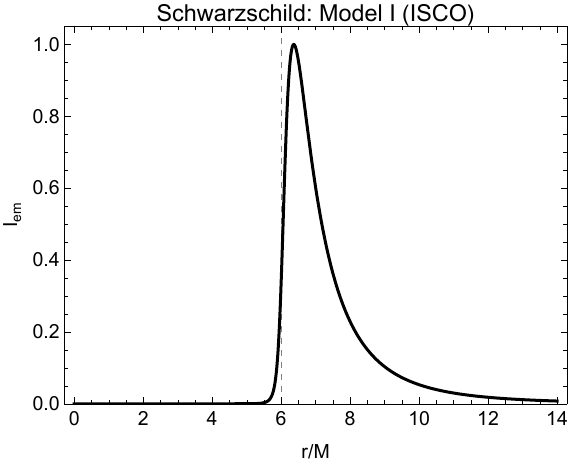}
\includegraphics[width=0.30\textwidth]{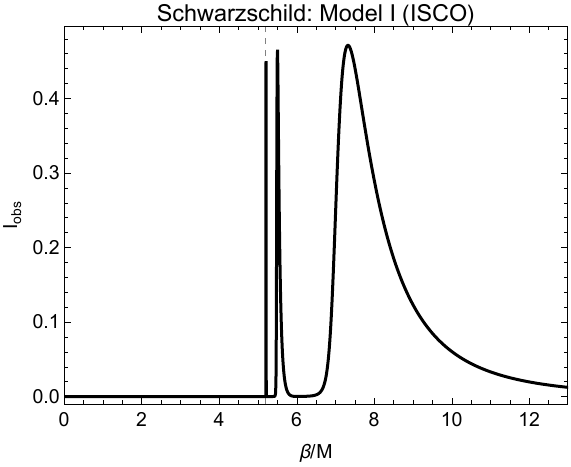}
\includegraphics[width=0.33\textwidth]{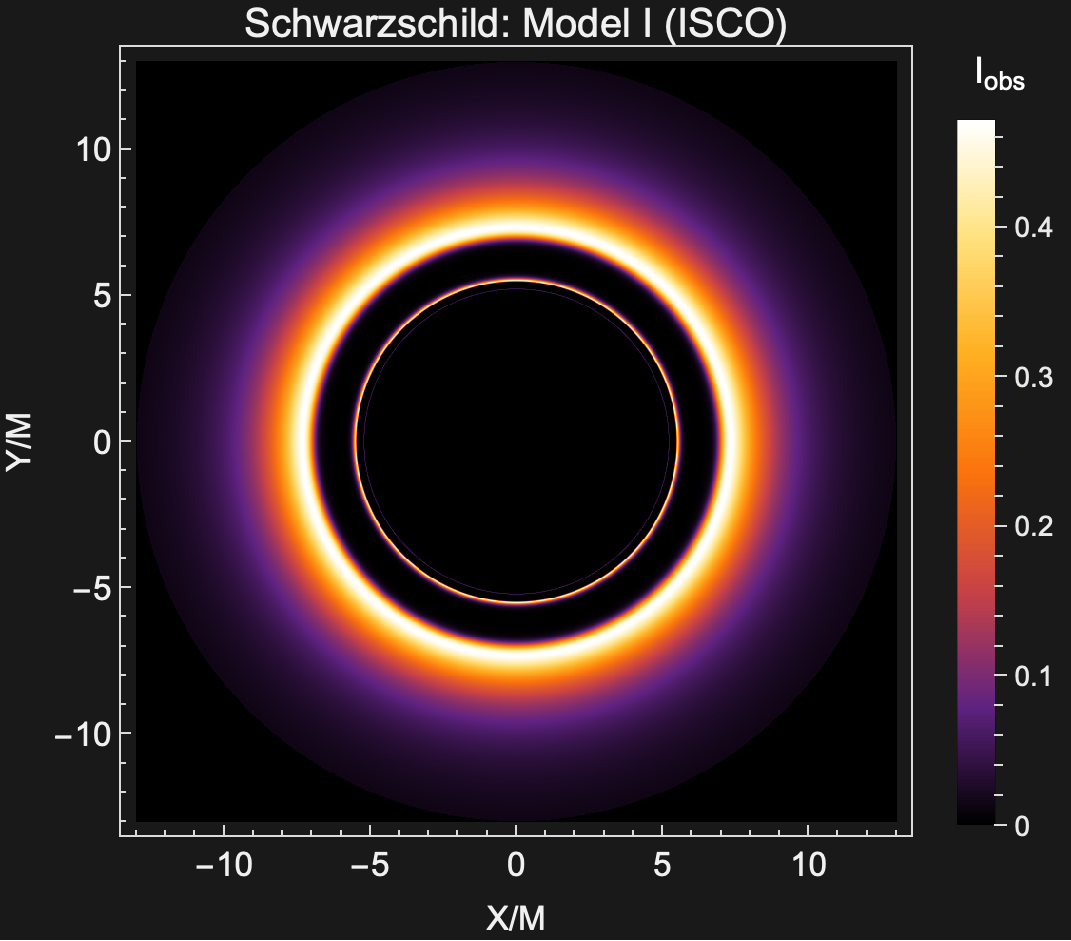}\par\smallskip
\includegraphics[width=0.30\textwidth]{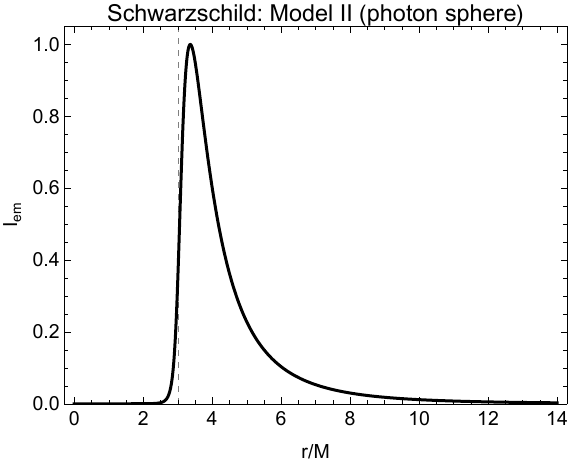}
\includegraphics[width=0.30\textwidth]{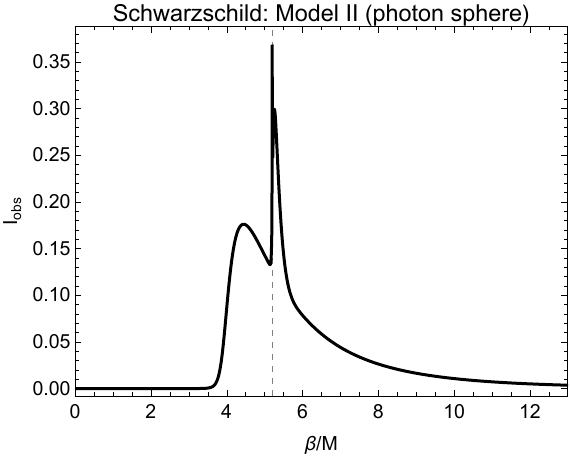}
\includegraphics[width=0.33\textwidth]{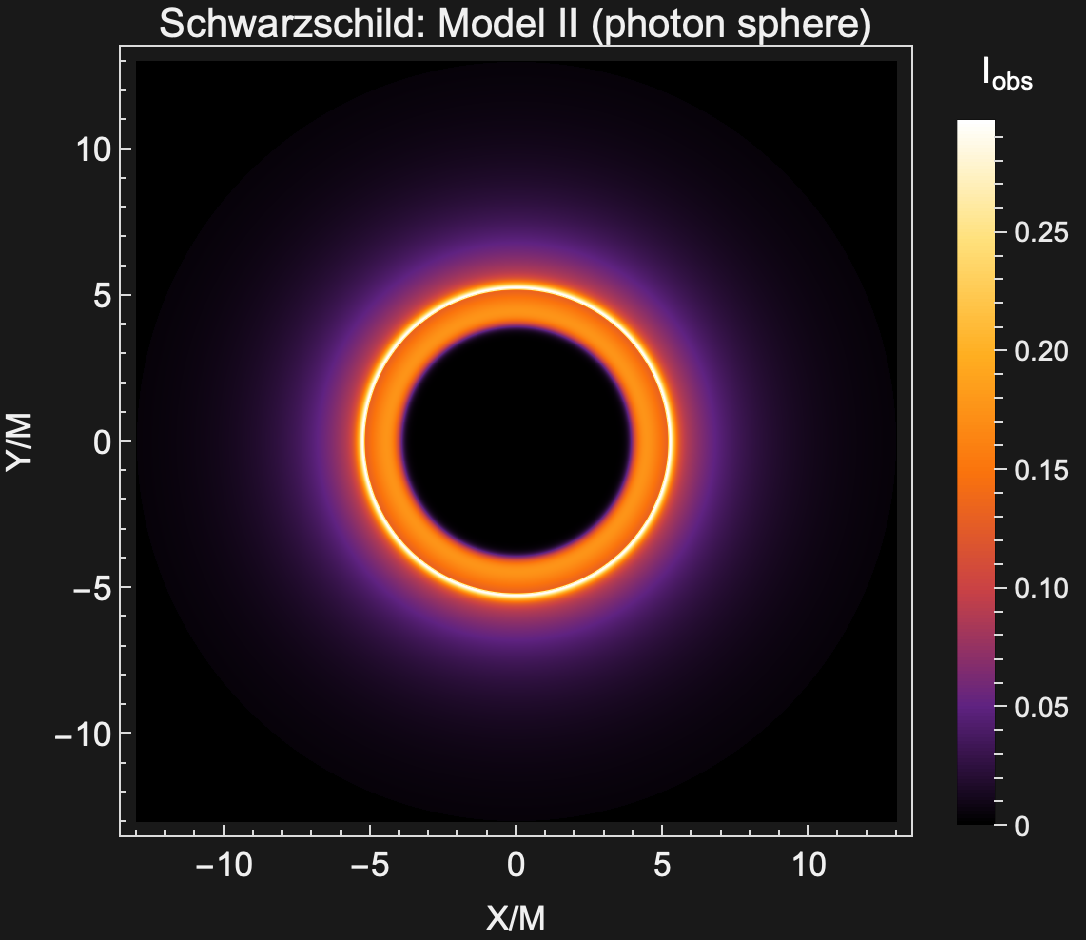}\par\smallskip
\includegraphics[width=0.30\textwidth]{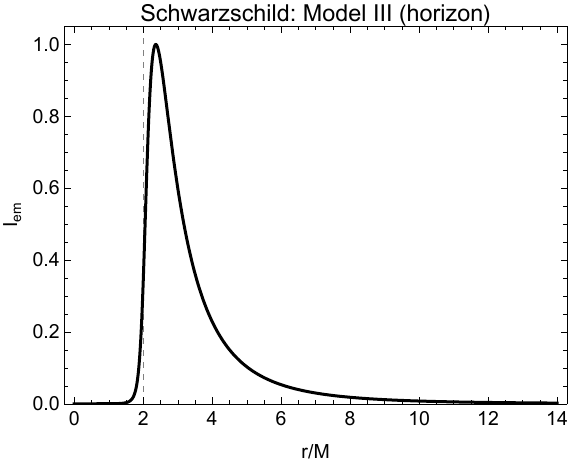}
\includegraphics[width=0.30\textwidth]{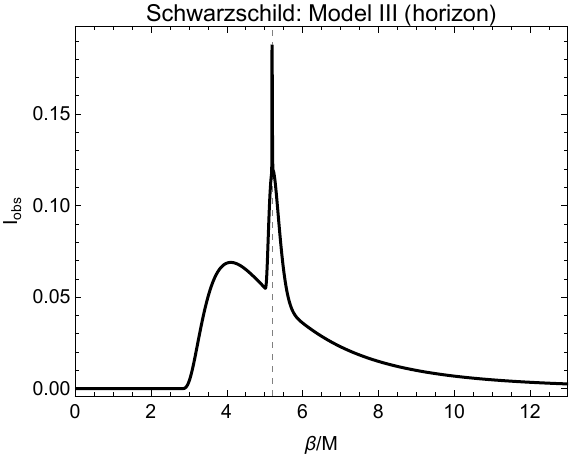}
\includegraphics[width=0.33\textwidth]{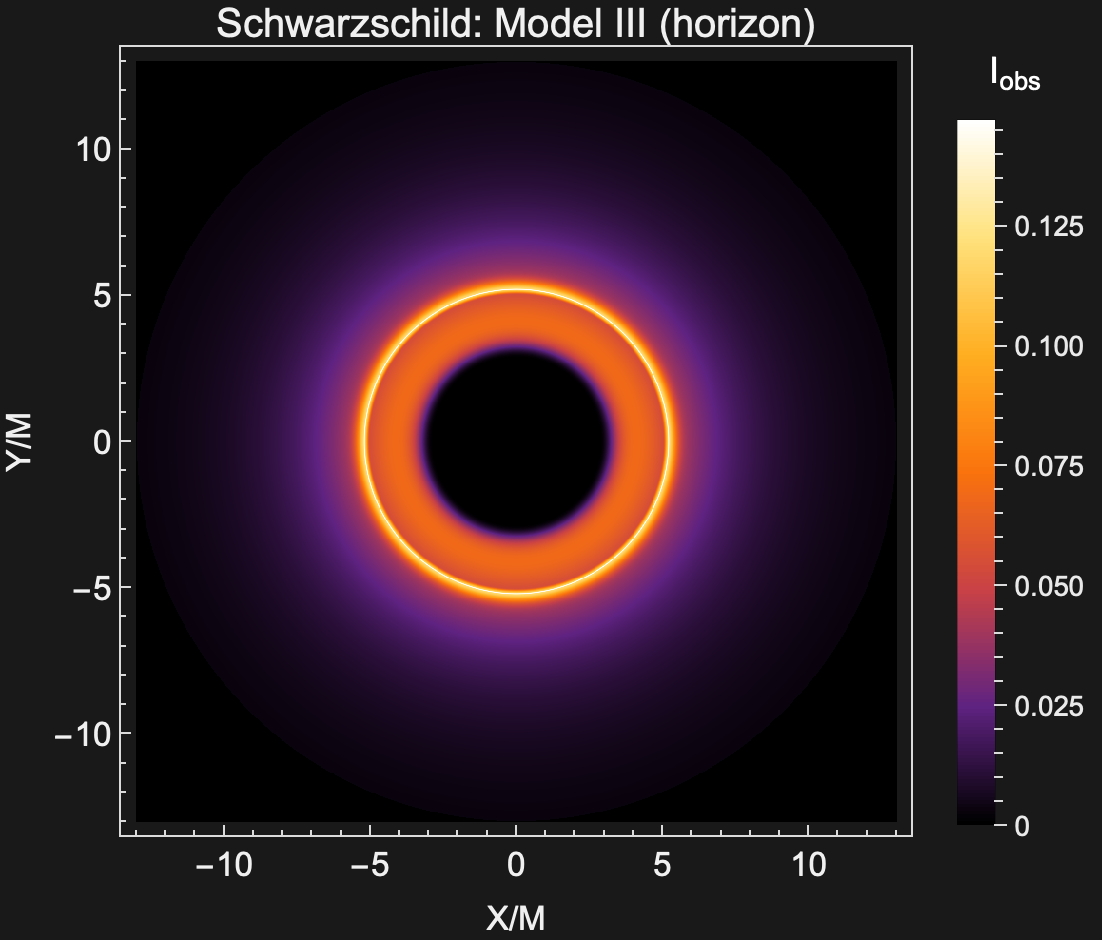}
\caption{Optical appearance of the Schwarzschild black hole ($\alpha=0$, $a=0$). From top to bottom: Model I (emission concentrated near $r_{\rm ISCO}=6M$), Model II (near $r_{m1}=3M$) and Model III (near the event horizon, $r=2M$). The panels are organized as in Fig.~\ref{OA_WH}.}
\label{OA_Schw}
\end{figure*}

\begin{figure*}[t]
\centering
\includegraphics[width=0.30\textwidth]{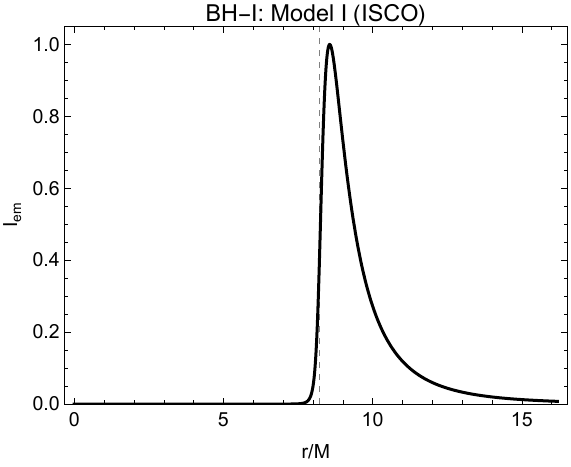}
\includegraphics[width=0.30\textwidth]{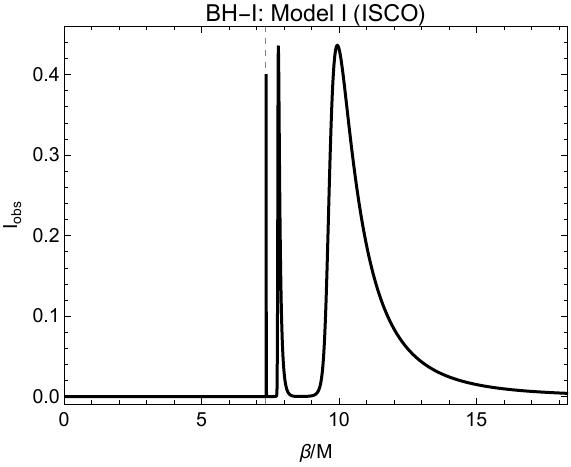}
\includegraphics[width=0.33\textwidth]{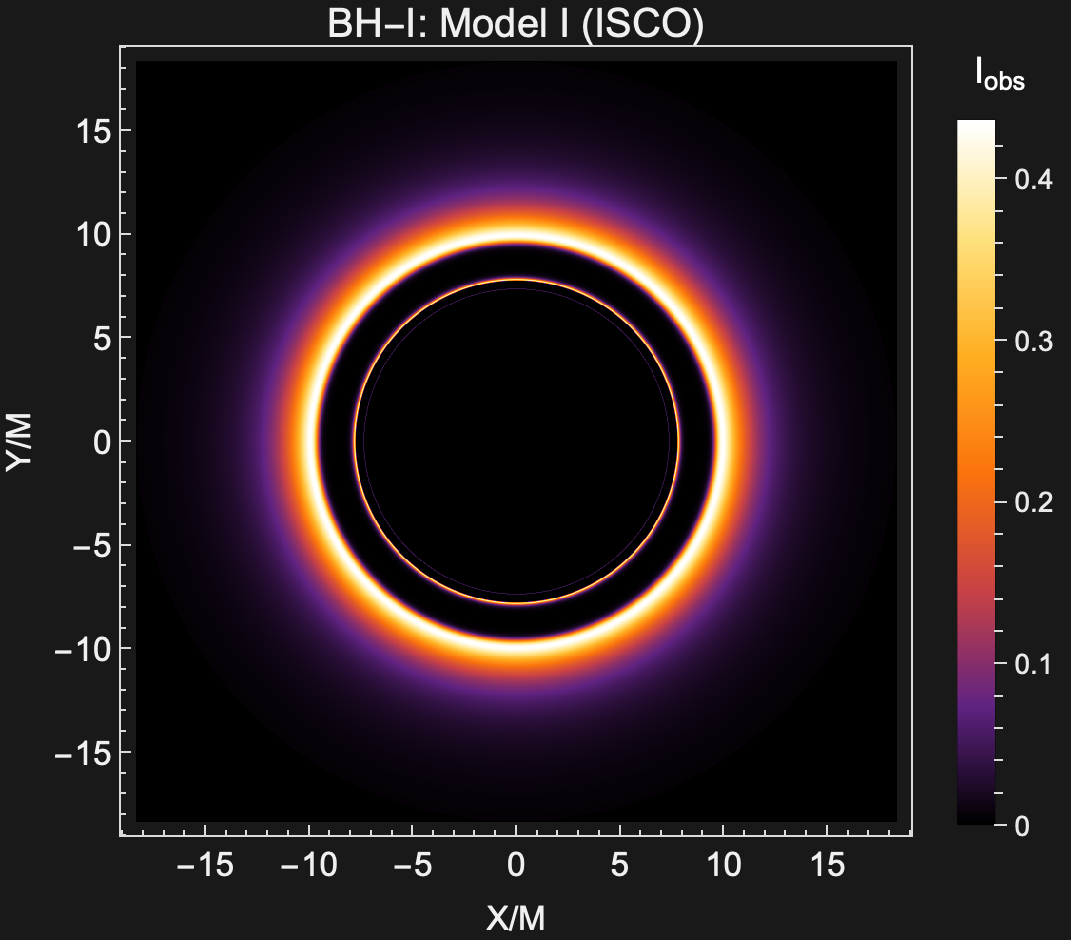}\par\smallskip
\includegraphics[width=0.30\textwidth]{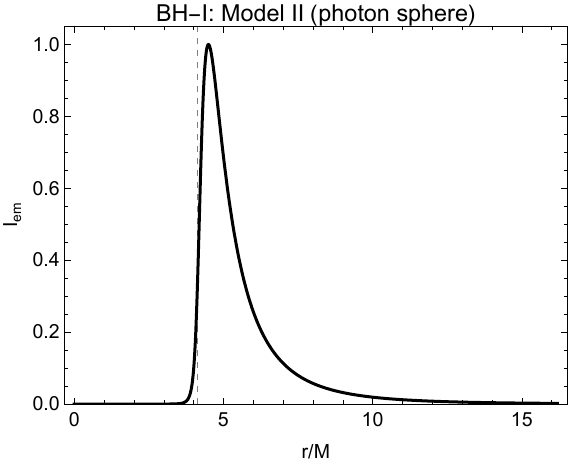}
\includegraphics[width=0.30\textwidth]{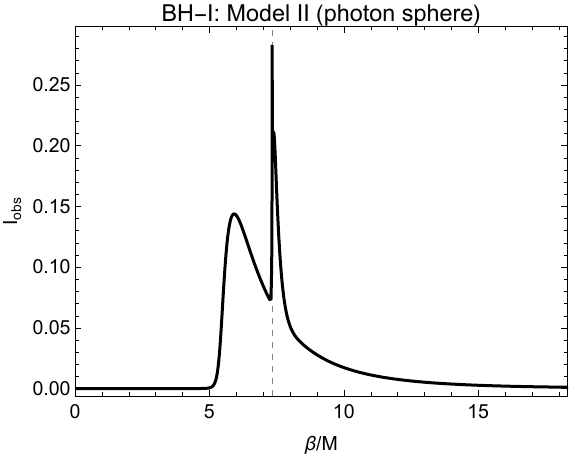}
\includegraphics[width=0.33\textwidth]{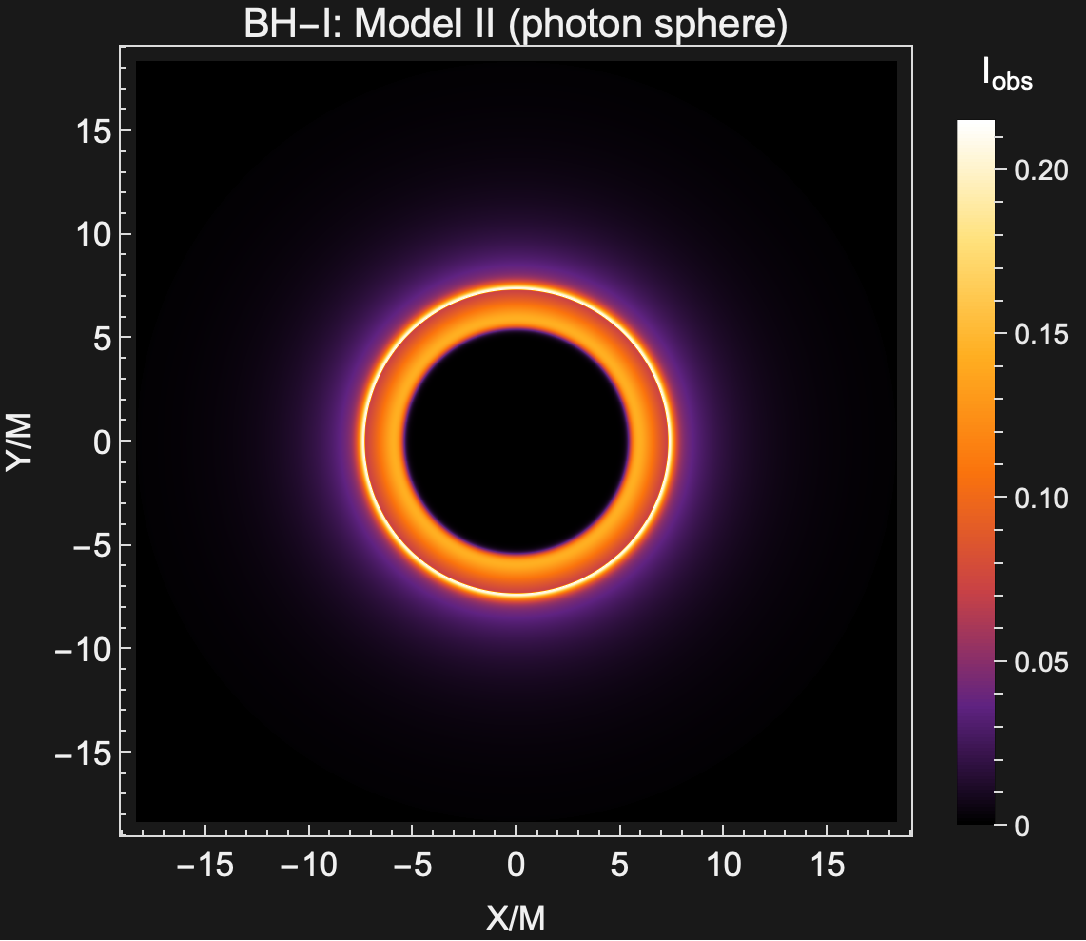}\par\smallskip
\includegraphics[width=0.30\textwidth]{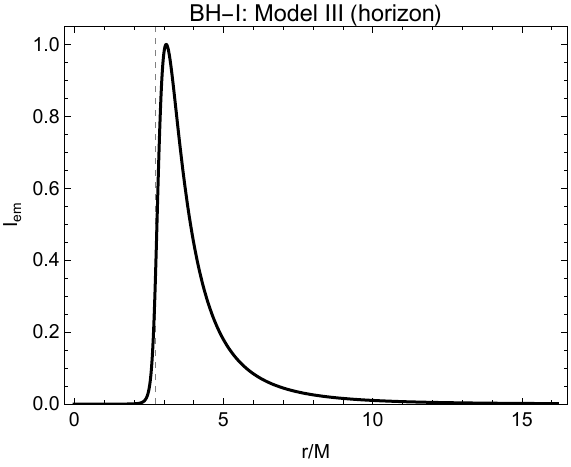}
\includegraphics[width=0.30\textwidth]{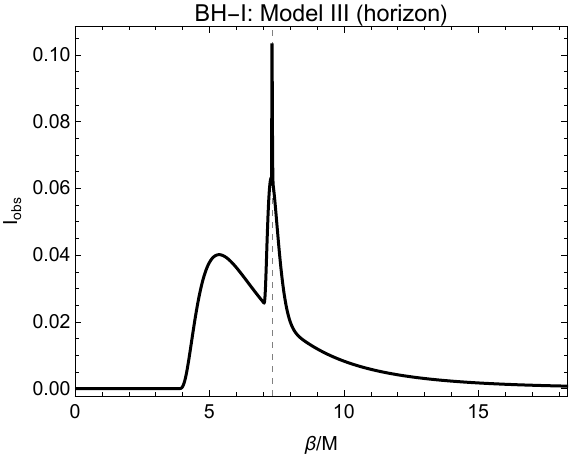}
\includegraphics[width=0.33\textwidth]{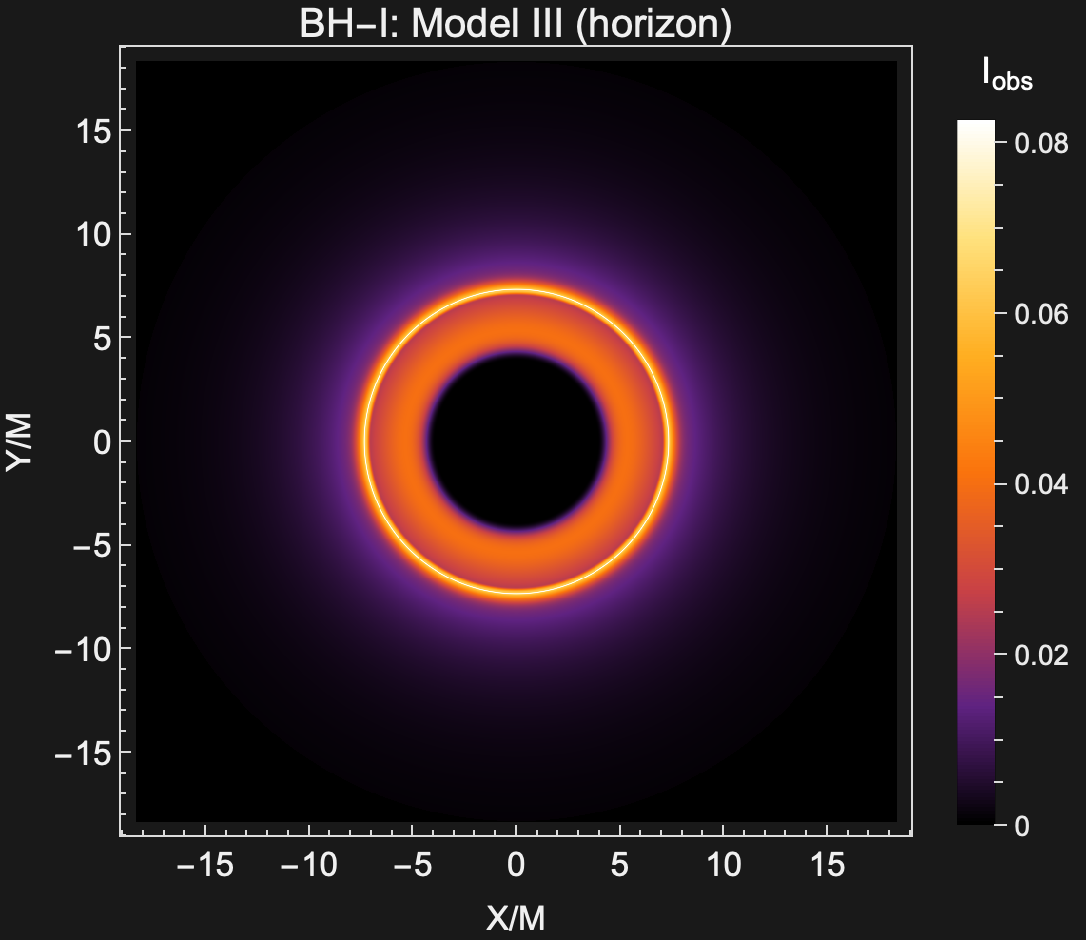}
\caption{Optical appearance of the BH-I configuration with $\alpha=0.5$ and $a=0.2M$. From top to bottom: Model I (emission concentrated near $r_{\rm ISCO}$), Model II (near $r_{m1}$) and Model III (near the event horizon $r_{h_+}$). The panels are organized as in Fig.~\ref{OA_WH}.}
\label{OA_BHI}
\end{figure*}

For reference, Figs.~\ref{OA_Schw} and \ref{OA_BHI} show the Schwarzschild black hole and the BH-I configuration with $\alpha=0.5$ and $a=0.2M$. The Schwarzschild case displays the structure found in Ref.~\cite{Gralla:2019xty} and serves as a check of the procedure: for Model III the observed intensity starts at the image of the horizon, $\beta\simeq2.85M$, and for Model I the photon ring, the lensing ring and the direct emission appear at $\beta\simeq5.2M$, $5.5M$ and $7.3M$. The WH configuration of Fig.~\ref{OA_WH} has, at fixed $M$, a critical impact parameter only $2.5\%$ larger than the Schwarzschild one (in units of the asymptotic mass $M(1+\alpha)$ it is about $0.5\%$ smaller), so that the corresponding critical curves have nearly the same size; their main difference appears in Model III, where the WH intensity starts at $\beta\simeq2.01M$ instead of $2.85M$ and its maximum is about three times smaller. The BH-I and BH-II configurations share the value $\alpha=0.5$ and, therefore, the same $\beta_c$, and their images are nearly indistinguishable for Model I, whose emission is concentrated at larger radii, where the effects of spacetime regularization on the observed intensity are less pronounced. For Models II and III the differences are larger: the Model III intensity of the BH-I configuration starts at $\beta\simeq3.90M$, against $3.72M$ for BH-II, and is about $20\%$ higher. Part of this difference comes from the definition of the emission profiles in the coordinate $r$: the same distance from $r_{h_+}$ corresponds to a larger areal radius $\Sigma$, and therefore to a smaller gravitational redshift, when $a$ is smaller.

In summary, for the configurations considered here and at fixed $M$, the modified gravity parameter $\alpha$ determines the size of the critical curve through $\beta_c$, whereas the regularization parameter $a$ affects the widths of the lensing and photon rings, as shown in Table~\ref{tab:OA}, as well as the inner region of the image through its influence on the photon trajectories, gravitational redshift, and the position of the horizon or throat. The ring structures obtained for Models I and II are qualitatively similar in all the configurations considered, while more pronounced differences emerge for Model III, particularly in the inner edge of the direct image and the observed intensity. These results illustrate that geometries with identical or similar critical impact parameters can nevertheless exhibit different intensity distributions. Moreover, a central brightness depression does not necessarily imply the presence of an event horizon, as demonstrated by the WH configurations under the emission assumptions adopted here.


\section{Conclusion}\label{sec8}

In this work, we investigated the optical properties of a black-bounce geometry within the framework of modified gravity (MOG), focusing on the effects of the modified gravity parameter $\alpha$ and the regularization parameter $a$ on light propagation. Depending on the values of these parameters, the geometry describes regular black holes with inner and outer horizons (BH-I), regular black holes with only an outer horizon (BH-II), or traversable wormholes (WH). The possibility of describing these configurations within a unified framework allowed us to investigate gravitational lensing and optical appearance in spacetimes with distinct causal structures.

We first examined the properties of circular photon orbits and characterized their stability through the Gaussian curvature of the optical geometry. For the WH configurations considered, we found a stable circular photon orbit at the throat and two unstable photon spheres symmetrically located on either side of it. In the weak-field regime, we obtained analytical expressions for the gravitational deflection angle using both the null geodesic equations and the Gauss--Bonnet approach. The agreement between the results obtained through both approaches corroborates the consistency of the analytical expressions derived. At fixed mass parameter $M$, increasing $\alpha$ enhances the deflection angle, while the regularization parameter introduces additional positive contributions at the perturbative orders considered. Nevertheless, the leading-order deflection angle depends exclusively on the asymptotic mass $M(1+\alpha)$. Consequently, within this approximation, the physical and angular radii of the Einstein ring are independent of $a$ and increase with $\alpha$ at fixed $M$.

In the strong-field regime, we employed the Bozza--Tsukamoto formalism to characterize the logarithmic divergence of the deflection angle near the critical impact parameter. We found that increasing $\alpha$ at fixed $M$ shifts the critical impact parameter toward larger values, while increasing $a$ enhances the regular contribution to the deflection angle for the configurations investigated. The corresponding lensing observables reveal distinct behaviors for the BH and WH configurations. Although, at fixed $M$, the limiting angular position of the relativistic images increases with $\alpha$ in both cases, their angular separation increases for the BH configurations and decreases for the WH configurations considered here. At fixed asymptotic mass $M(1+\alpha)$, instead, the limiting angular position decreases with $\alpha$, whereas $r_{\rm mag}$ does not depend on this choice. The relative magnification also exhibits different behaviors, reflecting the dependence of the strong-deflection coefficients on the parameters of the geometry. Furthermore, the Shapiro time delay increases with both $\alpha$ and $a$ at fixed $M$ and within the adopted approximation, with the contribution associated with spacetime regularization remaining nonzero even in the massless Ellis--Bronnikov limit.

To complement the gravitational lensing analysis, we investigated the optical appearance of the different geometries surrounded by geometrically and optically thin accretion disks. Using ray tracing and transfer functions, we obtained the contributions of the direct emission, lensing ring, and photon ring to the observed intensity. We considered three emission profiles concentrated near the innermost stable circular orbit, the outer photon sphere, and the event horizon or wormhole throat. For all the configurations investigated, the critical impact parameter is independent of the regularization parameter $a$, provided that the outer photon sphere exists away from the throat. Nevertheless, $a$ affects the widths of the lensing and photon rings, the transfer functions, and the inner region of the optical images.

The comparison between the BH-I and BH-II configurations with the same values of $M$ and $\alpha$ shows that their images can be nearly indistinguishable when the emission is concentrated at larger radii, despite their different causal structures. More pronounced differences emerge when the emission extends toward the event horizon or wormhole throat. In particular, both BHs and traversable WHs can exhibit a central brightness depression, although its origin is different. In the BH case, the event horizon bounds the emitting region accessible to the distant observer, and gravitational redshift suppresses the emission near the horizon. In the WH case, the central dark region arises under the assumption that no emitting matter is present on the opposite side of the throat, while the emission near the throat can also be strongly redshifted. Therefore, the presence of a central brightness depression does not necessarily imply the existence of an event horizon.

Taken together, our results demonstrate that the critical impact parameter alone does not fully characterize the optical properties of regular compact objects. Geometries with identical or similar critical curves can exhibit different strong-field lensing observables, ring widths, and intensity distributions. Moreover, the dependence of the optical observables on $\alpha$ must be interpreted in light of the distinction between the mass parameter $M$ and the asymptotic mass $M(1+\alpha)$. The formal correspondence with the charged black-bounce geometry further illustrates that these optical signatures characterize the spacetime geometry rather than uniquely identifying the underlying gravitational theory. The complementary analysis of gravitational lensing, propagation time delays, and optical appearance thus provides a broader characterization of the effects of modified gravity and spacetime regularization on light propagation.

Some limitations of the present analysis should be noted. The optical appearance was obtained for static emitters and a face-on observer, with emission profiles located at reference radii and the ISCO computed from timelike geodesics of the metric. Moreover, the comparisons were performed at fixed $M$, so that part of the dependence on $\alpha$ reflects the change of the asymptotic mass. Natural extensions of this work include inclined observers and orbiting emitters, which introduce Doppler effects, constraints on $\alpha$ and $a$ from horizon-scale observations formulated at fixed asymptotic mass, and the construction of field sources for this geometry within STVG.

\section*{Data Availability Statement}
No data were used or generated in this work beyond the results presented in the figures and tables of the article.

\section*{Acknowledgments}
\hspace{0.5cm}

A. A. Araújo Filho is supported by Conselho Nacional de Desenvolvimento Cient\'{\i}fico e Tecnol\'{o}gico (CNPq) and Fundação de Apoio à Pesquisa do Estado da Paraíba (FAPESQ), project numbers 150223/2025-0 and 1951/2025. M. V. de S. Silva is supported by CNPq/PDE 200218/2025-5. R. L. L. Vit\'oria is supported by CNPq and by Universidade Estadual do Maranh\~ao (UEMA), projects numbers 150420/2025-0 and by the EDITAL N. 102/2025-PPG/CPG/UEMA, respectively.


	\bibliography{main}
	\bibliographystyle{apsrev4-2}
	
\end{document}